%% file: paper.tex
\documentclass[a4paper,11pt]{article}

\usepackage{jheppub}

\usepackage{mathtools}
\usepackage{bm}
\usepackage{mathrsfs}
\usepackage{tensor}
\usepackage{slashed}
\usepackage{accents}
\usepackage{booktabs}
\usepackage{array}
\usepackage{multirow}
\usepackage{enumitem}
\usepackage{lipsum}
\usepackage{stmaryrd}
\usepackage{amsthm}

\input{macros.tex}

\preprint{HU-EP-26/46-RTG}

\title{Gauge theory on Lorentzian twist-noncommutative superspace}

\author{Julio Cabello Gil}
\author{and Stijn J. van Tongeren}

\affiliation{
Institut für Mathematik und Institut für Physik,
Humboldt-Universität zu Berlin,\\
IRIS Gebäude, Zum Großen Windkanal 2,
12489 Berlin, Germany
}

\emailAdd{cabelloj@physik.hu-berlin.de, svantongeren@physik.hu-berlin.de}

\abstract{
We construct noncommutative gauge theories in Lorentzian $\mathcal{N}=1$ superspace, extending previous bosonic constructions to Drinfel'd twists involving supercharges. Our construction applies to all unitary unimodular twists for the $\mathcal{N}=1$ super-Poincaré(-Weyl) algebra, giving $\star$-gauge-invariant deformations of super-Yang-Mills theory coupled to matter, in particular $\mathcal{N}=4$ SYM. We explore the effects of gauge fixing on component-field formulations and prove a planar equivalence theorem for supergraphs. We illustrate our discussion with explicit unimodular Jordanian deformations, which have nontrivial non-anticommutative superspace structure, including a supersymmetric extension of light-cone $\kappa$-Minkowski spacetime.
}

\begin{document}

\maketitle
\flushbottom


\section{Introduction}
\label{sec:introduction}

Noncommutativity of space-time coordinates is a likely feature of quantum gravity \cite{Doplicher:1994tu}, with Planck-scale effects leading to a breakdown of spacetime as a smooth manifold. In string theory in particular, noncommutativity appears in the low energy dynamics of open strings \cite{Seiberg:1999vs,Douglas:2001ba,Szabo:2001kg}, and consequently in the AdS/CFT correspondence \cite{Maldacena:1997re,Hashimoto:1999ut, Maldacena:1999mh}. In this setting, Yang-Baxter deformations of AdS strings \cite{Delduc:2013qra,Kawaguchi:2014qwa,vanTongeren:2015soa} are conjectured to be dual to supersymmetric gauge theories with noncommutative structures corresponding to Drinfel'd twists \cite{vanTongeren:2015uha,vanTongeren:2016eeb}. In this paper we develop our understanding of these noncommutative gauge theories by formulating them in superspace, thus providing a convenient framework to consider twists for superalgebras. We will focus on unimodular Jordanian twists in particular, which for example includes supersymmetric gauge theory on a light-like $\kappa$-Minkowski space.

Noncommutative field theory dates back to Snyder \cite{Snyder:1946qz}, who suggested replacing the Cartesian coordinate fields of Minkowski space by operators with constant nonzero commutators. Under a Weyl-Wigner transform this is equivalent to introducing a noncommutative product in the algebra of functions, known as the Groenewold-Moyal star product. There is a wide range of other possible noncommutative structures and corresponding star products \cite{Kontsevich:1997vb}, but given our AdS/CFT motivations, in this paper we consider those that correspond to Drinfel'd twists \cite{drinfeld_YBESolutions_1983}. Such twist-based star products come with a convenient twisted differential calculus \cite{Aschieri:2009zz}, and a notion of twisted symmetry \cite{Chaichian:2004za,Wess:2003da,Chaichian:2004yh}. To construct gauge theories compatible with these noncommutative structures, it is generally necessary to deform the usual notion of Hodge star \cite{Meier:2023kzt, Meier:2023lku}, or change perspective and realize the twist via active symmetry transformations on component fields \cite{Borsato:2026ajy}.\footnote{General approaches to noncommutative field and gauge theory are reviewed in \cite{Hersent:2022gry,Szabo:2025mxr}.} Where both applicable, the two approaches are equivalent.

The approach of \cite{Meier:2023kzt, Meier:2023lku} was originally restricted to twists based on the Poincar\'e algebra (plus internal symmetries), and extended to the Poincar\'e-Weyl algebra for scale-invariant theories in \cite{Borsato:2025jre}. For AdS/CFT and thus maximally supersymmetric Yang-Mills theory, however, we would like to consider general twists for superconformal symmetry. Such twists can in principle be tackled in the active-symmetry-transformation framework of \cite{Borsato:2026ajy}, which applies to the entire symmetry algebra of the undeformed theory under consideration. However, the implementation of this approach when twists involve supercharges, is subtle. In this paper we study the formulation of twist-noncommutative gauge theory in  $\mathcal{N}=1$ superspace, where supercharges have a simple (linear) action, following the approach of \cite{Meier:2023kzt, Meier:2023lku}.

In both approaches above, twists need to satisfy a unimodularity condition to guarantee cyclicity of the star product under an integral, essential in the overall construction.\footnote{This matches a related unimodularity condition governing Weyl invariance for Yang-Baxter deformed strings \cite{Borsato:2016ose}, and hence naturally fits our AdS/CFT motivations.} When restricted to twists based on bosonic generators (bosonic twists), this condition rules out the prototypical example of a non-abelian twist, the Jordanian twist. When working with superalgebras, however, Jordanian twists admit unimodular extensions \cite{vanTongeren:2019dlq,Borsato:2022ubq}, and studying their implementation is our main motivation. Our main example will be the unimodular Jordanian twist associated to the $r$ matrix  $r = -M_{30} \wedge (P_{0} + P_{3}) +i Q_{1} \wedge \bar{Q}_{1}$, but our results apply more broadly.

After recalling some basic facts about superspace and Drinfel'd twists, we start by discussing our minimal requirements on twists, those being that they lead to a star product which is cyclic under integration, and admits a suitable Hermitian conjugation. The cyclicity requirement translates to a ``weak cyclicity'' condition for the twist, and we show that every weakly cyclic twist admits a strongly cyclic representative in its equivalence class, i.e. a twist for which, under an integral, one star product can simply be removed.\footnote{In \cite{Borsato:2026ajy}, weakly cyclic and strongly cyclic twists are referred to as $\mathcal{R}$-unimodular and $\mathcal{F}$-unimodular, respectively.} For hermiticity it is sufficient to ask for unitarity of the twist \cite{Fiore:2008sj, Weber:2019}, and we show that for weakly cyclic twists, unitarity is also necessary. Moreover, any weakly cyclic unitary twist can be traded for a strongly cyclic version, for which the general Hermitian conjugation reduces to the standard undeformed one. At leading order in the deformation parameter, these two requirements translate to having an anti-Hermitian and unimodular classical $r$ matrix.\footnote{In terms of AdS/CFT and Yang-Baxter deformations, the additional requirement of anti-Hermiticity translates to reality of the string action.} Proving that any such $r$ matrix admits a cyclic and unitary twist is an open question. We explicitly find a suitable representative for our example Jordanian twist, and comment on other cases.

Given a twist fitting our requirements, we can readily construct twist-noncommutative versions of $\mathcal{N}=1$ gauge theories in superspace, the essential ingredient being the use of index-free covariant derivatives, which we show to have an undeformed product rule with respect to the star product. We also briefly discuss that the resulting theories have twisted symmetry in superspace, before moving on to a discussion of gauge fixing. We discuss how we can directly impose Wess-Zumino gauge for purely bosonic twists, and how this leads to star-product versions of the conventional residual gauge transformations and component-field supersymmetry transformations. For twists that involve supercharges, we discuss how it is formally still possible to fix Wess-Zumino gauge, but also that this leaves an action with infinitely many interaction vertices of arbitrary order, as well as convoluted $\star$-gauge and supersymmetry transformations of the component fields. As a consistency check on our construction, we reproduce the actions of \cite{Meier:2023kzt} for purely bosonic twists, including the deformed Hodge star operation, implicitly.

We also discuss how our superspace formulation admits a planar equivalence theorem as in \cite{Meier:2023kzt}, showing that internal star products drop out of planar diagrams, now in the context of supergraphs. This provides a natural approach to study the planar limit of twist-noncommutative versions of SYM for twists involving supercharges. Finally, while our general discussion focused on general $\mathcal{N}=1$ theories with super-Poincar\'e invariance, we discuss how our construction can be extended to include dilatations by appropriately factoring the integration measure, compensated by dressing fields with Grassmann variables.\footnote{These extra Grassmann variables effectively reproduce the auxiliary ``basis scale'' used in  \cite{Borsato:2025jre} to track the scaling dimensions of fields.} By including scale transformations, we can consider the unimodular extension of the simple $D \wedge (P_{0} + P_{3})$ Jordanian twist for light-cone $\kappa$-Minkowski space \cite{Borowiec:2008uj}, i.e. we provide a formulation of $\mathcal{N}=1$ gauge theory on the corresponding light-cone $\kappa$-Minkowski space.


\section{\texorpdfstring{$\mathcal{N}=1$}{N=1} gauge theory in superspace}
\label{sec:superspace}

We begin by briefly recalling the formulation of (undeformed) gauge theory in $\mathcal{N}=1$ superspace \cite{Wess:1992cp, Gates:1983nr}.\footnote{We refer to app.~\ref{app:conventions} for our conventions.} Four-dimensional $\mathcal{N}=1$ Minkowski superspace is the supermanifold $\mathbb{R}^{4|4}$, described by coordinates 
\begin{equation}
    z^{A} = (x^{\mu}, \theta^{\alpha}, \Bar{\theta}^{\dot{\alpha}}), \quad \mu = 0,\dots, 3, \quad \alpha,\dot{\alpha} = 1,2.
\end{equation}
Here $\theta^{\alpha}$ and $\Bar{\theta}^{\dot{\alpha}}$ are Grassmann-odd coordinates transforming, respectively, in the $(\frac{1}{2},0)$ and $(0,\frac{1}{2})$ representations of $\mathrm{SL}(2,\mathbb{C})$. In Lorentzian signature they are related by complex conjugation 
\begin{equation}
    (\theta^{\alpha})^{\dagger} = \Bar{\theta}^{\dot{\alpha}}.
\end{equation}

\subsection{Field content}

Given a Lie algebra $\mathfrak{g}$, superfields $\Xi(z)$ are $\mathfrak{g}$-valued functions of superspace that should be understood in terms of their (finite) power series expansions in $\theta$ and $\Bar{\theta}$. Superfields form linear representations of the super-Poincaré algebra, in which supercharges act as differential operators 
\begin{equation}\label{eq:supercharges}
    \sqrt{2} Q_{\alpha} = \partial_{\theta^{\alpha}} - i \sigma_{\alpha\dot{\alpha}}^{\mu}\bar{\theta}^{\dot{\alpha}}\partial_{\mu}, \quad
    \sqrt{2} \Bar{Q}_{\dot{\alpha}} = -\partial_{\bar{\theta}^{\dot{\alpha}}} + i \theta^{\alpha}\sigma_{\alpha\dot{\alpha}}^{\mu}\partial_{\mu},
\end{equation}
where $\partial_{\theta^{\alpha}} := \frac{\partial}{\partial\theta^{\alpha}}$. Superspace thus provides a geometric realization of supersymmetry, with component fields appearing as the spacetime-dependent coefficients in the power series expansion of superfields. These generally highly reducible representations may be reduced through covariant constraints on the superfields, using the superspace covariant derivatives
\begin{equation}
D_{\alpha} = \partial_{\theta^{\alpha}} + i\sigma_{\alpha\dot{\alpha}}^{\mu}\bar{\theta}^{\dot{\alpha}}\partial_{\mu}, \quad
 \bar{D}_{\dot{\alpha}} = -\partial_{\bar{\theta}^{\dot{\alpha}}} - i \theta^{\alpha}\sigma_{\alpha\dot{\alpha}}^{\mu}\partial_{\mu}.
\end{equation}
These anticommute with the supercharges, $\{D_{\alpha},Q_{\beta}\} = \{D_{\alpha}, \bar{Q}_{\dot{\beta}}\} =\{\bar{D}_{\dot{\alpha}}, Q_{\beta}\} = $ \linebreak[4] $ \{\bar{D}_{\dot{\alpha}}, \bar{Q}_{\dot{\beta}}\} = 0$. Two types of superfields are of special importance: \emph{chiral} superfields and \emph{vector} superfields, giving rise, respectively, to matter and gauge component multiplets. All supersymmetric renormalizable matter and gauge Lagrangians may be built out of these classes of superfields \cite{Wess:1992cp}. 

Chiral superfields $\Phi(z)$ are defined to satisfy the constraint 
\begin{equation}\label{eq:chiralityconstraint}
\bar{D}_{\dot{\alpha}}\Phi = 0.
\end{equation} 
Given that $\bar{D}_{\dot{\alpha}}$ is a graded derivation, linear combinations and products of chiral superfields are again chiral. A change of variables to chiral coordinates $(y,\theta,\bar{\theta})$, where $y^{\mu} := x^{\mu} + i\theta\sigma^{\mu}\bar{\theta}$, leads to $\bar{D}_{\dot{\alpha}} = -\partial_{\bar{\theta}^{\dot{\alpha}}}$, such that \eqref{eq:chiralityconstraint} becomes a holomorphic constraint and is solved by any field of the form $\Phi = \Phi(y,\theta)$, i.e., 
\begin{equation}
\begin{aligned}
    \Phi &=\phi(y)+\sqrt{2} \theta \psi(y)+\theta^2 F(y) \\ 
    &=\phi(x)+i\theta \sigma^\mu \bar{\theta} \partial_\mu \phi(x)-\frac{1}{4} \theta^{2}\bar{\theta}^{2} \square \phi(x)  +\sqrt{2} \theta \psi(x)-\frac{i}{\sqrt{2}} \theta^{2} \partial_\mu \psi(x) \sigma^\mu \bar{\theta}+\theta^{2} F(x),
\end{aligned}
\end{equation}
where $(\phi, \psi, F)$ is the associated component-field multiplet. Vector superfields $V(z)$ are defined by the reality constraint $V^{\dagger} = V$. Their component-field expansion may be written, in $x$-coordinates, as 
\begin{equation}\label{eq:gaugemultiplet}
\begin{aligned}
V &=  C+i\theta \chi+i\bar{\theta} \bar{\chi}+\frac{i}{2} \theta^2(M+i N)+\frac{i}{2} \bar{\theta}^2(M-i N)-\theta \sigma^\mu \bar{\theta} A_\mu \\
& +i\theta^2 \bar{\theta}\left(\bar{\lambda}+\tfrac{i}{2} \bar{\sigma}^\mu \partial_\mu \chi\right)-i\bar{\theta}^2 \theta\left(\lambda-\tfrac{i}{2} \sigma^\mu \partial_\mu \bar{\chi}\right)+\frac{1}{2} \theta^2 \bar{\theta}^2\left(D-\tfrac{1}{2} \square C\right),
\end{aligned}
\end{equation}
for real scalars $C,D,M,N$, the familiar vector boson $A_{\mu}$, and Weyl spinors $\chi^{\alpha}, \lambda^{\alpha}$. The combination 
\begin{equation}\label{eq:spinorfieldstrength}
    W_\alpha=-\frac{1}{4} \bar{D}^2 \Sigma_\alpha, \quad \Sigma_\alpha=\ee^{-V} D_\alpha \ee^V,
\end{equation}
is chiral, as $\bar{D}_{\dot{\beta}}\bar{D}^{2} = 0$, and constitutes the field-strength spinor. 

\subsection{Gauge invariant actions}

Gauge transformations are parametrized by a $\mathfrak{g}_{\mathbb{C}}$-valued chiral superfield $\Lambda(y,\theta)$ \cite{Tong:SUSY, Luty:1995sd} and are defined, on vector superfields, by 
\begin{equation}\label{eq:gaugetransfv}
    \ee^V \longmapsto \ee^{V'} := \ee^{-i \Lambda^{\dagger}} \ee^V \ee^{i \Lambda}.
\end{equation}
It follows that the transformed exponential is Hermitian and that $W_{\alpha}$ transforms in the adjoint representation, that is, 
\begin{equation}\label{eq:adjointtransfW}
    W_\alpha \longmapsto \ee^{-i \Lambda} W_\alpha \ee^{i \Lambda} .
\end{equation}
Indeed, writing $U = \ee^{i\Lambda}$
\begin{equation}
\begin{aligned}
\Sigma_\alpha & \longmapsto U^{-1} \ee^{-V} \bar{U}^{-1} D_\alpha\left(\bar{U} \ee^V U\right) \\
& =U^{-1} \Sigma_\alpha U+U^{-1} D_\alpha U,
\end{aligned}
\end{equation}
where $D_{\alpha}$ acting on $\bar{U}$ vanishes by antichirality. Applying $\bar{D}^{2}$ to the second term gives zero, while the chiral factors $U^{\pm 1}$ can be taken through the barred derivatives, which yields \eqref{eq:adjointtransfW}. Consequently, the super Yang-Mills action
\begin{equation}\label{eq:sym}
    S_{\scriptscriptstyle\mathrm{SYM}}=\frac{1}{16 g^2} \int \mathrm{d}^6 z  \operatorname{Tr}\left(W^\alpha W_\alpha\right)+\text { h.c. }
\end{equation}
is gauge invariant and supersymmetric. Here, $\dd^{6}z = \dd^{4}y\,\dd^{2}\theta $ denotes the chiral integration measure, whereas $\dd^{8}z = \dd^{4}x\,\dd^{2}\theta \,\dd^{2}\bar{\theta}$ is the full integration measure. For chiral $\Xi(z)$,
\begin{equation}\label{eq:chiralintegral}
    \int  \dd^{6}z ~ \Xi(y,\theta) = \int \dd^{4}x~ \dd^{2}\theta ~\Xi(x,\theta,\bar{\theta})|_{\bar{\theta}=0}.
    \end{equation}
Supersymmetry of the action follows from the fact that the 
$\theta^2$ component of a chiral superfield transforms by a 
total spacetime derivative under the action of \eqref{eq:supercharges}. In the following, we set $g = 1$. 

A direct consequence of gauge invariance is that it can be used to reduce the number of component fields in the gauge multiplet \eqref{eq:gaugemultiplet}. Fixing Wess-Zumino (WZ) gauge removes $C,\chi, M,N$ and leaves 
\begin{equation}\label{undeformedWZgauge}
    V_{\scriptscriptstyle\mathrm{WZ}}=-\theta \sigma^\mu \bar{\theta} A_\mu+i \theta^2 \bar{\theta} \bar{\lambda}-i \bar{\theta}^2 \theta \lambda+\frac{1}{2} \theta^2 \bar{\theta}^2 D, \quad V_{\scriptscriptstyle\mathrm{WZ}}^3=0.
\end{equation}
We will come back to this gauge fixing in detail below. The nilpotency of $V_{\scriptscriptstyle\mathrm{WZ}}$ greatly simplifies the expression of the action in component fields, ensuring that only finitely many interaction terms appear. Supersymmetry does not, however, preserve WZ gauge, meaning that the remaining component fields do not form a representation of the supersymmetry algebra  by themselves.

Finally, we may also include gauge invariant matter. For fundamental and adjoint chiral superfields, we define, respectively, 
\begin{equation}\label{eq:fundamentalandadjoint}
\begin{aligned}
\Phi_{\mathrm{f}} & \longmapsto \mathrm{e}^{-i \Lambda} \Phi_{\mathrm{f}}, \hspace{2cm} & S_{\mathrm{f}} & =\int \mathrm{d}^8 z ~ \Phi_{\mathrm{f}}^{\dagger} \mathrm{e}^V \Phi_{\mathrm{f}}, \\
\Phi_{\mathrm{ad}} & \longmapsto \mathrm{e}^{-i \Lambda} \Phi_{\mathrm{ad}} \mathrm{e}^{i \Lambda}, & S_{\mathrm{ad}} & =\int \mathrm{d}^8 z ~\operatorname{Tr}\left(\Phi_{\mathrm{ad}}^{\dagger} \mathrm{e}^V \Phi_{\mathrm{ad}} \mathrm{e}^{-V}\right),
\end{aligned}
\end{equation}
whereas gauge-invariant mass and cubic interactions may be added through a holomorphic superpotential 
\begin{equation}\label{eq:superpotential}
    S_{\mathrm{pot}}=\int \mathrm{d}^6 z\left(\frac{1}{2} m_{i j} \Phi^i \Phi^j+\frac{1}{3} g_{i j k} \Phi^i \Phi^j \Phi^k\right)+\text { h.c. }.
\end{equation}
Here $\{\Phi^{i}\}_{i=1}^{n}$ denotes a collection of chiral superfields transforming in possibly different representations of the gauge group, while $m_{ij}$ and  $g_{ijk}$ are invariant coupling tensors.


\section{Drinfel'd-twisted structures}
\label{sec:hopf}

In this section we collect the algebraic structures that we will use in the deformation of supersymmetric gauge theories. In a general QFT, the symmetry data contains not only the symmetry algebra, but also its action on composite objects, where the action of symmetry generators on products of fields or multiparticle states, admits a clean description in the language of Hopf algebras. Upon deforming the Hopf algebra of symmetries, compatibility of its action on fields requires a similar deformation of the field algebra. This introduces a noncommutative \emph{star product} between superfields, that, through the general action of the super Lie derivative, may be extended to other differential-geometric structures. The resulting \emph{twisted} objects will be central in the construction of the deformed theories.

\subsection{Hopf superalgebras}

We start with an algebraic definition. A \emph{Hopf superalgebra} \cite{Carmeli:2011,Majid:1995} is a $\mathbb{Z}_{2}$-graded vector space $H$ equipped with even multilinear maps 
\begin{equation}
    m : H\otimes H \to H, \quad \eta: \mathbb{C}\to H, \quad \Delta: H \to H\otimes H, \quad \varepsilon: H \to \mathbb{C}, \quad S: H \to H,
\end{equation}
where the product $m$ and unit $\eta$ make $H$ into an associative (unital) superalgebra:
\begin{equation}
\begin{aligned}
    m \circ (m\otimes \idd) &= m \circ (\idd \otimes \, m), \\ 
    m \circ (\eta\otimes \idd) &= m \circ (\idd \otimes \, \eta) = \idd,
\end{aligned}
\end{equation}
while the coproduct $\Delta$ and counit $\varepsilon$ make it into a coassociative (counital) supercoalgebra: 
\begin{equation}
\begin{aligned}
     (\Delta\otimes \idd)\circ \Delta &=  (\idd \otimes \, \Delta)\circ \Delta, \\ 
     (\varepsilon\otimes \idd)\circ \Delta &=  (\idd \otimes \, \varepsilon) \circ \Delta = \idd.
\end{aligned}
\end{equation}
We will typically write $ab := m(a\otimes b)$ for $a,b\in H$. Compatibility between both structures is guaranteed by the conditions 
\begin{equation}\label{eq:compatibilityhopf}
    \Delta(ab) = \Delta(a)\Delta(b), \quad \Delta(\id) = \id\otimes \id, \quad \varepsilon(ab) = \varepsilon(a)\varepsilon(b), \quad \varepsilon(\id) = 1,
\end{equation}
for all $a,b\in H$ and $\id := \eta(1)$. The product on $H \otimes H$ is graded, i.e. for homogeneous elements 
\begin{equation}
(a \otimes b)(c \otimes d)=(-1)^{|b||c|} a c \otimes b d ,
\end{equation}
where $|a|=0$ for $a$ even and $|a|=1$ for $a$ odd. The antipode $S$ is required to satisfy 
\begin{equation}\label{eq:antipodeidentity}
    m \circ(S \otimes \mathrm{id}) \circ \Delta=\eta \circ \varepsilon=m \circ(\mathrm{id} \otimes S) \circ \Delta ,
\end{equation}
which, in particular, implies that $S$ is a graded anti-homomorphism 
\begin{equation}\label{eq:antihomomorantipode}
    S(a b)=(-1)^{|a||b|} S(b) S(a).
\end{equation}

In this paper we are generally concerned with the space of super-vector fields $\mathfrak{X}(\mathcal{M})$ on a supermanifold $\mathcal{M}$, which forms a Lie superalgebra with Lie bracket given by the graded commutator 
\begin{equation}\label{eq:gradedcomm}
    [X,Y\} := X \circ Y-(-1)^{|X||Y|} Y \circ X. 
\end{equation}
Our main focus is on the ($\mathcal{N}=1$) super-Poincaré algebra, realized via vector fields as in eqs. \eqref{eq:diffops}. The universal enveloping algebra of the super-Poincaré algebra carries a Hopf-superalgebra structure with
\begin{equation}\label{eq:hopfalgebrasp}
\begin{gathered}
\Delta(X)=X \otimes 1 + 1 \otimes X, \quad \varepsilon(X)=0, \quad S(X)=-X, \\
\Delta(1 )= 1 \otimes 1, \quad \varepsilon(1)=1, \quad S(1)= 1,
\end{gathered}
\end{equation}
defined on single generators $X$, extended to the universal enveloping algebra by properties \eqref{eq:compatibilityhopf} and \eqref{eq:antihomomorantipode}. The coproduct defined in \eqref{eq:hopfalgebrasp} encodes the Leibniz rule for the action of a differential operator on a product of fields.

More generally, an \emph{$H$-module} $V$ is a graded vector space, together with an action 
\begin{equation}
    \triangleright: H \otimes V \longrightarrow V, \quad h \otimes v \longmapsto h \triangleright v,
\end{equation}
such that $(h k) \triangleright v=h \triangleright(k \triangleright v)$ and $\id \triangleright v = v$. If $V$ and $W$ are $H$-modules, their tensor product is again an $H$-module, with action determined by
\begin{equation}
    h \triangleright(v \otimes w)=(-1)^{\left|h_{(2)}\right||v|}\left(h_{(1)} \triangleright v\right) \otimes\left(h_{(2)} \triangleright w\right), \quad \Delta(h)=h_{(1)} \otimes h_{(2)},
\end{equation}
where we use so-called \emph{Sweedler notation} for the coproduct. We see that the coproduct specifies how a symmetry acts on tensor products of representations. An algebra $\mathcal{A}$ which is at the same time an $H$-module is called an \emph{$H$-module algebra} if the action of $H$ is compatible with the multiplication and unit of the algebra. In particular,
\begin{equation}\label{eq:compatibility}
\begin{aligned}
h \triangleright(v w) & =(-1)^{\left|h_{(2)}\right||v|}\left(h_{(1)} \triangleright v\right)\left(h_{(2)} \triangleright w\right), \\
h \triangleright \id_{\mathcal{A}} & =\varepsilon(h) \id_{\mathcal{A}} .
\end{aligned}
\end{equation}
The algebra of superfields on $\mathcal{N}=1$ superspace introduced in section \ref{sec:superspace} is an example of an infinite-dimensional $H$-module algebra for the super-Poincaré(-universal-enveloping) algebra.

\subsection{Drinfel'd twists}

To deform the above, we consider a \emph{Drinfel'd twist} $\F$ \cite{Drinfeld:1983, Etingof:2000}
\begin{equation}
    \F \in (H \otimes H)\llbracket \xi \rrbracket, \quad \F=f^\alpha \otimes f_\alpha, \quad \bar{\F} := \F^{-1} =\bar{f}^\alpha \otimes \bar{f}_\alpha,
\end{equation}
where an implicit sum over $\alpha$ is understood. This twist has to satisfy the cocycle and normalization conditions
\begin{equation}\label{eq:twistconditions}
\begin{gathered}
(\F \otimes \id)(\Delta \otimes \idd) \F=(\id \otimes \F)(\idd \otimes \, \Delta) \F, \\
(\idd \otimes \, \epsilon) \F=(\epsilon \otimes \idd) \F=\id  ,
\end{gathered}
\end{equation}
and we take it to be \emph{even}. We also assume it can be expanded in a deformation parameter $\xi$ 
\begin{equation}
    \F= \id \otimes \id +\xi \F^{(1)}+\mathcal{O}\left(\xi^2\right),
\end{equation}
where the leading order term defines a \emph{classical} $r$ matrix
\begin{equation}
    r :=  \F^{(1)}_{\mathrm{op}}-\F^{(1)} \in H\wedge H,
\end{equation}
with $A_{\mathrm{op}}:= \tau(A)$ where $\tau$ is the graded permutation $\tau(a\otimes b) := (-1)^{|a||b|}b\otimes a$. The cocycle condition for $\F$ implies the classical Yang-Baxter equation (CYBE)
\begin{equation}
    \left[r_{12}, r_{13}\right\}+\left[r_{13}, r_{23}\right\}+\left[r_{12}, r_{23}\right\}=0 .
\end{equation}
A Drinfel'd twist exists for every classical $r$ matrix \cite{Drinfeld:1983}, discussed in \cite{Geer:2006} for superalgebras. Such twists can be used to deform our Hopf superalgebra $H \rightarrow H_{\F}$ by defining
\begin{equation}\label{eq:twistedcop}
\begin{aligned}
    \Delta_{\F}(h) &= \F\Delta(h)\bar{\F},  \\ 
    S_{\F}(h) &= u S(h) u^{-1},
\end{aligned}
\end{equation}
for $u = f^{\alpha}S(f_{\alpha})$, $h\in H$. The cocycle condition implies $\Delta_{\F}$ is coassociative. All twists in this paper will be built on the super-Poincaré(-Weyl) algebra.

\paragraph{Twisted product.} To be compatible with the action of $H_{\F}$ as in \eqref{eq:compatibility}, the multiplication $\mu: \mathcal{A}\otimes \mathcal{A} \to \mathcal{A}$ of an $H$-module algebra $\mathcal{A}$ must be deformed (twisted) as
\begin{equation}\label{eq:starproduct}
    \mu_{\F} := \mu\circ \bar{\F}.
\end{equation}
This makes $h\in H_{\F}$ act as 
\begin{equation}\label{eq:compatibility2}
\begin{aligned}
      h \triangleright \mu_{\F}(v\otimes w) &= h\triangleright (\mu \circ\bar{\F}\triangleright (v\otimes w)) \\ 
    &= \mu\circ\Delta(h)\circ \bar{\F} \triangleright (v\otimes w)  \\ 
    &= \mu\circ \bar{\F}\circ\Delta_{\F}(h) \triangleright (v\otimes w) \\ 
    &= \mu_{\F}\circ \Delta_{\F}(h)\triangleright(v\otimes w),
\end{aligned}
\end{equation}
where we used compatibility of the undeformed action. Thus, $(\mathcal{A}, \mu_{\F})$ constitutes an $H_{\F}$-module algebra, with associativity ensured by the cocycle condition. 

\paragraph{$\mathcal{R}$-matrix.} The twisted product is noncommutative. For a graded commutative $(\mathcal{A}, \mu)$, the noncommutativity of $\mu_{\F}$ is encoded in the quantum $R$-\emph{matrix}
\begin{equation}
    \mathcal{R} := \F_{\mathrm{op}}\bar{\F} = R^{\alpha}\otimes R_{\alpha}, 
\end{equation}
since $\mu\circ \tau  = \mu$, and hence 
\begin{equation}\label{eq:Rmatrixpropertygen}
\mu_{\F} = \mu \circ \Fbar = \mu\circ \Fbar_{\mathrm{op}}\circ \mathcal{R} = \mu_{\F}\circ \tau \circ \mathcal{R}.
\end{equation}
At leading order, we find the classical $r$ matrix  
\begin{equation}
    \Rmat = \id\otimes \id + \xi r + \mathcal{O}(\xi^{2}). 
\end{equation}
Moreover, $\mathcal{R}$ satisfies the quantum Yang-Baxter equation (QYBE)
\begin{equation}
    \mathcal{R}_{12} \mathcal{R}_{13} \mathcal{R}_{23}=\mathcal{R}_{23} \mathcal{R}_{13} \mathcal{R}_{12}.
\end{equation}

\paragraph{Twist representatives.} The twist implementing a given deformation is not unique \cite{Movshev:1993}. Twists related by a coboundary transformation
\begin{equation}\label{eq:coboundarytransf}
    \mathcal{F}^{(\omega)}=\left(\omega^{-1} \otimes \omega^{-1}\right) \mathcal{F} \Delta(\omega), \quad \omega=\id+\mathcal{O}(\xi)\in H, \quad |\omega| = 0,
\end{equation}
define isomorphic deformed Hopf algebras and can be regarded as different representatives of the same deformation class. The associated star products are related by 
\begin{equation}
    \Xi_{1}(z)\star_{\mathcal{F}^{(\omega)}}\Xi_{2}(z) = \omega^{-1}\triangleright ((\omega\triangleright \Xi_{1}(z))\star_{\mathcal{F}}(\omega\triangleright \Xi_{2}(z))).
\end{equation}

\paragraph{Example: Groenewold-Moyal.} We will denote the twisted product between (super)fields $\Xi_{1}$ and $\Xi_{2}$ by a star product
\begin{equation}
    \Xi_{1}(z)\star \Xi_{2}(z) := \mu_{\mathcal{F}}(\Xi_{1}\otimes \Xi_{2}).
\end{equation}
A famous example of such a star product is the Groenewold-Moyal one
\begin{equation}
    \Xi_{1}(z)\star \Xi_{2}(z) = \Xi_{1}(z) \Xi_{2}(z)+\left.\sum_{n=1}^{\infty} \frac{1}{n!}\left(-\frac{i \xi}{2}\right)^n\left(\Theta^{\mu \nu} \partial_\mu^x \partial_\nu^y\right)^n \Xi_{1}(x,\theta,\bar{\theta}) \Xi_{2}(y,\theta,\bar{\theta})\right|_{y=x},
\end{equation}
where $\Theta^{\mu\nu}$ is a constant antisymmetric matrix. It is associated to the twist 
\begin{equation}\label{eq:Groenewoldmoyaltwist}
    \mathcal{F}=\exp \left(-\tfrac{i \xi }{4} \Theta^{\mu \nu} P_\mu \wedge P_\nu\right).
\end{equation}
On superspace, this leads to the (anti)commutation relations 
\begin{equation}\label{eq:Groenewold-Moyal}
\begin{aligned}
    [x^{\mu}, x^{\nu}]_{\star} := x^{\mu}\star x^{\nu} - x^{\nu}\star x^{\mu} = -i\xi \Theta^{\mu\nu} \\ 
    \{\theta^\alpha, \theta^\beta\}_{\star}=\{\bar{\theta}^{\dot{\alpha}}, \bar{\theta}^{\dot{\beta}}\}_{\star}=\{\theta^\alpha, \bar{\theta}^{\dot{\beta}}\}_{\star}=0.
\end{aligned}
\end{equation}
Other twists can produce more involved noncommutative structures, and introduce non-anticommutativity in the Grassmann directions. Our main example below will illustrate both.

\subsection{Twisted exterior algebra}

Following the bosonic construction of \cite{Meier:2023kzt, Meier:2023lku, Borsato:2025jre}, we extend the deformation from the superfield module to the algebra of differential superforms on superspace \cite{Wess:1992cp}
\begin{equation}
    \Omega(\mathcal{M})=\bigoplus_{p \geq 0} \Omega^p(\mathcal{M}), \quad \mathcal{M} = \mathbb{R}^{4|4},
\end{equation}
where degree-$p$ superforms $\omega\in\Omega^{p}(\mathcal{M})$ may be expressed as\footnote{Unlike ordinary differential forms, there are no superforms of top degree, since $\dd\theta^{\alpha}\wedge \dd\theta^{\alpha}\neq 0$. Integration on supermanifolds requires additional structure; see e.g. \cite{Witten:2012bg}. In our later construction we will sidestep this complication.} 
\begin{equation}
    \omega =  \frac{1}{p!}\dd z^{A_{1}}\wedge\dots\wedge \dd z^{A_{p}} \omega_{A_{1}\dots A_{p}}(z). 
\end{equation}
 Multiplication of superforms is given by the wedge product $\mu(\omega\otimes\chi) = \omega\wedge\chi$. In particular, superfields constitute its degree-zero subalgebra $\Omega^{0}(\mathcal{M})$. In the following, $|\omega|$ denotes the total $\mathbb{Z}_{2}$ parity of the superform, obtained by adding the form degree and the Grassmann parity modulo two. 
 
 \paragraph{Twisted wedge.} Super-Poincaré generators $X$ act on superforms by means of the (super) Lie derivative \cite{Cartier:2002zp, Deligne:1999} \begin{equation}
     X \triangleright \omega:= \mathcal{L}_X \omega,
 \end{equation}
 defined for one superforms $\omega\in\Omega^{1}(\mathcal{M})$ as 
\begin{equation}\label{eq:defLieonforms}
    (\mathcal{L}_X \omega)(Y) = (-1)^{|X|(|Y|+1)}(X(\omega(Y)) - \omega([X,Y\}))  , \quad Y\in \mathfrak{X}(\mathcal{M}),
\end{equation}
and extended to higher-degree superforms $\omega,\chi\in\Omega(\mathcal{M})$ by the compatibility condition
\begin{equation}
    \mathcal{L}_X(\omega \wedge \chi)=\left(\mathcal{L}_X \omega\right) \wedge \chi+(-1)^{|X||\omega|} \omega \wedge\left(\mathcal{L}_X \chi\right) .
\end{equation}
Consequently, we can extend the deformation of eqn. \eqref{eq:starproduct} to the wedge product 
\begin{equation}
    \omega \wedge_{\star} \chi=\wedge(\bar{\mathcal{F}} \triangleright(\omega \otimes \chi)). 
\end{equation}
The latter reduces to the star product $\star$ for zero forms and makes $(\Omega(\mathcal{M}),\wedge_{\star})$ a twisted-super-Poincaré-module algebra. 

\paragraph{Star components.} Since the deformation leaves the underlying vector space $\Omega(\mathcal{M})$ unchanged, a $p$ superform may be expressed using ordinary or twisted products 
\begin{equation}
    \omega = \frac{1}{p!}\dd z^{A_{1}}\wedge\dots\wedge \dd z^{A_{p}} \omega_{A_{1}\dots A_{p}}(z) = \frac{1}{p!} \dd z^{A_{1}}\wedge_{\star}\dots\wedge_{\star} \dd z^{A_{p}} \star \omega_{A_{1}\dots A_{p}}^{\star}(z).
\end{equation}
This gives rise to the \emph{star components} $\omega_{A_{1}\dots A_{p}}^{\star}(z)$ of a superform $\omega$. Ordinary and star components may always be expressed in terms of each other by the action of the twist. 

\paragraph{Exterior derivative.} The exterior derivative graded commutes with Lie derivatives and thus with the action of the twist
\begin{equation}\label{eq:exteriordLie}
    [\dd, \mathcal{L}_{X}\} = 0,
\end{equation}
from where it follows that $\dd$ has an undeformed Leibniz rule with respect to the twisted wedge
\begin{equation}\label{undeformednessd}
    \dd\left(\omega \wedge_{\star} \chi\right)= \dd \omega \wedge_{\star} \chi+(-1)^{|\omega|} \omega \wedge_{\star} \dd \chi .
\end{equation}
 In order to make the action of the twist on differential forms explicit, it is useful to introduce the basis of supersymmetry-covariant derivatives 
 \begin{equation}\label{eq:basisone}
     D_{A} = (\partial_{\mu}, D_{\alpha}, \bar{D}_{\dot{\alpha}}) = (-iP_{\mu}, D_{\alpha}, \bar{D}_{\dot{\alpha}}),
 \end{equation}
 dual to the basis of one forms $\omega^{A} = (\omega^{\mu}, \omega^{\alpha}, \bar{\omega}^{\dot{\alpha}})$, with 
 \begin{equation}\label{eq:basisone2}
     \omega^\mu=\dd x^\mu-i \dd \theta \sigma^\mu \bar{\theta}-i \theta \sigma^\mu \dd \bar{\theta}, \quad \omega^\alpha=\dd \theta^\alpha, \quad \bar{\omega}^{\dot{\alpha}}=-\dd \bar{\theta}^{\dot{\alpha}} .
 \end{equation}
Then, the exterior derivative can be expressed as 
\begin{equation}
    \dd = \omega^{A}D_{A}. 
\end{equation}

\paragraph{Matrix representations.} The basis one forms $\omega^{A}$ span a finite-dimensional representation of the super-Poincaré algebra via 
\begin{equation}\label{eq:constantrep}
    \mathcal{L}_{X}\omega^{A} = X^{A}{}_{B}\omega^{B},
\end{equation}
for any super-Poincaré generator $X$, where $X^{A}{}_{B}$ is a constant matrix. This extends to the universal enveloping algebra and allows us to evaluate either one or both legs of $\Rmat$ in this representation,  as in \cite{Meier:2023kzt, Meier:2023lku}.  Evaluating the first leg, we obtain the matrix-valued differential operators
\begin{equation}\label{eq:reponeleg}
 \Rr^{A}{}_{B} := (-1)^{|\omega^{A}||R_{\alpha}|} (R^{\alpha})^{A}{}_{B}R_{\alpha}.
\end{equation}
For a superfield $\Xi(z)$, we then have
\begin{equation}
    \begin{aligned}
        \omega^{A}\star \Xi &= \mu\circ \Fbar \triangleright (\omega^{A}\otimes \Xi) \\ 
        &= \mu\circ \Fbar_{\mathrm{op}}\circ \F_{\mathrm{op}}\circ\Fbar \triangleright (\omega^{A}\otimes \Xi) \\ 
        &= \mu\circ\Fbar_{\mathrm{op}}\circ \Rmat \triangleright (\omega^{A}\otimes \Xi) \\ 
        &= (-1)^{|\omega^{A}||R_{\alpha}|}\mu\circ \Fbar_{\mathrm{op}} \triangleright ((R^{\alpha})^{A}{}_{B}\omega^{B}\otimes R_{\alpha}(\Xi)), 
    \end{aligned}
\end{equation}
where in the last step we made use of \eqref{eq:constantrep}. Since $(R^{\alpha})^{A}{}_{B}$ are constant coefficients, we may move them to the second argument, to arrive at the exchange rule 
\begin{equation}\label{eq:exchangerule}
        \omega^{A}\star\Xi = \mu\circ \Fbar_{\mathrm{op}} \triangleright (\omega^{B}\otimes \Rr^{A}{}_{B}(\Xi)) = (-1)^{|\omega^{A}||\Xi|}\Rr^{A}{}_{B}(\Xi)\star \omega^{B}.
\end{equation}
Further evaluating the second leg in \eqref{eq:reponeleg} gives rise to $\Rr^{A}{}_{C}{}^{B}{}_{D}$, a constant tensor, with
\begin{equation}\label{eq:doubleexchangerule}
    \omega^{A}\wedge_{\star} \omega^{B} = (-1)^{|\omega^{A}||\omega^{B}|}\Rr^{A}{}_{D}{}^{B}{}_{C}\omega^{C}\wedge_{\star}\omega^{D}.
\end{equation}
Analogous matrix representations can be defined for the inverse twist $\Fbar$, as well as for the inverse $\Rmat$-matrix. This allows us to invert the exchange rule \eqref{eq:exchangerule} 
\begin{equation}\label{eq:invexchangerule}
    \Xi \star \omega^{A} = (-1)^{|\Xi||\omega^{A}|}\omega^{B}\star \Rbr^{A}{}_{B}(\Xi), 
\end{equation}
with
\begin{equation}\label{eq:inverserelations}
\begin{aligned}
    \Rr^{A}{}_{C}(\Rbr^{B}{}_{A}(\Xi)) &= \delta^{B}_{C} ~\Xi, \\
    \Rbr^A{ }_C(\Rr^B{ }_A(\Xi))&=\delta^{B}_{C} ~\Xi, 
    \end{aligned}
\end{equation}
as proven in app.~\ref{app:rmatrix}. Lastly, as also shown there, $\Rr^{A}{}_{B}$ is block diagonal in its spacetime, spinor, and dotted-spinor indices, i.e., we have 
\begin{equation}\label{eq:diagonal}
X^{A}{}_{B} = \operatorname{diag}(X^{\mu}{}_{\nu}, X^{\alpha}{}_{\beta}, X^{\dot{\alpha}}{}_{\dot{\beta}} ).
\end{equation}


\section{Compatible twists}
\label{sec:compatible-twists}

Above we recalled how Drinfel'd twists prescribe deformations of the Hopf superalgebra of symmetries of a theory, as well as its corresponding representation modules, and defined some basic associated structures we will need below. In the case of super-Poincaré symmetry, any given Drinfel'd twist defines a noncommutative superspace. However, as in the bosonic setting \cite{Meier:2023kzt, Meier:2023lku, Borsato:2025jre}, not every deformation is equally suitable for gauge theories. Beyond associativity of the star product, guaranteed by the cocycle condition for any twist, we will require two further properties. First, the superspace integral should be cyclic with respect to the star product, as this underlies standard proofs of gauge invariance for adjoint superfields. Second, consistency of the gauge theory requires a reality structure (conjugation) compatible with the star product. Here we discuss the corresponding algebraic conditions on the twist and analyze how they behave under a change of twist representative, as in eqn. \eqref{eq:coboundarytransf}. We will identify a set of conditions sufficient for a twist class to contain an admissible representative and describe how we can attempt to construct such a representative. We will illustrate our considerations on the simplest unimodular Jordanian twist. 

\subsection{Minimal conditions}

\paragraph{Integral cyclicity.} The first condition we require is cyclicity of the star product under an integral, i.e., 
\begin{equation}\label{eq:integralcyclicity}
    \int \dd\mu~  \Xi_{1}(z)\star \Xi_{2}(z) = (-1)^{|\Xi_{1}||\Xi_{2}|}\int \dd\mu~ \Xi_{2}(z)\star\Xi_{1}(z)
\end{equation}
where  $\dd\mu\in\{\dd^{8}z, \dd^{6}z\}$ denotes either of the superspace measures introduced in section \ref{sec:superspace}. For $\dd\mu = \dd^{6}z$ the integrand is understood to be chiral, and for e.g. adjoint superfields this would hold under a trace. Integrating by parts on the left hand side, we find 
\begin{equation}
\begin{aligned}
    \int \dd \mu~ \Xi_{1}\star \Xi_{2} &= (-1)^{|\Xi_{1}||\bar{f}_{\alpha}|}  \int \dd \mu ~ \bar{f}^{\alpha}(\Xi_{1})\bar{f}_{\alpha}(\Xi_{2}) = \int \dd\mu ~\Xi_{1}S(\bar{f}^{\alpha})\bar{f}_{\alpha}\Xi_{2},
\end{aligned}
\end{equation}
where we used $|\bar{f}^{\alpha}| = |\bar{f}_{\alpha}|$ since the twist is even. Respectively, for the right hand side 
\begin{equation}
\begin{aligned}
    (-1)^{|\Xi_{1}||\Xi_{2}|}\int \dd\mu~ \Xi_{2}\star\Xi_{1} &= (-1)^{|\Xi_{1}||\Xi_{2}|+|\Xi_{2}||\bar{f}_{\alpha}|}\int \dd\mu~ \bar{f}^{\alpha}(\Xi_{2})\bar{f}_{\alpha}(\Xi_{1}) \\ 
    &= (-1)^{|\Xi_{1}||\Xi_{2}|}\int \dd\mu ~\Xi_{2}S(\bar{f}^{\alpha})\bar{f}_{\alpha}\Xi_{1} \\ 
    &= \int \dd\mu ~ S(\bar{f}^{\alpha})\bar{f}_{\alpha}(\Xi_{1}) \Xi_{2} \\ 
    &= \int \dd\mu ~ \Xi_{1}S(S(\bar{f}^{\alpha})\bar{f}_{\alpha})\Xi_{2}.
\end{aligned}
\end{equation}
Thus, defining
\begin{equation}
    \mathcal{C}(X) := m(S\otimes \idd)X =  \sum_{\alpha} S(x^{\alpha})x_{\alpha}, \quad X = \sum_{\alpha} x^{\alpha}\otimes x_{\alpha} \in (H\otimes H)\llbracket \xi \rrbracket,
\end{equation}
cyclicity of the integral \eqref{eq:integralcyclicity} holds whenever 
\begin{equation}\label{eq:weakcyclicitycondition}
    \mathcal{C}(\Fbar) = S(\mathcal{C}(\Fbar)),
\end{equation}
which we refer to as the \emph{weak cyclicity condition}. Expressing the classical $r$ matrix in a basis as  $r = r^{ij}t_{i}\wedge t_{j}$ and expanding the weak cyclicity condition to leading order, we find 
\begin{equation}\label{eq:unimodularity}
    r^{ij}[t_{i}, t_{j}\} = 0,
\end{equation}
which is precisely the  unimodularity condition for a Lie-superalgebra $r$ matrix. Thus, unimodularity of the $r$ matrix is a necessary condition for integral cyclicity.

A stronger condition that implies the latter and will prove useful below is 
\begin{equation}
    \mathcal{C}(\Fbar) = 1,
\end{equation}
which we call \emph{strong cyclicity}. By the previous derivation, it implies that a single star product may be removed under an integral, leaving quadratic terms undeformed
\begin{equation}
    \int \dd \mu ~\Xi_{1}\star \Xi_{2} = \int \dd \mu ~\Xi_{1}\Xi_{2}.
\end{equation}
Similarly, the antipode is undeformed, $S_{\mathcal{F}} = S$, since $u = f^{\alpha}S(f_{\alpha}) = \mathcal{C}(\Fbar)^{-1}$ \cite{Aschieri:2005yw, Borsato:2026ajy}.  

We may ask how these two related algebraic notions of cyclicity depend on the choice of twist representative, per eqn. \eqref{eq:coboundarytransf}. While weak cyclicity is a property of the entire class, strong cyclicity depends on the representative. Nevertheless, it can always be achieved through a coboundary transformation. Namely, we have the following:
\begin{lemma}\label{lemma1}
    Weak cyclicity is invariant under coboundary transformations.
\end{lemma}
\begin{proof}
For any even $X = x^{\alpha}\otimes x_{\alpha} \in H\otimes H$ and even $h,g\in H$
with $\varepsilon(g) = 1$, one finds 
\begin{equation}\label{eq:intermlemma1}
    \mathcal{C}(\Delta(g) X (h\otimes h)) = S(h)\mathcal{C}(X) h.
\end{equation}
Indeed, 
\begin{equation}
\begin{aligned}
\mathcal{C}(\Delta(g) X(h \otimes h)) & =(-1)^{|g_{(2)}|| x^\alpha |} S(g_{(1)} x^\alpha h) g_{(2)} x_\alpha h \\
& =S(h) S(x^\alpha) S(g_{(1)}) g_{(2)} x_\alpha h \\
& =S(h) \mathcal{C}(X) h,
\end{aligned}
\end{equation}
where we used $|g_{(1)}| = |g_{(2)}|$, \eqref{eq:antihomomorantipode}, as well as the antipode identity \eqref{eq:antipodeidentity}, which gives 
\begin{equation}
    S(g_{(1)})g_{(2)} = \varepsilon(g)\id = \id. 
\end{equation}
Applying \eqref{eq:intermlemma1} to $X = \Fbar$, $h = g^{-1} = \omega$ gives 
\begin{equation}\label{eq:intermlemma2}
    \mathcal{C}(\Fbar^{(\omega)}) = \mathcal{C}(\Delta(\omega^{-1})\Fbar (\omega\otimes\omega)) = S(\omega)\mathcal{C}(\Fbar)\omega
\end{equation}
and using $S^{2} = \idd $
\begin{equation}
    S(\mathcal{C}(\Fbar^{(\omega)})) = S(\omega)S(\mathcal{C}(\Fbar))\omega.
\end{equation}
Therefore, $\mathcal{C}(\Fbar^{(\omega)}) = S(\mathcal{C}(\Fbar^{(\omega)}))$ holds if and only if $\mathcal{C}(\Fbar) = S(\mathcal{C}(\Fbar))$. A similar discussion of this fact can be found in \cite{Borsato:2026ajy}, where weak cyclicity is referred to as $\mathcal{R}$-unimodularity.

\end{proof}

\begin{lemma}\label{lemma2}
    Every weakly cyclic twist class admits a strongly cyclic representative.
\end{lemma}
\begin{proof}
Since $\mathcal{C}(\Fbar) = 1 + \mathcal{O}(\xi)$, we can define the formal inverse square root $\mathcal{C}(\Fbar)^{-1/2}$. Consider then the cochain 
\begin{equation}\label{eq:rsymmcochain}
    \omega_{r} = \mathcal{C}(\Fbar)^{-1/2}.
\end{equation}
Weak cyclicity together with linearity and antimultiplicativity of the antipode lead to 
\begin{equation}
    S(\omega_{r}) = \omega_{r}.
\end{equation}
Now, after a coboundary transformation by $\omega_{r}$, the twist $\F^{(\omega_{r})}$ is strongly cyclic, as 
\begin{equation}
\begin{aligned}
\mathcal{C}(\bar{\mathcal{F}}^{(\omega_{r})}) & =S(\omega_{r}) \mathcal{C}(\bar{\mathcal{F}}) \omega_{r} \\
& =\mathcal{C}(\Fbar)^{-1/2} \mathcal{C}(\Fbar) \mathcal{C}(\Fbar)^{-1/2} \\
& =1 ,
\end{aligned}
\end{equation}
where we used equation \eqref{eq:intermlemma2}.
\end{proof}
We refer to $\omega_{r}$ as an \emph{$r$-symmetrizing cochain}. A Drinfel'd twist is said to be \emph{locally $r$-symmetric} when its leading order term is proportional to the classical $r$ matrix, i.e., 
\begin{equation}
    \F = 1\otimes 1 - \frac{\xi}{2}r + \mathcal{O}(\xi^{2}).
\end{equation}
Given an arbitrary twist, a coboundary transformation by $\omega_{r}$ produces an $r$-symmetric representative \cite{Tolstoy:2008zz}. Hence, assuming weak cyclicity, Lemma \ref{lemma2} not only implies that strong cyclicity has $r$ symmetry as a necessary condition as remarked in \cite{Meier:2023lku, Borsato:2026ajy}, but that it can always be achieved via an $r$-symmetrizing cochain. \vspace{5pt}

\paragraph{Twist unitarity.} The super-Poincaré algebra is endowed with a real structure, defined by an antilinear involution $\dagger$. This extends to the universal enveloping algebra and its representation modules, where it provides the usual notion of Hermitian conjugation used in field theories. Reality conditions on fields and actions rely on the compatibility of the product and $\dagger$, which is not guaranteed upon deformation. Consequently, our star products need to satisfy the \emph{hermiticity condition}
\begin{equation}\label{eq:twistedhermiticity}
    (\Xi_{1}\star \Xi_{2})^{\dagger_{\F}} = (-1)^{|\Xi_{1}||\Xi_{2}|} ~ \Xi_{2}^{\dagger_{\F}}\star \Xi_{1}^{\dagger_{\F}},
\end{equation}
for a suitable notion of twisted conjugation $\dagger_{\F}$ on the superfield module. A related notion is that of a \emph{unitary twist}
\begin{equation}\label{eq:unitarity}
    \F^{\dagger} = \Fbar.
\end{equation}
Unlike weak cyclicity, hermiticity and unitarity depend on the chosen twist representative. Assuming unitarity of the twist, one can always define
\begin{equation}\label{eq:twistedconjugation}
    \Xi^{\dagger_{\F}} := S(u) \triangleright \Xi^{\dagger}, \quad \quad u = \mathcal{C}(\Fbar)^{-1}, 
\end{equation}
such that $\dagger_{\F}$ defines a consistent conjugation operation satisfying \eqref{eq:twistedhermiticity}, as proven in \cite{Fiore:2008sj,Weber:2019}.
Conversely, if we further assume weak cyclicity, we arrive at the following lemma: 
\begin{lemma}
    For a weakly cyclic twist $\F$, unitarity of $\F$ is equivalent to hermiticity of the star product with respect to the twisted conjugation $\dagger_{\mathcal{F}}$.
\end{lemma}
\begin{proof}
    Assuming unitarity, \eqref{eq:twistedconjugation} defines a consistent conjugation operation such that \eqref{eq:twistedhermiticity} holds, as shown in \cite{Fiore:2008sj,Weber:2019}. For the converse direction, assume \eqref{eq:twistedhermiticity} holds for a map $\dagger_{\F}$ defined as in \eqref{eq:twistedconjugation}. Algebraically, this implies, for the left hand side 
    \begin{equation}
    \begin{aligned}
        (\Xi_{1}\star\Xi_{2})^{\dagger_{\F}} &= S(u)\triangleright \left[\mu\left( \Fbar \triangleright (\Xi_{1}\otimes \Xi_{2}) \right)\right]^{\dagger} \\ &= u \triangleright \mu_{\mathrm{op}}\left( (S\otimes S)(\Fbar^{\dagger})\triangleright (\Xi_{1}^{\dagger}\otimes \Xi_{2}^{\dagger}) \right) \\ 
        &= \mu_{\mathrm{op}} \left(\Delta(u)\circ (S\otimes S)(\Fbar^{\dagger})\triangleright (\Xi_{1}^{\dagger}\otimes \Xi_{2}^{\dagger})\right) \\ 
        &= (-1)^{|\Xi_{1}||\Xi_{2}|} ~\mu \left(\Delta(u)\circ (S\otimes S)(\Fbar^{\dagger}_{\mathrm{op}})\triangleright (\Xi_{2}^{\dagger}\otimes \Xi_{1}^{\dagger})\right), 
    \end{aligned} 
    \end{equation}
where $\mu_{\mathrm{op}} := \mu\circ\tau$ and we used weak cyclicity, the identity $(X\triangleright \Xi)^{\dagger} = S(X)^{\dagger}\triangleright \Xi^{\dagger}$ \cite{Fiore:2008sj}, as well as \eqref{eq:compatibility}. Meanwhile, for the right hand side
\begin{equation}
\begin{aligned}
    (-1)^{|\Xi_{1}||\Xi_{2}|} ~ \Xi_{2}^{\dagger_{\F}}\star \Xi_{1}^{\dagger_{\F}} &= (-1)^{|\Xi_{1}||\Xi_{2}|} ~ \mu \left( \Fbar\circ (S(u)\otimes S(u))\triangleright (\Xi_{2}^{\dagger}\otimes\Xi_{1}^{\dagger})  \right) \\ 
    &= (-1)^{|\Xi_{1}||\Xi_{2}|} ~ \mu \left( \Fbar\circ (u \otimes u )\triangleright (\Xi_{2}^{\dagger}\otimes\Xi_{1}^{\dagger})  \right),
\end{aligned}
\end{equation}
such that 
\begin{equation}\label{eq:comp1}
    \Delta(u)\circ (S\otimes S)(\Fbar^{\dagger}_{\mathrm{op}}) = \Fbar \circ (u\otimes u). 
\end{equation}
On the other hand, by equation (2.17) of \cite{Majid:1995}, the cocycle condition for $\F$ implies
\begin{equation}
\label{eq:majidcocycleantipodeequation}
    \Delta(u) = \Fbar \circ (u\otimes u) \circ (S\otimes S)(\Fbar_{\mathrm{op}}), 
\end{equation}
and thus 
\begin{equation}\label{eq:comp2}
    \Delta(u)\circ (S\otimes S)(\F_{\mathrm{op}}) = \Fbar \circ (u\otimes u). 
\end{equation}
Comparing \eqref{eq:comp1} and \eqref{eq:comp2} one finds 
\begin{equation}
    \Fbar^{\dagger}_{\mathrm{op}} = \F_{\mathrm{op}} \quad \Rightarrow \quad \F^{\dagger} = \Fbar 
\end{equation}
and therefore $\F$ is unitary. In particular, the arguments of \cite{Fiore:2008sj, Weber:2019} show that the map $\dagger_{\F}$ defines a consistent notion of conjugation. 
\end{proof}

As a result, on top of weak cyclicity, we will require unitarity as a condition for an admissible twist. 

Importantly, the $r$-symmetrizing  transformation \eqref{eq:rsymmcochain} preserves unitarity, since $\mathcal{C}(\Fbar)$ (and thus $\omega_{r}$) is unitary for a weakly cyclic, unitary $\F$. This means that from a weakly-cyclic and unitary twist, we can always obtain a strongly cyclic unitary version, for which $u =1$ and the twisted conjugation \eqref{eq:twistedconjugation} reduces to the undeformed one, $\dagger_{\F}=\dagger$. Below we will present our results in this simpler strongly cyclic setting, but equivalent statements of course apply for weakly cyclic unitary twists with twisted conjugation $\dagger_{\F}$.

Of course, not all weakly cyclic twist classes admit a unitary representative. Antisymmetrizing the leading order expansion of the unitarity condition tells us that anti-hermiticity of the classical $r$ matrix, 
\begin{equation}
r^{\dagger} = -r,
\end{equation}
is a necessary condition for unitarity, one which cannot be affected by coboundary transformations (while unitarity of the twist at higher orders is affected, in particular at higher orders). Hence, any twist with non-anti-Hermitian $r$ matrix, e.g. the abelian $r = Q_{1}\wedge Q_{1}$, cannot be unitarized by a coboundary transformation. Unitarizing cochains have been considered in the quantum-group literature for twists associated to several anti-Hermitian $r$ matrices, in particular various (non-unimodular) Jordanian ones \cite{Borowiec:2003qa, Borowiec:2017apk, Borowiec:2018oam, Meljanac:2019qkg}. 

The leading order version of our requirements, namely unimodularity and anti-hermiticity of the classical $r$ matrix, precisely match the conditions selecting consistent deformed dual string backgrounds in the Yang-Baxter setting. Unimodularity ensures that the background satisfies the standard supergravity equations \cite{Borsato:2016ose}, whereas anti-hermiticity is required for reality of the string action \cite{vanTongeren:2019dlq, Borsato:2022ubq}. We are not aware of results establishing whether or not these classical conditions guarantee admissible twist quantizations. Let us now illustrate the above with an example.

\subsection{The simplest unimodular Jordanian twist}\label{subsec:4.2}

Consider the classical $r$ matrix 
\begin{equation}\label{eq:simplejordanianrmatrix}
    r = -M \wedge P + i Q\wedge \bar{Q},
\end{equation}
which is the simplest unimodular Jordanian $r$ matrix in the super-Poincaré algebra, see the classification \cite{Borsato:2022ubq}. Here we denote $M := M_{30}$, $P := P_{0} + P_{3}$, $Q := Q_{1}$ and $\bar{Q} := \bar{Q}_{1}$, with underlying algebra 
\begin{equation}
\begin{gathered}
[M, P] = P, \quad \{Q, \bar{Q}\} = -i P,  \quad [M, Q] = \frac{1}{2}Q, \quad [M, \bar{Q}] = \frac{1}{2}\bar{Q} \\ 
 M^{\dagger} = -M, \quad P^{\dagger} = P,  \quad Q^{\dagger} = \bar{Q}, \quad \bar{Q}^{\dagger} = Q. 
\end{gathered}
\end{equation}
See app.~\ref{app:conventions} for our conventions on the super-Poincaré algebra. This $r$ matrix is unimodular as in eqn. \eqref{eq:unimodularity}, and anti-Hermitian.  

The corresponding leading order noncommutative superspace structure is
\begin{equation}
\begin{gathered}
[x^{+}, x^{-}]_{\star} = 2i\xi x^{-}, \quad [x^1, x^2]_{\star} = \xi\bar{\theta}^{2}\theta^{2}, \quad [x^{+}, x^{i}]_{\star} = \xi(\bar{\theta}^{1}\theta^{2}\sigma^{i}_{21}-\bar{\theta}^{2}\theta^{1}\sigma^{i}_{12}), 
\\ 
[x^{+}, \theta^{2}]_{\star} = i\xi\theta^{2}, \quad [x^{+}, \bar{\theta}^{2}]_{\star} = i\xi\bar{\theta}^{2}, \quad
[x^{i}, \theta^1]_{\star} = -\tfrac{\xi}{2}\sigma^{i}_{21}\theta^{2}, \quad [x^{i}, \bar{\theta}^{1}]_{\star} = -\tfrac{\xi}{2}\sigma^{i}_{12}\bar{\theta}^{2}, 
\\ 
\{\theta^{1}, \bar{\theta}^{1}\}_{\star} = \tfrac{i\xi}{2},
\end{gathered}
\end{equation}
 where we introduced light-cone components $x^{\pm} = x^{0} \pm x^{3}$ and $i,j = 1,2$. All other graded commutators vanish. To our knowledge, this is the simplest non-anticommutative (twist) deformation of Lorentzian superspace. Other existing deformations are either non-associative \cite{Nazaryan:2004xw}, or use twists built on vector fields outside the symmetry algebra \cite{Dimitrijevic:2007cu}. In Euclidean signature, nilpotent anticommuting supercharges exist, allowing the simpler case originally studied by Seiberg \cite{Seiberg:2003yz}, see also \cite{Ihl:2005zd}. 

The standard twist quantization for our $r$ matrix is \cite{Tolstoy:2007re}
\begin{equation}\label{eq:originalrep}
\begin{gathered}
    \F = \F_{\mathrm{F}}\F_{\mathrm{B}}, \\ 
     \F_{\mathrm{F}} = \exp \left(-i\xi Q\otimes \bar{Q} (1+\xi P)^{-1/2}\right), \quad \F_{\mathrm{B}} = \exp\left(M\otimes \ln(1+\xi P) \right).
\end{gathered}
\end{equation}
Direct computation, see app.~\ref{app:jordanian}, shows that
\begin{equation}
    \mathcal{C}(\Fbar)=(1-i \xi Q \bar{Q}) \ee^{\xi M P}=S(\mathcal{C}(\Fbar)).
\end{equation}
making $\mathcal{F}$ weakly, but not strongly, cyclic. Moreover, $\F$ is not unitary. We can attempt to transform to a strongly cyclic unitary twist by a coboundary transformation. Since the coboundary transformation to a strongly cyclic twist is guaranteed to preserve unitarity, but the reverse need not be true, we first consider unitarity.

We want to find a unitarizing cochain $\omega_{\mathrm{u}}$ so that
\begin{equation}
1 =(\F^{(\omega_{\mathrm{u}})})^{\dagger}\F^{(\omega_{\mathrm{u}})} = \Delta(\omegau^{\dagger})\F^{\dagger}((\omega_{\mathrm{u}}\omega_{\mathrm{u}}^{\dagger})^{-1}\otimes (\omega_{\mathrm{u}}\omega_{\mathrm{u}}^{\dagger})^{-1})\F\Delta(\omegau).
\end{equation}
Defining $v := (\omegau\omegau^{\dagger})^{-1} $, this implies 
\begin{equation}\label{interm4}
    \Delta(v) = \F^{\dagger}(v\otimes v)\F.
\end{equation}
Expanding $v = 1 + \xi v_{1} + \mathcal{O}(\xi^{2})$ and condition \eqref{interm4} to leading order gives 
\begin{equation}
\begin{aligned}
    \Delta(v_{1}) - v_{1}\otimes 1 - 1\otimes v_{1} &= (\F^{(1)})^{\dagger} + \F^{(1)} \\ 
    &= i(\Qb\otimes \Q -  \Q\otimes \Qb).
\end{aligned}
\end{equation}
A solution to this equation is given by $v_{1} = i\Qb\Q$, as 
\begin{equation}
\begin{aligned}
    \Delta(i\Qb\Q) = i\Delta(\Qb)\Delta(Q) &= i(\Qb\otimes 1 + 1\otimes \Qb)(Q\otimes 1 + 1\otimes \Q) 
    \\
    &=i(\Qb\Q\otimes 1 + \Qb\otimes \Q - \Q\otimes \Qb + 1\otimes \Qb\Q).
\end{aligned}
\end{equation}
As shown in app.~\ref{app:jordanian}, we need no higher order corrections, and 
\begin{equation}
    v = 1 +i\xi\Qb\Q
\end{equation}
is an exact (Hermitian) solution to \eqref{interm4}. Consequently, with \footnote{Indeed, $v^{-1} = \omega_{u}\omega_{u}^{\dagger}$ is by construction Hermitian, and therefore its formal square root $v^{-1/2}$ is also Hermitian. Defining $\omegau := v^{-1/2}$ one has $\omegau\omegau^{\dagger} = v^{-1/2}(v^{-1/2})^{\dagger} = v^{-1}$.} 
\begin{equation}\label{eq:explunitarizingcoch}
    \omega_{\mathrm{u}} := v^{-1/2} =  (1 + i\xi \bar{Q}Q)^{-1/2},
\end{equation}
we have our unitary weakly cyclic twist $\F^{(\omega_{\mathrm{u}})}$.\footnote{We originally found this cocycle by explicit perturbative analysis in Mathematica.} This can immediately be made strongly cyclic by the $r$-symmetrizing cochain of eqn. \eqref{eq:rsymmcochain} associated to $\F^{(\omega_{\mathrm{u}})}$, to give our final, strongly-cyclic unitary twist $\F^{(\omega_{\mathrm{u}})(\omega_{r})}$. Explicit computation, see app.~\ref{app:jordanian}, gives
\begin{equation}
    \omega_{r} = \exp \left[-\tfrac{\xi}{2}\left(M-\tfrac{1}{2}\right) P\right].
\end{equation}


\section{Deformed actions and $\star$-gauge invariance}
\label{sec:deformed-actions}

We now have the necessary ingredients to construct super-Poincaré-twist deformations of the $\mathcal{N}=1$ gauge theories reviewed in section \ref{sec:superspace}. We will define consistent notions of $\star$-gauge invariance for superfields, and build associated invariant actions that reduce to their undeformed counterparts when $\xi \to 0$. As in \cite{Meier:2023lku}, this process is simplified by identifying the appropriate reformulation of the undeformed theories in terms of suitable index-free fields. Indeed, using the half-form objects $s^\alpha$ introduced in \cite{Meier:2023kzt}, we construct an index-free spinor field strength $\mathscr{W}_{s}$, which directly leads to a noncommutative deformation of the SYM action. Next, we incorporate fundamental and adjoint matter fields, as well as their $\star$-gauge transformations. Combining these, we arrive at our primary application: a Drinfel'd-twist deformation of $\mathcal{N}=4$ SYM formulated in $\mathcal{N}=1$ superspace. We will also show that these deformed actions are invariant under twisted (super-)symmetry.    

\subsection{Noncommutative \texorpdfstring{$\mathcal{N}=1$}{N=1} super Yang-Mills}

As in the undeformed theory, the gauge multiplet is described by a real vector superfield 
\begin{equation}
    V^{\dagger} = V.
\end{equation}
Introducing the $\star$-exponential $\ee_{\star}^{V} := 1 + V + \frac{1}{2!}V\star V + \dots$, we define the $\star$-gauge transformation 
\begin{equation}\label{stargaugetransfv}
    \ee_{\star}^{V} \longmapsto \ee_{\star}^{V'}:=\ee_{\star}^{-i\Lambda^{\dagger}}\star \ee_{\star}^{V}\star \ee_{\star}^{i\Lambda}, \quad \quad \bar{D}_{\dot{\alpha}}\Lambda = 0,
\end{equation}
for chiral $\Lambda(y,\theta)\in \mathfrak{g}_{\mathbb{C}}$. Here, $V'$ is defined through the formal inverse of the $\star$-exponential 
\[
\log_{\star}(1+X) = \sum_{n=1}^{\infty}\frac{(-1)^{n+1}}{n} X^{\star n}
\]
Due to the hermiticity of the star product \eqref{eq:twistedhermiticity}, the transformed exponential remains real  
\begin{equation}
    (\ee_{\star}^{V'})^{\dagger} = \ee_{\star}^{V'},
\end{equation}
which implies that $(V')^{\dagger} = V'$ and the transformation is well-defined. Infinitesimally, 
\begin{equation}\label{eq:infinitesimalstargaugetransfv}
    \delta_{\Lambda} \ee_{\star}^{V} = -i\Lambda^{\dagger}\star\ee_{\star}^{V} + i\ee_{\star}^{V}\star\Lambda,
\end{equation}
such that
\begin{equation}
\begin{aligned}
    [\delta_{\Lambda_{1}}, \delta_{\Lambda_{2}}] ~\ee_{\star}^{V} = [i\Lambda_{1}, i\Lambda_{2}]_{\star}^{\dagger}\star \ee_{\star}^{V} + \ee_{\star}^{V}\star [i\Lambda_{1}, i\Lambda_{2}]_{\star}  
    = \delta_{i[\Lambda_{1}, \Lambda_{2}]_{\star}} \ee_{\star}^{V},
\end{aligned}
\end{equation}
where we introduced the $\star$-commutator $[v,w]_{\star} = v\star w - w\star v$, and used associativity and hermiticity of the star product. As usual, $\star$-gauge transformations do not necessarily close within $\mathfrak{g}_{\mathbb{C}}$. Indeed, for generators $T_{a}\in \mathfrak{g}$, 
\begin{equation}
\begin{aligned}
i{\left[\Lambda_1, \Lambda_2\right]_{\star}=} & \frac{i}{2}\left(\Lambda_1^a \star \Lambda_2^b+\Lambda_2^b \star \Lambda_1^a\right)\left[T_a, T_b\right] \\
& +\frac{i}{2}\left(\Lambda_1^a \star \Lambda_2^b-\Lambda_2^b \star \Lambda_1^a\right)\left\{T_a, T_b\right\} ,
\end{aligned}
\end{equation}
and in general $\{T_{a}, T_{b}\}\notin \mathfrak{g}$. Given our intended applications in AdS/CFT, we will focus on $\mathfrak{g} = \mathfrak{u}(N)$ with generators in the defining representation, where both commutators and anticommutators close in the same Hermitian basis. Other gauge algebras may be accommodated by passing to $\mathcal{U}(\mathfrak{g})$ \cite{Meier:2023lku, Jurco:2001rq}, with the apparent additional degrees of freedom eliminated perturbatively by means of the Seiberg-Witten map \cite{Seiberg:1999vs}. 

The next step is to consider a deformation of the field-strength spinor \eqref{eq:spinorfieldstrength}. First, we notice that the covariant derivatives $D_{\alpha}, \bar{D}_{\dot{\alpha}}$ appearing in $W_{\alpha}$ will generally carry a deformed coproduct $\Delta_{\F}(D_{\alpha}) \neq \Delta(D_{\alpha})$.\footnote{Since $D_{\alpha}$ is not an element of the super-Poincaré algebra, $\Delta_{\F}(D_{\alpha})$ denotes the twisted coproduct in the enlarged Hopf algebra of super vector fields $H = \mathcal{U}(\mathfrak{X}(\mathbb{R}^{4|4}))$. The twist itself is still restricted to the super-Poincaré setting of course.} For the purpose of building $\star$-gauge-invariant actions, it will be convenient to introduce a new set of derivatives $\mathscr{D}, \bar{\mathscr{D}}$ adapted to the star product, such that their Leibniz rules stay undeformed. To do so, we introduce left- and right-handed Weyl spinors $s^{\alpha}, \bar{s}^{\dot{\alpha}}$ and define 
\begin{equation}
    \Der_{s}\Xi := s^{\alpha}D_{\alpha}\Xi, \quad \Derb_{s}\Xi := (-1)^{|\Xi|}\bar{D}_{\dot{\alpha}}(\Xi)\bar{s}^{\dot{\alpha}}, \quad \ww_{s} := s^{\alpha}W_{\alpha}. 
\end{equation}
In that case,
\begin{equation}\label{eq:reformulationw}
\begin{aligned}
    \ww_{s} = s^{\alpha}W_{\alpha} &= -\frac{1}{4}\bar{D}^{2}(\ee^{-V}s^{\alpha}D_{\alpha}\ee^{V}) 
    = -\frac{1}{4}\bar{D}^{2}(\ee^{-V}\Der_{s} \ee^{V}) \\ 
    &= -\frac{1}{4}\int \dd^{2}\bar{t} ~\bar{D}^{2}(\ee^{-V}\Der_{s} \ee^{V})\bar{t}^{2} = \frac{1}{2}\int \dd^{2}\bar{t} ~\Derb_{t}^{2}(\ee^{-V}\Der_{s} \ee^{V}),
\end{aligned}
\end{equation}
where we use $t$ to denote a second set of auxiliary Weyl spinors, and we used 
\begin{equation}
\Derb^{2}_{t}\Xi = \Derb_{t}\Derb_{t}\Xi = \bar{D}_{\dot{\alpha}}\bar{D}_{\dot{\beta}}(\Xi) \bar{t}^{\dot{\beta}}\bar{t}^{\dot{\alpha}} = -\frac{1}{2}\bar{D}_{\dot{\alpha}}\bar{D}_{\dot{\beta}}(\Xi) \epsilon^{\dot{\alpha}\dot{\beta}}\bar{t}^{2} = -\frac{1}{2}\bar{D}^{2}(\Xi)\bar{t}^{2}.
\end{equation}
In terms of these derivatives, the undeformed SYM action \eqref{eq:sym} reads 
\begin{equation}
    S_{\scriptscriptstyle\mathrm{SYM}} = -\frac{1}{8}\int \dd^{6}z\int\dd^{2}s~\Tr(\ww_{s}\cdot \ww_{s}) + \mathrm{h.c.},
\end{equation}
as 
\begin{equation}
    \Tr(\ww_{s}\cdot \ww_{s}) = -s^{\alpha}s^{\beta}\Tr(W_{\alpha}W_{\beta}) = \frac{1}{2}\epsilon^{\alpha\beta}s^{2}\Tr(W_{\alpha}W_{\beta}) = -\frac{1}{2}\Tr(W^{\alpha}W_{\alpha})s^{2}.
\end{equation}
In order to determine the Leibniz rule of $\Der_{s}$, we remark that, since $s^{\alpha}$ and $\dd \theta^{\alpha}$ transform identically under the super-Poincaré algebra, the twist induces the same star-component decomposition in both cases. As proven in app.~\ref{app:rmatrix}, eqn. \eqref{eq:diagonal} then implies
\begin{equation}\label{eq:deformedcoproductDstar}
    \Delta_{\mathcal{F}}(D_{\alpha}^{\star}) = D_{\alpha}^{\star}\otimes 1 + \Rbr^{\beta}{}_{\alpha}\otimes D_{\beta}^{\star},
\end{equation}
and therefore 
\begin{equation}\label{eq:undeformednessder}
\begin{aligned}
    \Der_{s}(\Xi_{1}\star\Xi_{2}) &= s^{\alpha}\star D_{\alpha}^{\star}(\Xi_{1}\star\Xi_{2}) \\ 
    &= s^{\alpha}\star D_{\alpha}^{\star}(\Xi_{1})\star \Xi_{2} + (-1)^{|\Xi_1|} s^{\alpha}\star \Rbr^{\beta}{}_{\alpha}(\Xi_{1})\star D_{\beta}^{\star}(\Xi_{2}) \\ 
    &= s^{\alpha}\star D_{\alpha}^{\star}(\Xi_{1})\star \Xi_{2} + \Rr^{\alpha}{}_{\gamma}(\Rbr^{\beta}{}_{\alpha}(\Xi_{1}))\star s^{\gamma}\star D_{\beta}^{\star}(\Xi_{2}) \\ 
    &= s^{\alpha}\star D_{\alpha}^{\star}(\Xi_{1})\star \Xi_{2} + \Xi_{1}\star s^{\alpha}\star D_{\alpha}^{\star}(\Xi_{2}) \\ 
    &= \Der_{s}(\Xi_{1})\star \Xi_{2} + \Xi_{1}\star \Der_{s}(\Xi_{2}),
\end{aligned}
\end{equation}
where we used \eqref{eq:exchangerule} and \eqref{eq:inverserelations}. An analogous argument applies to $\bar{\Der}$, so that the Leibniz rule remains undeformed for both $\Der$ and $\bar{\Der}$. In this formulation, we can simply substitute every product in \eqref{eq:reformulationw} by a star product. Indeed, we introduce the deformed field-strength 
\begin{equation}
    \ww_{s} := \frac{1}{2}\int \dd^{2}\bar{t} ~\Derb_{t}^{2}(\ee_{\star}^{-V}\star \Der_{s} \ee_{\star}^{V}),
\end{equation}
which is still chiral due to the nilpotence of $\bar{D}_{\dot{\alpha}}$. Under $\star$-gauge transformations with $U = \ee_{\star}^{i\Lambda}$, we have 
\begin{equation}\label{eq:interm2}
\begin{aligned}
    \ee_{\star}^{-V}\star \Der_{s} \ee_{\star}^{V} \longmapsto & (U^{-1}\star \ee_{\star}^{-V}\star (U^{\dagger})^{-1})\star\Der_{s}(U^{\dagger}\star\ee_{\star}^{V}\star U) \\ 
    &= U^{-1}\star (\ee_{\star}^{-V}\star \Der_{s}(\ee_{\star}^{V}))\star U + U^{-1}\star \Der_{s}U.  
\end{aligned}
\end{equation}
Here, we used that $\Der_{s}U^{\dagger} = 0$. This follows from the hermiticity of the star product, which makes $(\ee^{i\Lambda}_{\star})^{\dagger} = \ee_{\star}^{-i\Lambda^{\dagger}}$, and \eqref{eq:undeformednessder}, that guarantees $\Der_{s}(\Lambda^{\dagger}\star \Lambda^{\dagger}\star\dots) = 0$. Moreover, the second term in \eqref{eq:interm2} is annihilated by  $\Derb_{t}^{2}$, as 
\begin{equation}
    \bar{\Der}_{t}^{2}(U^{-1}\star\Der_{s}U) = U^{-1}\star\bar{\Der}_{t}^{2}\Der_{s}U = U^{-1}\star [\bar{\Der}_{t}^{2}, \Der_{s}] U = 0,
\end{equation}
where the last equality follows from the superspace derivative algebra, see eqn. \eqref{eq:superspacederivativealgebra}. We thus obtain 
\begin{equation}
    \ww_{s} \longmapsto U^{-1}\star \ww_{s} \star U,
\end{equation}
i.e., $\ww_{s}$ transforms in the $\star$-adjoint. The deformed version of the SYM action \eqref{eq:sym} is hence given by 
\begin{equation}\label{eq:defsym}
    S_{\scriptscriptstyle\mathrm{SYM}} := -\frac{1}{8}\int \dd^{6}z \int \dd^{2}s ~ \Tr\left( \ww_{s}\star \ww_{s}\right) + \mathrm{h.c.}, 
\end{equation}
where cyclicity guarantees $\star$-gauge invariance.

\subsection{Matter superfields}

Adding chiral matter to the previous construction is considerably simpler, since the actions \eqref{eq:fundamentalandadjoint} and the superpotential interactions \eqref{eq:superpotential} contain no explicit superspace derivatives. Instead, they enter through the chirality constraints 
\begin{equation}
\bar{D}_{\dot{\alpha}}\Phi = 0,
\end{equation}
which must be preserved under $\star$-gauge invariance. Importantly, the space of chiral superfields is invariant under the action of the super-Poincaré algebra, due to the commutation relations \eqref{eq:commD1} and \eqref{eq:commD2}. This implies 
\begin{equation}\label{eq:chiralitypreservedusp}
    \bar{D}_{\dot{\alpha}}\Phi_{1} = \bar{D}_{\dot{\alpha}}\Phi_{2} = 0 \quad\quad \Rightarrow \quad\quad \bar{D}_{\dot{\alpha}}(\Phi_{1}\star\Phi_{2}) = 0.
\end{equation}
In particular, for a chiral gauge parameter $\Lambda\in\mathfrak{g}_{\mathbb{C}}$, both $U = \ee^{i\Lambda}_{\star}$ and $U^{-1} = \ee_{\star}^{-i\Lambda}$ are chiral. We can hence define the  fundamental and adjoint $\star$-gauge transformations
\begin{equation}\label{eq:stargaugematterdeformed}
    \Phi_{\mathrm{f}} \longmapsto U^{-1}\star \Phi_{\mathrm{f}}, ~~~~ \Phi_{\mathrm{ad}} \longmapsto U^{-1}\star \Phi_{\mathrm{ad}}\star U, 
\end{equation}
which preserve chirality by virtue of eqn. \eqref{eq:chiralitypreservedusp}. Introducing star products in the kinetic terms \eqref{eq:fundamentalandadjoint} produces 
\begin{equation}
    \begin{aligned}
        S_{\mathrm{f}}  &=\int \mathrm{d}^8 z ~ \Phi_{\mathrm{f}}^{\dagger} \star \mathrm{e}_{\star}^V \star \Phi_{\mathrm{f}}, \\
        S_{\mathrm{ad}}  &=\int \mathrm{d}^8 z ~\operatorname{Tr}\left(\Phi_{\mathrm{ad}}^{\dagger}\star \mathrm{e}^V_{\star} \star \Phi_{\mathrm{ad}} \star \mathrm{e}_{\star}^{-V}\right), 
        \end{aligned}
\end{equation}
and their $\star$-gauge invariance follows directly from eqs. \eqref{eq:stargaugematterdeformed} and \eqref{stargaugetransfv}, where weak cyclicity is required in the case of adjoint superfields. 

Regarding the superpotential interactions \eqref{eq:superpotential}, extra care is required for general matter representations, and interaction terms should be analyzed case by case. To illustrate this, consider a theory with three chiral superfields $\Phi_{\mathrm{f},i}$, $i=1,2,3$ transforming in the fundamental representation of $\mathrm{SU}(3)_{\mathbb{C}}\simeq \mathrm{SL}(3,\mathbb{C})$.\footnote{This is only intended as a toy example, since as we remarked before, $\mathfrak{su}(N)$ algebras are in principle excluded from our construction.} The Levi-Civita tensor $\epsilon_{abc}$ is an invariant tensor $\epsilon_{abc}\in \mathrm{Inv}(\mathbf{3}\otimes \mathbf{3} \otimes \mathbf{3})$, so the cubic interaction 
\begin{equation}\label{counterex}
     g\epsilon_{abc}\Phi_{\mathrm{f}, 1}^{a}\Phi_{\mathrm{f},2}^{b}\Phi^{c}_{\mathrm{f},3}
\end{equation}
is gauge invariant. Indeed, 
\begin{equation}
    \epsilon_{a b c}\left(U^{-1}\right)^a{ }_d\left(U^{-1}\right)^b{ }_e\left(U^{-1}\right)^c{ }_f=\epsilon_{d e f}, \quad U\in \mathrm{SL}(3,\mathbb{C}). 
\end{equation}
However, naively replacing the product in \eqref{counterex} with a star product, the $\star$-gauge transformation becomes 
\begin{equation}
    \epsilon_{abc}\Phi_{\mathrm{f}, 1}^{a} \star \Phi_{\mathrm{f},2}^{b} \star \Phi_{\mathrm{f},3}^{c}\longmapsto \epsilon_{abc} (U^{-1})^{a}{}_{d}\star  \Phi_{\mathrm{f}, 1}^{d} \star (U^{-1})^{b}{}_{e} \star  \Phi_{\mathrm{f},2}^{e} \star (U^{-1})^{c}{}_{f}\star\Phi^{f}_{\mathrm{f},3}, 
\end{equation}
which is not invariant. The noncommutativity of the star product makes the ordering of the fields and gauge parameters relevant. For our main goal of $\mathcal{N}=4$ SYM, with only adjoint fields, this does not pose a problem. Indeed, for a set $\{\Phi^{i}\}_{i=1}^{n}$ of adjoint superfields, it is straightforward to check that, assuming weak cyclicity, 
\begin{equation}
    S_{\text {pot }}=\int \mathrm{d}^6 z ~\Tr\left(\frac{1}{2} m_{i j} \Phi^i \star \Phi^j+\frac{1}{3} g_{i j k} \Phi^i \star \Phi^j \star \Phi^k\right)+\text { h.c. },
\end{equation}
is $\star$-gauge-invariant. Here, $m_{ij}$ and $g_{ijk}$ only contract the flavor labels, with the gauge indices contracted by the trace.

\subsection{Noncommutative \texorpdfstring{$\mathcal{N}=4$}{N=4} super Yang-Mills in superspace}

We may combine the above deformed gauge and matter sectors to build a noncommutative deformation of $\mathcal{N}=4$ SYM. Undeformed $\mathcal{N}=4$ SYM can be described in $\mathcal{N}=1$ superspace by a vector superfield $V$ and three chiral superfields $\Phi^{i}$, $i=1,2,3$, all of them transforming in the adjoint representation of the gauge group \cite{Grisaru:1979wc, Fayet:1978ig, Stelle:1982jq}. The three chiral multiplets contain the six real scalars and three of the four Weyl fermions of the $\mathcal{N}=4$ multiplet, as well as three complex auxiliary  fields. Correspondingly, in WZ gauge \eqref{undeformedWZgauge}, the vector superfield supplies the remaining fourth Weyl fermion, the gauge boson $A_{\mu}$, as well as an auxiliary  scalar. After eliminating the auxiliary  fields, one recovers the complete field content of the $\mathcal{N}=4$ theory. 

In this formulation only one of the four supersymmetries is manifest, together with the R-symmetry subgroup 
\begin{equation}\label{eq:residualrsymm}
    \mathrm{SU}(3)\times \mathrm{U}(1)_{\mathrm{R}} \subset \mathrm{SU}(4)_{\mathrm{R}},
\end{equation}
while the remaining three supersymmetries are hidden and realized on-shell. The undeformed action is given by 
\begin{equation}
\begin{gathered}
    S_{\mathcal{N}=4} = \frac{1}{16} \int \dd^{6}z \Tr(W^{\alpha}W_{\alpha}) + \mathrm{h.c.} + \int \dd^{8}z \Tr(\Phi_{i}^{\dagger}\ee^{V}\Phi^{i}\ee^{-V}) \\ 
    + \frac{\sqrt{2}}{3!}\int \dd^{6}z ~\epsilon_{ijk}\Tr(\Phi^{i}[\Phi^{j}, \Phi^{k}]) + \mathrm{h.c.},
\end{gathered}
\end{equation}
where we set the coupling constant $g=1$. The deformation of this action is now immediate and reads 
\begin{equation}
    \begin{gathered}
    S_{\mathcal{N}=4} = -\frac{1}{8}\int \dd^{6}z \int \dd^{2}s ~ \Tr\left( \ww_{s}\star \ww_{s}\right) + \mathrm{h.c.} + \int \dd^{8}z \Tr(\Phi_{i}^{\dagger}\star\ee_{\star}^{V}\star\Phi^{i}\star\ee_{\star}^{-V}) \\ 
    + \frac{\sqrt{2}}{3!}\int \dd^{6}z ~\epsilon_{ijk}\Tr(\Phi^{i}\star[\Phi^{j}, \Phi^{k}]_{\star}) + \mathrm{h.c.},
\end{gathered}
\end{equation}
giving a noncommutative and $\star$-gauge-invariant deformation of $\mathcal{N}=4$ SYM. Unlike in undeformed $\mathcal{N}=4$ SYM, where the $\mathfrak{u}(1)$ sector of $\mathfrak{u}(N)$ decouples, the introduction of star products generically couples the  $\mathfrak{su}(N)$ and $\mathfrak{u}(1)$ sectors \cite{Armoni:2000xr}.

\subsection{Twisted (super-)symmetry}

Finally, we turn to analyzing the global symmetries of our noncommutative actions. From our Groenewold-Moyal example \eqref{eq:Groenewold-Moyal} it is already clear that twisted theories will fail to be super-Poincaré invariant, as e.g. $\Theta^{\mu\nu}$ fixes specific directions in spacetime. In general, deforming by twist-star products preserves symmetries in a twisted sense instead \cite{Chaichian:2004za,Wess:2003da, Meier:2023lku}. Indeed, for a Lagrangian density of the form\footnote{For simplicity, we assume $\{\Xi_{1},\dots,\Xi_{n}\}$ are scalar superfields, although the same construction applies for superfields of different tensor type.}  
\begin{equation}\label{eq:deflagrangiandensity}
    \mathcal{L}  = \mu^{(n)}_{\F}(\Xi_{1}\otimes \dots \otimes \Xi_{n})= \Xi_{1}\star\dots \star\Xi_{n}
\end{equation}
the compatibility condition \eqref{eq:compatibility2} implies that a symmetry generator $X$, acting through its \emph{twisted} coproduct, gives 
\begin{equation}\label{eq:twistedsymmetry}
    \delta_{X}\mathcal{L} := \mu_{\mathcal{F}}^{(n)}\left(\Delta_{\F}^{(n)}(X)\triangleright (\Xi_{1}\otimes\dots\otimes \Xi_{n}) \right) = X\triangleright \mu_{\F}^{(n)}(\Xi_{1}\otimes \dots \otimes \Xi_{n}) = X\triangleright \mathcal{L},
\end{equation}
where $\Delta^{(n)} = (\Delta\otimes \idd^{\otimes (n-2)})\circ \Delta^{(n-1)}$ denotes the iterated coproduct. For a super-Poincaré vector field $X$, the right hand side is a total derivative in superspace, implying that our deformed actions are invariant under twisted super-Poincaré deformations.

Our construction can also accommodate internal symmetry algebras, such as flavor symmetry. In that case, the notion of twisted symmetry \eqref{eq:twistedsymmetry} extends to internal generators, with the invariance of action following from the invariant contraction of internal indices inside \eqref{eq:deflagrangiandensity}. 

The unbroken global symmetry of a given model is generated by the $X$ satisfying 
\begin{equation}
    [\Delta(X), \F] = 0.
\end{equation}
Their coproduct remains undeformed, such that twisted and conventional symmetries coincide. For instance, in our $\mathcal{N}=4$ SYM construction, the $\mathrm{SU}(3)$ factor of \eqref{eq:residualrsymm} would remain unbroken for super-Poincaré-based twists. Regarding the $\mathcal{N}=1$ R-charge, we have
\begin{equation}
   [R,P_{\mu}] = [R, M_{\mu\nu}] = 0, \quad [R,Q_{\alpha}] = -Q_{\alpha}, \quad [R, \bar{Q}_{\dot{\alpha}}] = \bar{Q}_{\dot{\alpha}},
\end{equation}
and thus the preservation of $\mathrm{U}(1)_{\mathrm{R}}$ may depend on the particular twist. It is preserved for our main Jordanian example.


\section{Component fields and \texorpdfstring{$\star$-Wess-Zumino}{star-Wess-Zumino} gauge}
\label{sec:star-wz}

Superspace plays a key role in our construction, as a natural geometrical framework for twists involving supercharges. For several reasons it is nevertheless desirable to understand the component field form of our theories. First, it provides a direct bridge to the bosonic twist construction of \cite{Meier:2023kzt, Meier:2023lku}, as well as the active transformation approach developed in \cite{Borsato:2026ajy}. Second, for the case of the gauge multiplet, it manifests the effects of gauge fixing on the independent spacetime degrees of freedom and determines how their  number, symmetries and interactions change under the deformation. In this section we formulate ordinary Wess-Zumino gauge in a way that admits a direct generalization to theories deformed by bosonic twists. We then derive the residual $\star$-gauge and supersymmetry transformations of the resulting gauge-fixed multiplet, matching the results of \cite{Meier:2023lku}. For twists containing supercharges we need to modify our approach, but WZ gauge can still be reached perturbatively in the deformation parameter, providing a formal component-field description also in the general twisted setting.

\subsection{Wess-Zumino gauge as a restriction problem}

As noted in section \ref{sec:superspace}, gauge symmetry may be used to reduce the number of independent components of the gauge multiplet $V$ \eqref{eq:gaugemultiplet}. A practical choice of gauge is the so-called Wess-Zumino gauge, which gives 
\begin{equation}\label{eq:repvexpansion}
    V_{\scriptscriptstyle\mathrm{WZ}}=-\theta \sigma^\mu \bar{\theta} A_\mu+i \theta^2 \bar{\theta} \bar{\lambda}-i \bar{\theta}^2 \theta \lambda+\frac{1}{2} \theta^2 \bar{\theta}^2 D, \quad V_{\scriptscriptstyle\mathrm{WZ}}^3=0.
\end{equation}
Introducing the restriction map 
\begin{equation}
    \rho: \Xi(x,\theta,\bar{\theta})  \longmapsto \Xi(x,\theta,0), 
\end{equation}
WZ gauge is characterized by $\rho(V) = 0$, or equivalently, $\rho(\ee^{V}) = 1$.\footnote{The bosonic, $\theta$, and $\theta^2$ components of this restriction map are the three conditions appearing in typical discussions of WZ gauge fixing, see eqn. 3.4.16a in \cite{Buchbinder:1998twe}, or e.g. section 4.2.a.2 of \cite{Gates:1983nr}. We could not find our precise discussion of WZ gauge fixing below in the literature, but there appears to be some relation to the geometric approach of \cite{Ivanov:1982yd}, reviewed in section 3.6.2 and 3.6.3 of \cite{Buchbinder:1998twe}.} This observation leads to a convenient way to fix WZ gauge for general (non-abelian) gauge groups. Indeed, a gauge transformation \eqref{eq:gaugetransfv} with chiral parameter $\Lambda$ reaches WZ gauge whenever   
\begin{equation}\label{eq:wzfixing1}
    1 = \rho ( \ee^{-i\Lambda^{\dagger}} \ee^{V} \ee^{i\Lambda}  ) = \rho(\ee^{-i\Lambda^{\dagger}})\rho(\ee^{V})\rho(\ee^{i\Lambda}) = S_{0}^{\dagger}HS,
\end{equation}
where we used that $\rho$ is a homomorphism, that is, $\rho(\Xi_{1}\Xi_{2}) = \rho(\Xi_{1})\rho(\Xi_{2})$ and defined 
\begin{equation}
    \begin{aligned}
        H(x,\theta) &:= \rho(\ee^{V}) = H_{0}(x) + \theta H_{1}(x) + \theta^{2}H_{2}(x), \\ 
        S(x,\theta) &:= \rho(\ee^{i\Lambda}) = S_{0}(x) + \theta S_{1}(x) + \theta^{2}S_{2}(x). 
    \end{aligned}
\end{equation}
For \eqref{eq:wzfixing1} to hold it is enough to choose $S = H^{-1}H_{0}^{1/2}$. In that case, $S_{0} = H_{0}^{-1/2}$ and thus $S_{0}^{\dagger} = S_{0}$. Hence, 
\begin{equation}
    S_{0}^{\dagger} H S = H_{0}^{-1/2}H(H^{-1}H_{0}^{1/2}) = 1,
\end{equation}
and $\rho(\Lambda)$ can be found by solving 
\begin{equation}\label{eq:interm6}
    \ee^{i\rho(\Lambda)} = H^{-1}H_{0}^{1/2} = \ee^{-\rho(V)}\ee^{C/2},
\end{equation}
where $C(x)$ is the zeroth-order component field in \eqref{eq:gaugemultiplet}. The solution to \eqref{eq:interm6} is given by the Baker-Campbell-Hausdorff formula 
\begin{equation}\label{eq:bch}
    i\rho(\Lambda_{\scriptscriptstyle\mathrm{WZ}}) = \operatorname{BCH}(-\rho(V), \frac{1}{2}C) = -\rho(V)+ \frac{1}{2}C - \frac{1}{4}[\rho(V),C] + \dots.
\end{equation}
Lastly, we need to extend $\rho(\Lambda_{\scriptscriptstyle\mathrm{WZ}})$ to a chiral gauge parameter outside the $\bar{\theta} = 0$ slice. This is achieved by promoting $x^{\mu} \to y^{\mu}$ in \eqref{eq:bch}, i.e., \footnote{We recall that chiral coordinates are represented by $(y,\theta,\bar{\theta})$. } 
\begin{equation}
    \rho(\Lambda_{\scriptscriptstyle\mathrm{WZ}})(x,\theta) \longmapsto \Lambda_{\scriptscriptstyle\mathrm{WZ}}(y,\theta) := \rho(\Lambda_{\scriptscriptstyle\mathrm{WZ}})(y,\theta).
\end{equation}
We may ask how this generalizes to the deformed setting, where the gauge transformation in \eqref{eq:wzfixing1} is replaced by a $\star$-gauge transformation \eqref{stargaugetransfv}. The above relies on $\rho$ being a homomorphism of the undeformed field algebra. In general, this will not be true for a supercharge-containing twist, as the action of supercharges changes the number of $\bar{\theta}$ variables. As we will see later, in such cases we need a more involved approach. For purely bosonic twists, however, we have  
\begin{equation}
    \rho(\Xi_{1}\star\Xi_{2}) = \rho(\Xi_{1})\star\rho(\Xi_{2}), 
\end{equation}
and the method described above goes through upon replacing products by star products. The corresponding $\star$-gauge transformation is given by the chiral promotion of\footnote{Associativity of the star product ensures that the formal BCH formula holds on the deformed field algebra \cite{Reutenauer:1993}.} 
\begin{equation}\label{eq:WZrestoring}
    i\rho(\Lambda_{\scriptscriptstyle\mathrm{WZ}}) = \operatorname{BCH}_{\star}(-\rho(V), \frac{1}{2}C) = -\rho(V)+ \frac{1}{2}C - \frac{1}{4}[\rho(V),C]_{\star} + \dots.
\end{equation}

\subsection{Residual \texorpdfstring{$\star$-gauge}{star-gauge} transformations}

In the case of bosonic twists, we can now determine the $\star$-gauge transformations that preserve this choice of gauge. For a gauge-transformed vector field $V'$, these are determined by requiring $\rho(V') = \rho(V) = 0$, which leads to 
\begin{equation}
1 = \rho(\ee_{\star}^{-i\Lambda^{\dagger}}\star\ee_{\star}^{i\Lambda}) = \rho(\ee_{\star}^{-i\Lambda^{\dagger}})\star\rho(\ee_{\star}^{i\Lambda})
\end{equation}
Defining 
\begin{equation}
    S(x,\theta) := \rho(\ee_{\star}^{i\Lambda}) = S_{0}(x) + \theta S_{1}(x) + \theta^{2} S_{2}(x),
\end{equation}
this implies 
\begin{equation}\label{eq:interm7}
   1 = S_{0}^{\dagger}\star S = S_{0}^{\dagger}\star(S_{0} + \theta S_{1} + \theta^{2} S_{2}).
\end{equation}
Given that the bosonic star product does not alter the number or type of Grassmann variables, comparison of independent Grassmann components on both sides of \eqref{eq:interm7} gives $S_{1} = S_{2} = 0$ and $S_{0}^{\dagger}\star S_{0} = 1$. Thus, the residual gauge freedom is parametrized by $\alpha(x)\in \mathfrak{g}$ with 
\begin{equation}
    S = \ee_{\star}^{i\alpha(x)}, \qquad \alpha(x)^{\dagger} = \alpha(x),
\end{equation}
and whose chiral completion is 
\begin{equation}\label{eq:resgaugetransf}
    \Lambda_{\scriptscriptstyle\mathrm{R}}(y,\theta) = \alpha(y) = \alpha(x) + i\theta\sigma^{\mu}\bar{\theta}\partial_{\mu}\alpha(x) - \frac{1}{4}\theta^{2}\bar{\theta}^{2} \square \alpha(x).
\end{equation}
In order to check how this residual gauge freedom acts at the level of component fields, let us now derive the transformation induced on $V$. For that, consider the infinitesimal transformation \eqref{eq:infinitesimalstargaugetransfv}
\begin{equation}\label{eq:interm8}
    \delta_{\Lambda} \ee^{V}_{\star} = -i \Lambda^{\dagger} \star \ee^{V}_{\star} + i \ee^{V}_{\star}\star \Lambda
\end{equation}
and the identity 
\begin{equation}\label{insert2}
    \ee_{\star}^{-V}\star\delta_{\Lambda} \ee_{\star}^{V} = \frac{1-\ee^{-\operatorname{ad}_{\star V}}}{\operatorname{ad}_{\star V}}\delta_{\Lambda} V,
\end{equation}
where $\operatorname{ad}_{\star V}(X) = [V,X]_{\star}$. Star multiplying by $\ee_{\star}^{-V}$ on the left of equation \eqref{eq:interm8}
\begin{equation}
    \ee_{\star}^{-V}\star\delta_{\Lambda} \ee_{\star}^{V} = -i \ee_{\star}^{-\operatorname{ad}_{\star V}}\Lambda^{\dagger} + i\Lambda
\end{equation}
and inserting the latter expression in \eqref{insert2} we find\footnote{Here we use the expansions 
\begin{equation}
    \begin{aligned}
        \frac{x}{1-e^{-x}} = 1 + \frac{x}{2} + \frac{x^{2}}{12} + \mathcal{O}(x^{6})  ~~~,~~~
        \frac{xe^{-x}}{1-e^{-x}} = 1 - \frac{x}{2} + \frac{x^{2}}{12} + \mathcal{O}(x^{6}).
    \end{aligned}
\end{equation}
} 
\begin{equation}\label{fullgaugetransfV}
\begin{aligned}
    \delta_{\Lambda} V &= i\frac{\operatorname{ad}_{\star V}}{1-e^{-\operatorname{ad}_{\star V}}}(\Lambda - \ee_{\star}^{-\operatorname{ad}_{\star V}}\Lambda^{\dagger}) \\ 
    &= i(\Lambda - \Lambda^{\dagger}) + \frac{i}{2}[V,\Lambda+\Lambda^{\dagger}]_{\star} + \frac{i}{12}[V,[V,\Lambda - \Lambda^{\dagger}]_{\star}]_{\star},
\end{aligned}
\end{equation}
where higher orders in $V$ vanish due to Grassmann nilpotency (cf.~\eqref{eq:repvexpansion}). For a residual gauge transformation \eqref{eq:resgaugetransf}, the term quadratic in $V$ also vanishes, as $\Lambda_{\scriptscriptstyle\mathrm{R}}-\Lambda^{\dagger}_{\scriptscriptstyle\mathrm{R}} \sim \mathcal{O}(\theta\bar{\theta})$. We thus end up with 
\begin{equation}\label{eq:resgaugetransfv}
\begin{aligned}
    \delta_{\Lambda_{\scriptscriptstyle\mathrm{R}}} V &= i(\Lambda_{\scriptscriptstyle\mathrm{R}} - \Lambda_{\scriptscriptstyle\mathrm{R}}^{\dagger}) + \frac{i}{2}[V,\Lambda_{\scriptscriptstyle\mathrm{R}}+\Lambda_{\scriptscriptstyle\mathrm{R}}^{\dagger}]_{\star}. 
    \\
    &= -2(\theta\sigma^{\mu}\bar{\theta})\partial_{\mu}\alpha(x) + i[V,\alpha(x)]_{\star}
\end{aligned}
\end{equation}

Now, we may insert the WZ gauge multiplet in \eqref{eq:resgaugetransfv} and deduce the induced component-field transformations. To do this, it is convenient to introduce star components in the expansion \eqref{eq:repvexpansion}, as
\begin{equation}
     V_{\scriptscriptstyle\mathrm{WZ}}= - \Theta^{\mu}_{\theta\bar{\theta}} \star A_{\mu}^{\star} - i \theta^{\alpha}\star\lambda^{\star}_{\alpha}\bar{\theta}^{2} + i\bar{\lambda}^{\star}_{\dot{\alpha}}\star\bar{\theta}^{\dot{\alpha}}\theta^{2} + \frac{1}{2}\theta^{2}\bar{\theta}^{2}D,
\end{equation}
where we defined the spinor basis form $\Theta^{\mu}_{\theta\bar{\theta}} := \theta\sigma^{\mu}\bar{\theta}$.\footnote{Note that, for bosonic twists, spinor basis forms induce the same star components as differential basis forms $\dd x^{\mu}$ do in \cite{Meier:2023lku}. Indeed, they are invariant under translations and transform under the vector representation of the Lorentz group.
} Then, we can directly read 
\begin{equation}
    \begin{aligned}
        \delta_{\Lambda_{\scriptscriptstyle\mathrm{R}}} A_{\mu}^{\star} &= 2\partial_{\mu}^{\star}\alpha + i (A_{\mu}^{\star}\star\alpha  - \Rbr^{\nu}{}_{\mu}(\alpha)\star A_{\nu}^{\star}), \\ 
        \delta_{\Lambda_{\scriptscriptstyle\mathrm{R}}} \lambda_{\alpha}^{\star} &= i(\lambda^{\star}_{\alpha}\star\alpha - \Rbr^{\beta}{}_{\alpha}(\alpha)\star \lambda_{\beta}^{\star}), \\ 
        \delta_{\Lambda_{\scriptscriptstyle\mathrm{R}}} D &= i[D,\alpha]_{\star},
    \end{aligned}
\end{equation}
where we used \eqref{eq:invexchangerule}. Introducing the differential form $A = \dd x^{\mu}\star A_{\mu}^{\star} = A_{\mu}\dd x^{\mu}$ and half-form $\lambda_{s} = s^{\alpha}\star\lambda_{\alpha}^{\star} = s^{\alpha}\lambda_{\alpha}$, these transformations may be compactly rewritten as
\begin{equation}
\begin{aligned}
\delta_{\Lambda_{\scriptscriptstyle\mathrm{R}}}A &= 2\nabla\alpha \\
\delta_{\Lambda_{\scriptscriptstyle\mathrm{R}}}\lambda_{s} &= i[\lambda_{s}, \alpha]_{\star} \\ 
\delta_{\Lambda_{\scriptscriptstyle\mathrm{R}}}D &= i[D,\alpha]_{\star},
\end{aligned}
\end{equation}
where $\nabla = \dd + \frac{i}{2}[A,\cdot]_{\star}$ is the deformed covariant derivative. As expected \cite{Meier:2023kzt, Meier:2023lku}, the gauge boson $A$ transforms as a $\star$-connection, whereas the fermion and auxiliary fields transform in the $\star$-adjoint.

\subsection{Induced SUSY transformations}

For supersymmetry transformations, the situation is more involved. As remarked in section \ref{sec:superspace}, WZ gauge is not preserved by supersymmetry, which implies that the SUSY algebra is realized on the WZ-gauge multiplet only up to compensating gauge transformations. In the deformed setting, an analogous picture emerges whenever the twists are purely bosonic. To see it, consider 
\begin{equation}\label{eq:totalvariation}
     \delta_{\epsilon} := \delta_{\epsilon}^{\scriptscriptstyle \mathrm{SUSY}} + \delta_{\epsilon}^{\scriptscriptstyle \mathrm{comp}}, \qquad \delta_{\epsilon}^{\scriptscriptstyle \mathrm{SUSY}} := Q_{\epsilon} + \bar{Q}_{\bar{\epsilon}} := \sqrt{2}\left(\epsilon^{\alpha}Q_{\alpha} + \bar{Q}_{\dot{\alpha}}\bar{\epsilon}^{\dot{\alpha}}\right),
\end{equation}
and $\delta_{\epsilon}^{\scriptscriptstyle\mathrm{comp}}$ a transformation chosen to restore WZ gauge. The computation of $\delta_{\epsilon}^{\scriptscriptstyle\mathrm{SUSY}}V$ proceeds as in the undeformed case: 

\begin{equation}
\begin{aligned}
    Q_{\epsilon}V &= i\partial_{\nu}A_{\mu}\Theta^{\nu}_{\epsilon\bar{\theta}}\Theta^{\mu}_{\theta\bar{\theta}} - A_{\mu}\Theta^{\mu}_{\epsilon\bar{\theta}} -i(\epsilon\lambda)\bar{\theta}^{2} \\ 
    & + \partial_{\mu}\bar{\lambda}_{\dot{\alpha}}\Theta^{\mu}_{\epsilon\bar{\theta}}\bar{\theta}^{\dot{\alpha}}\theta^{2} + 2i(\bar{\lambda}\bar{\theta})(\epsilon\theta) + (\epsilon\theta)\bar{\theta}^{2}D, \\[0.5em]
    \Qb_{\bar{\epsilon}} V &=-  i \partial_\nu A_\mu \Theta_{\theta \bar{\epsilon}}^\nu \Theta_{\theta \bar{\theta}}^\mu-A_\mu \Theta_{\theta \bar{\epsilon}}^\mu+i(\bar{\epsilon} \bar{\lambda}) \theta^2 \\
    & +\partial_\mu \lambda^\alpha \Theta_{\theta \bar{\epsilon}}^\mu \theta_\alpha \bar{\theta}^2-2 i(\bar{\epsilon} \bar{\theta})(\theta \lambda)+\theta^2(\bar{\epsilon} \bar{\theta}) D.
    \end{aligned}
\end{equation}
Applying the restriction map, we deduce that while $\rho(Q_{\epsilon}V) = 0$, we have
\begin{equation}\label{eq:interm9}
    \rho(\Qb_{\bar{\epsilon}}V) = -A_\mu \Theta_{\theta \bar{\epsilon}}^\mu+i(\bar{\epsilon} \bar{\lambda}) \theta^2 \neq 0,
\end{equation}
and thus $\delta_{\epsilon}^{\scriptscriptstyle\mathrm{SUSY}}V$ leaves WZ gauge. Moreover, as no $C$-component is introduced, \eqref{eq:WZrestoring} gives a compensating transformation of parameter 
\begin{equation}
    \Lambda_{\epsilon}(y,\theta) = i\rho(\Qb_{\bar{\epsilon}}V)(y,\theta) = -iA_\mu(y) \Theta_{\theta \bar{\epsilon}}^\mu - (\bar{\epsilon} \bar{\lambda}(y)) \theta^2,
\end{equation}
and by means of \eqref{fullgaugetransfV} 
\begin{equation}\label{eq:interm17}
    \delta_{\epsilon}^{\scriptscriptstyle \mathrm{comp}}V = i(\Lambda_{\epsilon}-\Lambda^{\dagger}_{\epsilon}) + \frac{i}{2}[V, \Lambda_{\epsilon} + \Lambda_{\epsilon}^{\dagger}]_{\star}. 
\end{equation}
To simplify the computation, we perform the variation \eqref{eq:totalvariation} in ordinary components, and temporarily introduce star components to evaluate the $\star$-commutators in \eqref{eq:interm17} by using the R matrix identities \eqref{eq:exchangerule} and \eqref{eq:doubleexchangerule}. This gives
\begin{equation}
\begin{aligned}
\delta_\epsilon A_\mu & =-i \epsilon \sigma_\mu \bar{\lambda}+i \lambda \sigma_\mu \bar{\epsilon}, \\
\delta_\epsilon \lambda_\alpha & = \left(\sigma^{\mu \nu} \epsilon\right)_\alpha G_{\mu\nu}+i \epsilon_\alpha D, \\
\delta_\epsilon D & =-\epsilon \sigma^\mu (\nabla\bar{\lambda}_{s})_{\mu}-\left(\nabla \lambda_{s}\right)_{\mu} \sigma^\mu \bar{\epsilon},
\end{aligned}
\end{equation}
where $G_{\mu\nu}$ are the unstarred components of the deformed field strength $G = \dd A + \frac{i}{2} A\wedge_{\star} A$, and $(\nabla\lambda_{s})_{\mu\alpha}$ those of $\nabla\lambda_{s} = \dd\lambda_{s} + \frac{i}{2}[A,\lambda_{s}]_{\star}$ for $A = A_{\mu}\dd x^{\mu}$, $\lambda_{s} = s^{\alpha}\lambda_{\alpha} $, as used in \cite{Meier:2023lku}.

\subsection{Recursive gauge fixing}

Finally, we turn to the general case of twists involving supercharges. Due to \eqref{eq:supercharges}, these contain derivatives and products with respect to the Grassmann coordinate $\bar{\theta}^{\dot{\alpha}}$, and give rise to star products for which the restriction map $\rho$ generally fails to be a homomorphism. While this poses an obstruction to the $\star$-gauge-fixing strategy developed so far, it may be circumvented by working perturbatively in the twist deformation parameter $\xi$. Indeed, we will see that a sequence of $\star$-gauge transformations 
\begin{equation}
 V \xrightarrow{\Lambda_{0}}   V^{[0]} \xrightarrow{\xi\Lambda_{1}} V^{[1]} \xrightarrow{\xi^{2}\Lambda_{2}} V^{[2]} \longrightarrow \cdots,
\end{equation}
can be chosen such that after the $n$-th step, $\rho(V^{[n]}) = \mathcal{O}(\xi^{n+1})$. As the base case, consider $\Lambda_{0} := \Lambda_{\scriptscriptstyle \mathrm{WZ}}$, that is, the undeformed gauge fixing parameter \eqref{eq:bch}, and notice 
\begin{equation}
    \ee_{\star}^{V^{[0]}} = \ee^{V^{[0]}} + \mathcal{O}(\xi) = \ee^{-i\Lambda_{0}^{\dagger}}\ee^{V}\ee^{i\Lambda_{0}} + \mathcal{O}(\xi),
\end{equation}
which makes $\rho(V^{[0]}) = \mathcal{O}(\xi)$. Then, suppose inductively that after the $(n-1)$-th step 
\begin{equation}\label{eq:interm11}
\rho(V^{[n-1]}) = \xi^{n}R_{n}(x,\theta) + \mathcal{O}(\xi^{n+1}),
\end{equation}
for a certain $R_{n}(x,\theta) = r_{n}(x) + \theta\eta_{n}(x) + \theta^{2}h_{n}(x)$ and perform a $\star$-gauge transformation whose chiral parameter starts at order $\xi^{n}$, 
\begin{equation}
    \xi^{n}\Lambda_{n}(y,\theta) := \xi^{n}(\phi_{n}(y)+\theta\psi_{n}(y) + \theta^{2}F_{n}(y)),
\end{equation}
that is 
\begin{equation}
    \ee_{\star}^{V^{[n]}}= \ee_{\star}^{-i \xi^{n} \Lambda_n^{\dagger}} \star \ee_{\star}^{V^{[n-1]}} \star \ee_{\star}^{i \xi^{n} \Lambda_n} .
\end{equation}
Using the $\star$-BCH formula 
\begin{equation}\label{eq:interm10}
    V^{[n]}=V^{[n-1]}+i \xi^n (\Lambda_n-\Lambda_n^{\dagger})+\frac{i \xi^n}{2}[V^{[n-1]}, \Lambda_n+\Lambda_n^{\dagger}]_{\star}+\cdots.
\end{equation}
and, applying $\rho$, the third term on the right hand side already contributes to $\mathcal{O}(\xi^{n+1})$. To see it, consider 
\begin{equation}
\begin{aligned}
    \rho([V^{[n-1]},\Lambda_{n}]_{\star}) &= \rho([V^{[n-1]}, \Lambda_{n}]+ \mathcal{O}(\xi))  \\ 
    &= [\rho(V^{[n-1]}), \rho(\Lambda_{n})] + \mathcal{O}(\xi) \\ 
    &= \mathcal{O}(\xi^{n}) + \mathcal{O}(\xi) \\ 
    &= \mathcal{O}(\xi),
\end{aligned}
\end{equation}
where we used the induction hypothesis \eqref{eq:interm11}. This implies 
\begin{equation}
    \xi^{n}\rho([V^{[n-1]},\Lambda_{n}]_{\star}) = \mathcal{O}(\xi^{n+1}).
\end{equation}
The same argument applies to all higher nested commutators involving $V^{[n-1]}$. Going back to \eqref{eq:interm10} 
\begin{equation}
    \begin{aligned}
    \rho(V^{[n]}) &= \rho(V^{[n-1]}) + i\xi^{n}(\rho(\Lambda_{n})-\rho(\Lambda_{n}^{\dagger})) + \mathcal{O}(\xi^{n+1}) \\
    &= \xi^{n}(R_{n} + i(\phi_{n}-\phi_{n}^{\dagger}) + i\theta\psi_{n} + i\theta^{2}F_{n}) + \mathcal{O}(\xi^{n+1})   \\ 
    &= \xi^{n}(r_{n}+i(\phi_{n}-\phi_{n}^{\dagger}) + \theta(\eta_{n}+i\psi_{n}) + \theta^{2}(h_{n}+ iF_{n})) + \mathcal{O}(\xi^{n+1}). 
\end{aligned}
\end{equation}
Therefore, it is enough to choose 
\begin{equation}
    \phi_{n}-\phi_{n}^{\dagger} := ir_{n}, \quad \psi_{n} := i\eta_{n}, \quad F_{n}:= ih_{n}
\end{equation}
to conclude $\rho(V^{[n]}) = \mathcal{O}(\xi^{n+1})$. 

An important consequence of the above is that the independent field content of the gauge multiplet is unchanged by the deformation and given by $\{A_{\mu}, \lambda, D\}$. However, unlike in the undeformed or bosonic-twist case, it is no longer true that $V_{\scriptscriptstyle\mathrm{WZ}}\star V_{\scriptscriptstyle\mathrm{WZ}} \star V_{\scriptscriptstyle\mathrm{WZ}} = 0 $, as the star product may reduce the Grassmann degree of the factors. Hence, $\ee_{\star}^{V}$ need not truncate and the SYM action will, in general, contain an infinite number of interaction vertices.\footnote{We recall that this happens already in the undeformed case before gauge fixing.} 

Similarly, at the level of $\star$-gauge and supersymmetry transformations, field variations will have contributions from an infinite number of terms, and induced transformations can again be found perturbatively in the deformation parameter. In itself, this does not constitute a limitation to the component field description, but is a manifestation of the fact that the Grassmann grading used to define WZ gauge is intertwined with the noncommutative star product. In this sense, the superspace formulation stands as the natural fundamental description of the super-Poincaré-twisted theory, while $\star$-WZ gauge provides a well-defined perturbative bridge to its component-field realization.


\section{Bosonic-twist sector}
\label{sec:bosonic-limit}

Our construction covers twist deformations of the super-Poincaré algebra. In particular, this includes Drinfel'd twists built of only bosonic generators, for which deformed gauge theories were already developed in \cite{Meier:2023kzt,Meier:2023lku}. The purpose of this section is to show that our proposed actions reduce to existing results whenever the twist is purely bosonic,\footnote{We compare to the passive-transformation approach that we also employ here, and is known to be equivalent to the active-transformation approach of \cite{Borsato:2026ajy}.} as a non-trivial consistency check on our construction. 

We focus on the SYM action \eqref{eq:defsym}, as the matching of matter couplings is simpler and follows by similar arguments. We also fix $\star$-WZ gauge, such that we can express $V$ as in \eqref{eq:repvexpansion}. Then, we can expand 
\begin{equation}
\begin{aligned}
    \ee_{\star}^{-V}\star\Der_{s}\ee_{\star}^{V} &= (1 - V + \tfrac{1}{2}V\star V)\star (\Der_{s}V + \tfrac{1}{2}\Der_{s}V\star V + \tfrac{1}{2}V\star\Der_{s}V )  \\ 
    &= \Der_{s}V + \frac{1}{2}[\Der_{s}V, V]_{\star},
\end{aligned}
\end{equation}
where we used \eqref{eq:undeformednessder} and noted that the cubic and higher-order terms vanish.\footnote{This also includes terms of the form $V\star V\star \Der_{s}V$, which, in spite of the derivative, still vanish in $\star$-WZ gauge. The reason is that $\Der_{s}$ cannot decrease the number of $\bar{\theta}$ variables. } Therefore, 
\begin{equation}\label{eq:interm15}
    \ww_{s} = \frac{1}{2}\int \dd^{2}\bar{t} ~\Derb_{t}^{2}\left(\Der_{s}V + \tfrac{1}{2}[\Der_{s}V, V]_{\star}\right).
\end{equation}
Substituting \eqref{eq:repvexpansion}, we may split the computation into gauge-boson terms $V_{A}$ and $\lambda, D$-terms $V_{\lambda,D}$. Starting with the former and looking at the term linear in $V$, we have 
\begin{equation}
\begin{aligned}
    \Der_{s}V_{A}  &= -\Der_{s}(A_{\mu}\Theta^{\mu}_{\theta\bar{\theta}}) \\ 
    &= -\Der_{s}(A_{\mu})\Theta_{\theta\bar{\theta}}^{\mu} - A_{\mu}\Der_{s}(\Theta_{\theta\bar{\theta}}^{\mu}) \\ 
    &= -i\partial_{\nu}A_{\mu}\Theta^{\nu}_{s\bar{\theta}}\Theta^{\mu}_{\theta\bar{\theta}} - A_{\mu}\Theta^{\mu}_{s\bar{\theta}} 
\end{aligned}
\end{equation}
and acting with the barred derivatives
\begin{equation}
\begin{aligned}
     \Derb^{2}_{t}\Der_{s}V_{A} &= -\Derb_{t}(i\partial_{\nu}A_{\mu}\Theta^{\nu}_{s\bar{t}}\Theta^{\mu}_{\theta\bar{\theta}} + i\partial_{\nu}A_{\mu}\Theta^{\nu}_{s\bar{\theta}}\Theta^{\mu}_{\theta\bar{t}} -i \partial_{\nu}A_{\mu}\Theta_{\theta\bar{t}}^{\nu}\Theta^{\mu}_{s\bar{\theta}} + A_{\mu}\Theta^{\mu}_{s\bar{t}} + \mathcal{O}(\bar{\theta}^{2}))  \\ 
    &= -i\partial_{\nu}A_{\mu}\Theta^{\nu}_{s\bar{t}}\Theta^{\mu}_{\theta\bar{t}} - i\partial_{\nu}A_{\mu}\Theta^{\nu}_{s\bar{t}}\Theta^{\mu}_{\theta\bar{t}} +i \partial_{\nu}A_{\mu}\Theta_{\theta\bar{t}}^{\nu}\Theta^{\mu}_{s\bar{t}} + i\partial_{\nu}A_{\mu}\Theta^{\nu}_{\theta\bar{t}}\Theta^{\mu}_{s\bar{t}} + \mathcal{O}(\bar{\theta}) \\ 
    &= 2i(\partial_{\mu}A_{\nu} -  \partial_{\nu}A_{\mu} )\Theta^{\mu}_{\theta\bar{t}}\Theta^{\nu}_{s\bar{t}} + \mathcal{O}(\bar{\theta}) \\ 
    &= 2i(\dd A)_{\mu\nu}\Theta^{\mu}_{\theta\bar{t}}\Theta^{\nu}_{s\bar{t}} + \mathcal{O}(\bar{\theta}).
\end{aligned}
\end{equation}
In turn, for the quadratic part, 
\begin{equation}
    \tfrac{1}{2}\Derb_{t}^{2}[\Der_{s}V_{A},V_{A}]_{\star} = \tfrac{1}{2}[\Derb_{t}^{2} \Der_{s}V_{A}, V_{A}]_{\star} + \tfrac{1}{2}[\Der_{s}V_{A}, \Derb_{t}^{2}V_{A}]_{\star} + [\Derb_{t}\Der_{s}V_{A}, \Derb_{t}V_{A}]_{\star},
\end{equation}
where the first two terms contribute to order $\mathcal{O}(\bar{\theta})$ and thus vanish when introduced in the chiral integral \eqref{eq:defsym}
(see \eqref{eq:chiralintegral}). The last term gives rise to 
\begin{equation}\label{eq:quadraticpart}
\begin{aligned}
    [\Derb_{t}\Der_{s}V_{A}, \Derb_{t}V_{A}]_{\star} = [A_{\mu}\Theta^{\mu}_{s\bar{t}}, A_{\nu}\Theta^{\nu}_{\theta\bar{t}}]_{\star} + \mathcal{O}(\bar{\theta}).
\end{aligned}
\end{equation}
Unlike for the linear term, the presence of the star product in \eqref{eq:quadraticpart} suggests temporarily introducing star components. Indeed, in that case the computation is simplified by means of \eqref{eq:invexchangerule}, as well as \eqref{eq:doubleexchangerule}, and we find
\begin{equation}
\begin{aligned}
    [A_{\mu}\Theta^{\mu}_{s\bar{t}}, A_{\nu}\Theta^{\nu}_{\theta\bar{t}}]_{\star} &= \Theta^{\mu}_{s\bar{t}}\star A_{\mu}^{\star}\star \Theta^{\nu}_{\theta\bar{t}}\star A_{\nu}^{\star} - \Theta^{\nu}_{\theta\bar{t}}\star  A_{\nu}^{\star}\star \Theta^{\mu}_{s\bar{t}} \star A_{\mu}^{\star} \\ 
    &= \Theta^{\mu}_{s\bar{t}}\star\Theta^{\rho}_{\theta\bar{t}}\star \Rbr^{\nu}{}_{\rho}(A^{\star}_{\mu})\star A^{\star}_{\nu} - \Theta^{\nu}_{\theta\bar{t}}\star\Theta^{\rho}_{s\bar{t}}\star \Rbr^{\mu}{}_{\rho}(A^{\star}_{\nu})\star A^{\star}_{\mu} \\
    &= \Theta^{\tau}_{s\bar{t}}\star \Theta^{\sigma}_{\theta\bar{t}}\star  (\Rbr^{\mu}{}_{\sigma}(A_{\tau}^{\star})\star A^{\star}_{\mu} - \Rr^{\nu}{}_{\sigma}{}^{\rho}{}_{\tau}\Rbr^{\mu}{}_{\rho}(A^{\star}_{\nu})\star A_{\mu}^{\star}) \\ 
    &= \Theta^{\tau}_{s\bar{t}}\star \Theta^{\sigma}_{\theta\bar{t}}\star (A\wedge_{\star} A)_{\tau\sigma}^{\star} \\ 
    &= \Theta^{\tau}_{s\bar{t}}\Theta^{\sigma}_{\theta\bar{t}} ~(A\wedge_{\star} A)_{\tau\sigma}. 
\end{aligned}
\end{equation}
Here we identified the star components of the differential form $A\wedge_{\star}A$ and used the equivalence between the differential basis form $\dd x^{\mu}$ and spinor basis form $\Theta^{\mu}$ as Poincaré modules, to express the result in unstarred components. Combining the above, we find 
\begin{equation}
\begin{aligned}
    \ww_{s,A} &= i\int \dd^{2}\bar{t} ~(\dd A +\tfrac{i}{2} A\wedge_{\star}A)_{\tau\sigma} \Theta^{\tau}_{\theta\bar{t}} \Theta^{\sigma}_{s\bar{t}} + \mathcal{O}(\bar{\theta}) \\ 
    &= i\int \dd^{2}\bar{t}~ G_{\tau\sigma}\Theta^{\tau}_{\theta\bar{t}} \Theta^{\sigma}_{s\bar{t}} + \mathcal{O}(\bar{\theta}),
\end{aligned}
\end{equation}
where $G_{\mu\nu}$ are the unstarred components of the deformed field strength $G = \dd A + \frac{i}{2}A\wedge_{\star}A$. 

We are now ready to go back to the SYM action \eqref{eq:defsym}. We simplify the computation by working with a strongly cyclic representative of the twist, which is always possible, such that we can remove the star product between the field strengths in the action
\begin{equation}\label{eq:interm12}
\begin{aligned}
    S_{\scriptscriptstyle\mathrm{SYM},A} &= -\frac{1}{8}\Tr\int\dd^{4}x\,\dd^{2}\theta\,\dd^{2}s ~(\ww_{s,A}\cdot \ww_{s,A})|_{\bar{\theta}=0} + \mathrm{h.c.} \\
    &= \frac{1}{8}\Tr\int \dd^{4}x\, G_{\mu\nu}G_{
    \rho\sigma} \mathbb{T}^{\mu\nu\rho\sigma} + \mathrm{h.c.}
\end{aligned}
\end{equation}
where $\mathbb{T}$ is the constant tensor 
\begin{equation}\label{eq:interm13}
\begin{aligned}
    \mathbb{T}^{\mu\nu\rho\sigma} &= \int \dd^{2}\theta\,\dd^{2}s\,\dd^{2}\bar{t}\,\dd^{2}\bar{u}~\Theta^{\mu}_{\theta\bar{t}}\Theta^{\nu}_{s\bar{t}}\Theta^{\rho}_{\theta\bar{u}}\Theta^{\sigma}_{s\bar{u}} \\
    &= -\frac{1}{16}\int \dd^{2}\theta\,\dd^{2}s\,\dd^{2}\bar{t}\,\dd^{2}\bar{u}~ \Tr(\sigma^{\mu}\bar{\sigma}^{\nu}\sigma^{\sigma}\bar{\sigma}^{\rho}) \theta^{2}s^{2}\bar{t}^{2}\bar{u}^{2} \\
    &= -\frac{1}{8}(\eta^{\mu\nu}\eta^{\rho\sigma} + \eta^{\mu\rho}\eta^{\nu\sigma} - \eta^{\mu\sigma}\eta^{\nu\rho} -i\epsilon^{\mu\nu\rho\sigma} ).
\end{aligned}
\end{equation}
Finally, inserting \eqref{eq:interm13} into \eqref{eq:interm12}, the term with $\eta^{\mu\nu}\eta^{\rho\sigma}$ vanishes due to the antisymmetry of $G_{\mu\nu}$, while the term with the Levi-Civita tensor drops out when combined with its complex conjugate. We end up with 
\begin{equation}\label{eq:scaledefsymfinalgaugeboson}
    S_{\scriptscriptstyle\mathrm{SYM,A}} = \frac{1}{16}\Tr\int \dd^{4}x~ G_{\mu\nu}G^{\nu\mu},
\end{equation}
which coincides with the deformed Yang-Mills action of \cite{Meier:2023kzt,Meier:2023lku}. 

Next, we move to the contributions coming from $V_{\lambda, D}$. As before, the computation of the linear term follows like in the undeformed case and reads 
\begin{equation}
    \Derb_{t}^{2}\Der_{s}V_{\lambda, D} = 2\bar{t}^{2}[-is\lambda + (s\theta)D + \theta^{2}s^{\alpha}\sigma^{\mu}_{\alpha\dot{\alpha}}\partial_{\mu}\bar{\lambda}^{\dot{\alpha}}] + \mathcal{O}(\bar{\theta}). 
\end{equation}
For the quadratic term, Grassmann counting implies that the only terms contributing to the $\star$-commutator in \eqref{eq:interm15} are 
\begin{equation}
\begin{aligned}
    [\Der_{s}V, V]_{\star\lambda,D} &= [\Der_{s}V_{A},V_{\bar{\lambda}}]_{\star} + [\Der_{s}V_{\bar{\lambda}}, V_{A}]_{\star} \\ 
    &= -i\theta^{2}[A_{\mu}\Theta^{\mu}_{s\bar{\theta}}, \bar{\theta}\bar{\lambda}]_{\star} - 2i(s\theta)[\bar{\theta}\bar{\lambda}, A_{\mu}\Theta^{\mu}_{\theta\bar{\theta}}]_{\star} \\ 
    &= -2i\theta^{2}[A_{\mu}\Theta^{\mu}_{s\bar{\theta}}, \bar{\theta}\bar{\lambda}]_{\star},
\end{aligned}
\end{equation}
where we used that $\theta^{2}$ and $s\theta$ are spacetime-independent scalars and thus unaffected by the bosonic star product, as well as the identity $(s\theta)\Theta^{\mu}_{\theta\bar{\theta}} = -\frac{1}{2}\Theta^{\mu}_{s\bar{\theta}}\theta^{2}$. Acting with the barred derivatives, their undeformed Leibniz rules give 
\begin{equation}
    \Derb^{2}_{t} [\Der_{s}V, V]_{\star\lambda,D} = -4i\theta^{2}[A_{\mu}\Theta^{\mu}_{s\bar{t}}, \bar{t}\bar{\lambda}]_{\star} = -4i\theta^{2}([A,\bar{\lambda}_{t}]_{\star})_{\mu,\dot{\alpha}}\Theta^{\mu}_{s\bar{t}}\bar{t}^{\dot{\alpha}}.
\end{equation}
Here, as before, we used the equivalence between the $\Theta^{\mu}$ and $\dd x^{\mu}$ modules and identified the unstarred components of $[A,\bar{\lambda}_{t}]_{\star}$, where $\bar{\lambda}_{t} = \bar{\lambda}_{\dot{\alpha}}\bar{t}^{\dot{\alpha}}$. Then, we may simplify the last expression as 
\begin{equation}
    \Derb^{2}_{t} [\Der_{s}V, V]_{\star\lambda,D} = -2i\theta^{2}([A,\bar{\lambda}_{t}]_{\star})_{\mu,\dot{\alpha}}s^{\beta}\sigma^{\mu}_{\beta\dot{\beta}}\epsilon^{\dot{\beta}\dot{\alpha}}\bar{t}^{2} = 2i\theta^{2}\bar{t}^{2}s\sigma^{\mu}([A,\bar{\lambda}_{t}]_{\star})_{\mu},
\end{equation}
where in the last expression we suppressed the spinor indices. Combining everything, we arrive at the full field strength 
\begin{equation}\label{eq:interm16}
    \ww_{s} = \ww_{s,A} + \theta^{2}s\sigma^{\mu}(\nabla\bar{\lambda}_{s})_{\mu} -i\lambda_{s} +(s\theta)D + \mathcal{O}(\bar{\theta}).
\end{equation}
Lastly, we analyze the contributions to the action coming from the square of \eqref{eq:interm16}. We note that only terms of order $\theta^{2}$ survive the superspace integration, which gives two possibilities. First, the square of the auxiliary-field term gives 
\begin{equation}
\begin{aligned}
   S_{\scriptscriptstyle\mathrm{SYM,D}} &=  -\frac{1}{8}\Tr\int \dd^{4}x \, \dd^{2}\theta \, \dd^{2}s ~ (s\theta)(s\theta)D^{2} + \mathrm{h.c.} \\
    &= \frac{1}{16} \Tr \int  \dd^{4}x \, \dd^{2}\theta \, \dd^{2}s ~ s^{2}\theta^{2}D^{2} + \mathrm{h.c.} \\ 
    &= \frac{1}{8}\Tr \int \dd^{4}x ~  D^{2}. 
\end{aligned}
\end{equation}
This matches the expected result, as quadratic terms remain undeformed for strongly cyclic twists. Second, the fermionic terms combine into 
\begin{equation}\label{eq:fermionicresults}
\begin{aligned}
    S_{\scriptscriptstyle\mathrm{SYM},\lambda} &= \frac{i}{4}\Tr\int \dd^{4}x \, \dd^{2}\theta \, \dd^{2}s ~  \lambda_{s} s\sigma^{\mu}(\nabla\bar{\lambda}_{s})_{\mu}\theta^{2} + \mathrm{h.c.} \\ 
    &= -\frac{i}{8}\Tr \int \dd^{4}x ~ \lambda\sigma^{\mu}(\nabla\bar{\lambda}_{s})_{\mu} + \mathrm{h.c.} \\ 
    &= -\frac{i}{4}\Tr \int \dd^{4}x ~ \bar{\lambda}\sigma^{\mu}(\nabla\lambda_{s})_{\mu},
\end{aligned}
\end{equation}
which also coincides with the fermionic contribution from \cite{Meier:2023lku}.\footnote{In principle, a third term of order $\theta^{2}$ arises from multiplying $(s\theta)D$ and $\ww_{s,A}$. This term however vanishes due to the antisymmetry of $G_{\mu\nu}$.} Indeed, there the corresponding term reads 
\begin{equation}
\begin{aligned}
    i\int \dd^2 s \, \dd^2 \bar{s}   \int\Tr\left[\bar{\lambda}_{s} \star \sigma \wedge_{\star}(* \nabla \lambda_{s})\right] = i\int \dd^2 s \, \dd^2 \bar{s}  \int\Tr\left[\bar{\lambda}_{s}  \sigma \wedge(* \nabla \lambda_{s})\right] ,
\end{aligned}
\end{equation}
where $\sigma = \Theta^{\mu}_{s\bar{s}}\dd x_{\mu}$ and we made use of strong cyclicity. By means of $\dd x_{\mu}\wedge *\dd x^{\nu} = \delta^{\nu}_{\mu}\dd^{4}x$, the right hand side becomes
\begin{equation}
    i\Tr \int \dd^{4}x \, \dd^2 s \, \dd^2 \bar{s} ~ \sigma^{\mu}_{\beta\dot{\beta}} \bar{\lambda}_{\dot{\alpha}}\bar{s}^{\dot{\alpha}}s^{\beta}\bar{s}^{\dot{\beta}}s^{\gamma}(\nabla\lambda_{s})_{\mu\gamma} = -\frac{i}{4}\Tr\int \dd^{4}x ~\bar{\lambda}\sigma^{\mu}(\nabla\lambda_{s})_{\mu},
\end{equation}
matching \eqref{eq:fermionicresults}.


\section{Supergraphs and planar equivalence theorem}
\label{sec:supergraphs}

Noncommutative deformations can substantially modify the quantum properties of gauge theories, giving rise to distinctive effects such as UV/IR mixing \cite{Minwalla:1999px}. For the deformations considered here, however, the planar sector admits a particularly simple description. Cyclicity of the star product provides a notion of single-trace interactions and thus of planarity. As first shown by Filk \cite{Filk:1996dm}, for the Groenewold-Moyal deformation, amputated planar diagrams of the deformed theory coincide with their undeformed versions, such that the effect of the twist is only manifest through star products between the external legs. This feature, known as the \emph{planar equivalence theorem}, was extended to cyclic twist deformations of the Poincaré-Weyl algebra in \cite{Meier:2023lku, Borsato:2025jre} as well as the active-transformation approach in \cite{Borsato:2026ajy}. Here, we extend this result to supergraphs and twists involving supercharges. To this end, we show that the propagators and interaction vertices of our theories satisfy the same identities underpinning the arguments of \cite{Meier:2023lku}, and refer to the latter for the remaining steps of the proof. Specifically, the following two conditions need to be satisfied: 
\begin{enumerate}
    \item Superpropagators $G(z_{1},z_{2})$ of the deformed theory remain undeformed. Additionally, the action of a twist on one end of the propagator is related to the action on the other end by 
    \begin{equation}
        \bar{f}^{\alpha}_{z_{1}}\triangleright G(z_{1},z_{2}) = S(\bar{f}^{\alpha}_{z_{2}})\triangleright G(z_{1},z_{2}).
    \end{equation}
    \item Interaction vertices are cyclic with respect to the star product. As for the case of propagators, the action of the twist on a field entering the vertex is related to the action on all other fields by 
    \begin{equation}
        \Tr \int \dd\mu~ (\bar{f}^{\alpha}\triangleright \Xi_{1})\star \mathop{\bigstar}\limits_{i=2}^{n}\Xi_{i} = \Tr \int \dd\mu ~ \Xi_{1}\star S(\bar{f}^{\alpha})\triangleright \mathop{\bigstar}\limits_{i=2}^{n}\Xi_{i}.
    \end{equation}
\end{enumerate}

\noindent For definiteness, we consider a $\mathfrak{g}_{\mathbb{C}}$-valued chiral superfield $\Phi$ with action 
\begin{equation}\label{eq:interm20}
    S = \int \dd^{8}z ~ \Tr(\Phi^{\dagger}\star \Phi) + \frac{g}{3}\left[\int \dd^{6}z ~ \Tr(\Phi\star\Phi\star\Phi) + \mathrm{h.c.}\right] 
\end{equation}
and take a strongly cyclic twist representative, $\mathcal{C}(\Fbar) = 1$. 

\paragraph{Propagators.} Strong cyclicity ensures that the quadratic term of the action remains undeformed 
\begin{equation}
    \int \dd^{8}z ~ \Tr(\Phi^{\dagger}\star \Phi) = \int \dd^{8}z ~ \Tr(\Phi^{\dagger} \Phi).
\end{equation}
Moreover, the chirality constraint $\bar{D}_{\dot{\alpha}}\Phi = 0$ is unaffected by the deformation, which implies that superpropagators of the deformed theory coincide with their undeformed analogues
\begin{equation}
    G(z_{1}, z_{2}) = \langle \Phi(z_{1})\Phi^{\dagger}(z_{2})\rangle_{0},
\end{equation}
where 
\begin{equation}\label{eq:correlators}
    \langle \mathcal{O} \rangle_{0} = \frac{\int D\Phi \, D\Phi^{\dagger} ~ \mathcal{O}(\Phi, \Phi^{\dagger})\ee^{iS_{0}[\Phi,\Phi^{\dagger}]}}{\int D\Phi \, D\Phi^{\dagger} ~ \ee^{iS_{0}[\Phi, \Phi^{\dagger}]}}.
\end{equation}
The relevant propagator identities needed for the theorem stem from its super-Poincaré invariance, which follows from the supersymmetric Ward identities. Indeed, consider the transformation $\delta_{X}\Phi = \epsilon(X\triangleright\Phi)$ for $X$ in the super-Poincaré algebra and $|\epsilon| = |X|$. As we remarked before, these generators act as total derivatives on superspace, such that 
\begin{equation}\label{eq:invaction}
    \delta_{X} S_{0} = \epsilon \Tr\int \dd^{8}z ~ X\triangleright(\Phi^{\dagger}\Phi) = 0.
\end{equation}
Then, we perform a change of variables $\Phi' =  \Phi + \delta_{X}\Phi $ in \eqref{eq:correlators}. Using that the functional integration measures are invariant under super-Poincaré transformations \cite{Gates:1983nr}, as well as \eqref{eq:invaction}, we obtain 
\begin{equation}
    \langle \mathcal{O} \rangle_{0} = \langle \mathcal{O} + \delta_{X}\mathcal{O} \rangle_{0} \qquad\Rightarrow\qquad \langle\delta_{X}\mathcal{O} \rangle_{0} = 0.
\end{equation}
For the propagator, this implies 
\begin{equation}
\begin{aligned}
0 & =\left\langle(X \triangleright \Phi)(z_1) \Phi^{\dagger}(z_2)+\Phi(z_1)(X \triangleright \Phi^{\dagger})(z_2)\right\rangle_0 \\
& =(X_1+X_2) \triangleright G(z_1, z_2) ,
\end{aligned}
\end{equation}
and thus 
\begin{equation}
X_{1}\triangleright G(z_{1},z_{2}) = S(X_{2})\triangleright G(z_{1},z_{2}).
\end{equation}
By antimultiplicativity of the antipode, this property can be extended to an arbitrary element of the universal enveloping algebra, and implies that a leg of the twist acting on one end of the propagator may be moved to the other end through the antipode. It also implies that a twist acting on both ends of a propagator is trivial. Indeed, 
\begin{equation}
    \Fbar\triangleright G = \bar{f}^{\alpha}_{1}\bar{f}_{\alpha,2}\triangleright G = \bar{f}^{\alpha}_{1}S(\bar{f}_{\alpha,1})\triangleright G = G,
\end{equation}
where we used the strong cyclicity condition. 

\paragraph{Vertices.} At each vertex, we temporarily separate the superspace arguments of the fields before taking their equal-point limit. Then, strong cyclicity implies
\begin{equation}
    \Tr\int \dd\mu ~ \mathop{\bigstar}\limits_{i=1}^{3}A_{i} = \Tr\int \dd\mu ~ \mathop{\bigstar}\limits_{i=1}^{k} A_{i}\mathop{\bigstar}\limits_{j=k+1}^{3}A_{j} = \Tr\int \dd\mu ~ \mathop{\bigstar}\limits_{j=k+1}^{3}A_{j}\star\mathop{\bigstar}\limits_{i=1}^{k} A_{i}, 
\end{equation} 
for $\dd\mu\in \{\dd^{6}z, \dd^{6}\bar{z} \}$,  $k=1,2$ and $A_{i} = \Phi_{i}(z_{i})$ $\forall i$ or $A_{i} = \Phi_{i}^{\dagger}(z_{i})$ $\forall i$. Next, we need to show that a twist factor may be transferred from one field in the interaction to the remaining fields. This follows from strong cyclicity and integration by parts:  
\begin{equation}
\begin{aligned}
    \Tr\int \dd\mu ~ (X\triangleright A_{1})\star A_{2}\star A_{3} &= \Tr\int \dd\mu ~ (X\triangleright A_{1}) A_{2}\star A_{3} \\
    &= \Tr\int \dd\mu ~A_{1}S(X)\triangleright(A_{2}\star A_{3}) \\ 
    &= \Tr\int \dd\mu ~A_{1}\star S(X)\triangleright(A_{2}\star A_{3}). 
\end{aligned}
\end{equation}

\paragraph{Planar equivalence theorem.} Following \cite{Meier:2023lku, Borsato:2025jre}, we leave uncontracted those superfields that would otherwise be contracted with external insertions and call them external. An undeformed supergraph can thus be written as\footnote{Here we suppress the color contractions.} 
\begin{equation}
    a_{n}(I_{n}; z_{1},\dots, z_{n}) = I_{n}\times A_{1}(z_{1}) \cdots A_{n}(z_{n}),
\end{equation}
where $A_{i}\in \{\Phi_{i}, \Phi_{i}^{\dagger}\}$ and $I_{n}$ contains the internal propagator structure. By means of the previous properties for vertices and propagators, the following can be shown: 
\begin{enumerate}
    \item Deformed planar diagrams are obtained from their undeformed counterparts by adding star products between the external fields: 
    \begin{equation}
        a_{n}^{\star}(I_{n}; z_{1},\dots, z_{n}) = I_{n} \times \mathop{\bigstar}\limits_{i=1}^{n}A_{i}(z_{i}).
    \end{equation}
    In particular, the internal structure $I_{n}$ is unchanged.
    \item The resulting diagrams have the same cyclicity and super-Poincaré-invariance relations as the individual vertices. In particular,
    \begin{equation}
    \begin{aligned}
        I_{n} \times \mathop{\bigstar}\limits_{i=1}^{n}A_{i}(z_{i}) &= I_{n}\times \mathop{\bigstar}\limits_{i=k+1}^{n}A_{i}(z_{i})\star \mathop{\bigstar}\limits_{j=1}^{k}A_{j}(z_{j}), \\ 
        I_{n}\times [\Fbar_{z_{1}w}\triangleright A_{1}(z_{1})] \star \mathop{\bigstar}\limits_{i=2}^{n}A_{i}(z_{i}) &= I_{n}\times A_{1}(z_{1})\star (S\otimes 1)(\Fbar)_{zw}\triangleright\mathop{\bigstar}\limits_{i=2}^{n}A_{i}(z_{i}),
    \end{aligned}
    \end{equation}
    where $w$ denotes a point outside the diagram and $z$ is a collective argument for the points $z_{2},\dots, z_{n}$. 
\end{enumerate}
The proof proceeds recursively, joining vertices through propagators and contracting neighboring external legs to produce planar loops. The identities above, together with the cocycle condition, ensure that internal twist factors cancel, leaving only star products between the external legs. Finally, the argument directly generalizes to gauge superfields $V$ in supersymmetric Feynman gauge (cf.~\cite{Gates:1983nr}), where strong cyclicity leaves the quadratic terms undeformed, while super-Poincaré invariance of the gauge-fixed quadratic action produces the same propagator identities as before.


\section{Extension to twists using dilatations}

So far our twists were built on the $\mathcal{N}=1$ super-Poincaré algebra, but it turns out that we can readily extend our construction to include dilatations. We do this by giving appropriate scaling properties to the auxiliary spinor half-forms $s^{\alpha}$ of section \ref{sec:deformed-actions}. Concretely, we enlarge the super-Poincaré algebra by the dilatation operator 
\begin{equation}\label{eq:dilatationopsuperspace}
    E := x^{\mu}\partial_{\mu} + \frac{1}{2}\theta^{\alpha}\partial_{\theta^{\alpha}} + \frac{1}{2}\bar{\theta}^{\dot{\alpha}}\partial_{\bar{\theta}^{\dot{\alpha}}}, \quad E^{\dagger} = -E, 
\end{equation}
which satisfies
\begin{equation}
    [E, P_{\mu}] = -P_{\mu}, \quad [E,Q_{\alpha}] = -\frac{1}{2}Q_{\alpha}, \quad [E,\Qb_{\dot{\alpha}}] = -\frac{1}{2}\Qb_{\dot{\alpha}}, \quad [E, M_{\mu\nu}] = 0.
\end{equation}
Together with the super-Poincaré relations, these define the super-Poincaré-Weyl algebra. Its universal enveloping algebra carries the standard Hopf superalgebra structure \eqref{eq:hopfalgebrasp}. Crucially, any corresponding twists have associated R matrices that are still block diagonal in their spacetime, spinor and dotted-spinor indices. Indeed, the proof of \eqref{eq:diagonal} in app.~\ref{app:rmatrix} remains valid upon supplementing \eqref{eq:commD1} and \eqref{eq:commD2} by the relations 
\begin{equation}\label{eq:commD4}
    [E, P_{\mu}] = -P_{\mu}, \quad [E, D_{\alpha}] = -\frac{1}{2}D_{\alpha}, \quad [E, \bar{D}_{\dot{\alpha}}] = -\frac{1}{2}\bar{D}_{\dot{\alpha}}. 
\end{equation}
Similarly, \eqref{eq:deformedcoproductDstar} continues to apply and, in order for the analogue of \eqref{eq:undeformednessder} to hold, we need $s^{\alpha}$ and $\omega^{\alpha}$ to also form isomorphic modules for dilatations, i.e., 
\begin{equation}
    E \triangleright s^{\alpha} = \frac{1}{2}s^{\alpha}, \qquad E \triangleright \bar{s}^{\dot{\alpha}} = \frac{1}{2}\bar{s}^{\dot{\alpha}}. 
\end{equation}
Hence, for a set of auxiliary spinors indexed by $i$, the full action of $E$ is given by 
\begin{equation}\label{eq:extendede}
    E = x^{\mu}\partial_{\mu} + \frac{1}{2}\theta^{\alpha}\partial_{\theta^{\alpha}} + \frac{1}{2}\bar{\theta}^{\dot{\alpha}}\partial_{\bar{\theta}^{\dot{\alpha}}} + \frac{1}{2} \sum_i s_i^\alpha \frac{\partial}{\partial s_i^\alpha} + \frac{1}{2} \sum_i \bar{s}_i^{\dot{\alpha}} \frac{\partial}{\partial \bar{s}_{i}^{\dot{\alpha}}}.
\end{equation}
The Leibniz rule for $\Der_{s}$ then remains undeformed due to \eqref{undeformednessd} and, assuming hermiticity of the star product, the same argument of section \ref{sec:deformed-actions} shows that $\ww_{s}$ transforms in the $\star$-adjoint. The form of the unitarity and hermiticity conditions as well as their relationship, are fully algebraic, and unaltered by the introduction of $E$.

The weak cyclicity condition requires a bit more discussion, however. The equivalence between its algebraic \eqref{eq:weakcyclicitycondition} and integral \eqref{eq:integralcyclicity} forms stems from the fact that super-Poincaré generators act as total derivatives that vanish when integrated against $\dd\mu\in\{\dd^{6}z, \dd^{8}z\}$. For the dilatation operator, this no longer holds. Indeed, for a superfield $\Xi(z)$ independent of auxiliary spinors, integrating by parts gives
\begin{equation}
\begin{aligned}
  \int \dd^{8}z ~ E\triangleright \Xi(z) &= -\int \dd^{8}z ~ (\partial_{\mu}x^{\mu} - \tfrac{1}{2}\partial_{\theta^{\alpha}}\theta^{\alpha} - \tfrac{1}{2}\partial_{\bar{\theta}^{\dot{\alpha}}}\bar{\theta}^{\dot{\alpha}} )\Xi(z) \\
  &= -2\int \dd^{8}z ~\Xi(z) \quad \neq \quad 0.
\end{aligned}
\end{equation}
In other words, the measure is not invariant with respect to $E$.
In view of \eqref{eq:extendede}, we can circumvent this by adding two auxiliary spinor integrations, as 
\begin{equation}
    \int \dd^{8}z \, \dd^{2}s_{1} \, \dd^{2}s_{2} ~ E\triangleright \Xi(z,s_{1},s_{2}) = 0.
\end{equation}
Analogously, for the chiral measure, three auxiliary spinor integrations make $E$ act as a total derivative 
\begin{equation}\label{eq:dilatationcyclicitychiral}
    \int \dd^{6}z \, \dd^{2}s_{1} \, \dd^{2}s_{2} \, \dd^{2}s_{3} ~ E\triangleright \Xi(z,s_{1},s_{2},s_{3}) = 0.
\end{equation}
The deformed SYM action of section \ref{sec:deformed-actions} involves precisely three auxiliary spinors and thus is already of the right form. To retain all three integrations explicitly, we introduce the unintegrated field strength
\begin{equation}
    \ww_{s,t} := \frac{1}{2} \Derb_{t}^{2}(\ee_{\star}^{-V}\star \Der_{s} \ee_{\star}^{V}).
\end{equation}
and conclude that weak cyclicity of the twist ensures that the action 
\begin{equation}\label{eq:scaledeformedsym}
    S_{\scriptscriptstyle\mathrm{SYM}} = -\frac{1}{8} \int \dd^{6}z \, \dd^{2}s \, \dd^{2}\bar{t} \, \dd^{2}\bar{u} ~ \Tr(\ww_{s,t}\star \ww_{s,u}) + \mathrm{h.c.}
\end{equation}
is $\star$-gauge invariant.\footnote{For super-Poincaré twists, the auxiliary integrations commute with the twist action, and \eqref{eq:scaledeformedsym} reduces to \eqref{eq:defsym}. For twists involving dilatations, contracted spinors $s^{2}$ carry nonzero scaling weight, such that these integrations must remain outside the star product.} Finally, we turn to the matter couplings. Due to the relations \eqref{eq:commD4}, the space of chiral superfields remains invariant under the action of the super-Poincaré-Weyl algebra. Moreover, the extra integrations required by weak cyclicity can be accounted for by introducing $\Phi_{s}:= s^{2}\Phi$, and declaring the $\star$-gauge transformations
\begin{equation}
    \Phi_{s,\mathrm{f}} \longmapsto U^{-1}\star \Phi_{s,\mathrm{f}}, ~~~~ \Phi_{s,\mathrm{ad}} \longmapsto U^{-1}\star \Phi_{s,\mathrm{ad}}\star U, 
\end{equation}
The fundamental and adjoint matter actions then respectively read
\begin{equation}\label{eq:fundmattdilatations}
\begin{aligned}
S_{\mathrm{f}}  &=\int \mathrm{d}^8 z \, \dd^{2}\bar{s}_{1} \, \dd^{2}s_{2} ~ \Phi_{s_{1}}^{\dagger} \star \mathrm{e}_{\star}^V \star \Phi_{s_{2}},
\\
S_{\mathrm{ad}}  &=\int \mathrm{d}^8 z \, \dd^{2}\bar{s}_{1} \, \dd^{2}s_{2} ~\operatorname{Tr}\left(\Phi_{s_{1}}^{\dagger}\star \mathrm{e}^V_{\star} \star \Phi_{s_{2}} \star \mathrm{e}_{\star}^{-V}\right).
\end{aligned}
\end{equation}
Both are $\star$-gauge invariant and reduce to those of section \ref{sec:deformed-actions} for super-Poincaré twists. Similarly, we can construct adjoint Yukawa terms
\begin{equation}
    S_{\scriptscriptstyle\mathrm{pot}} = \frac{1}{3}\int \dd^{6}z \, \dd^{2}s_{1} \, \dd^{2}s_{2} \, \dd^{2}s_{3} ~ g_{ijk}\Tr(\Phi^{i}_{s_{1}}\star\Phi^{j}_{s_{2}}\star \Phi^{k}_{s_{3}}) + \mathrm{h.c.},
\end{equation}
but not adjoint mass terms, for which the quadratic integrand does not provide enough auxiliary spinors to ensure cyclicity \eqref{eq:dilatationcyclicitychiral}. Fundamental mass terms, whose $\star$-gauge invariance does not rely on cyclicity are allowed, but importantly, these generally remain deformed even for strongly cyclic twists, as we cannot integrate by parts. The planar equivalence theorem also extends to twists involving dilatations, as long as scale-invariant actions are considered and supergraphs are formulated in terms of the dressed fields $\Phi_{s}$. 

For purely bosonic twists, our construction reproduces the component-field actions of \cite{Borsato:2025jre}, where fields of scaling dimension $\Delta$ are dressed with an auxiliary scale $H^{-\Delta}$ to realize the dilatation operator as $x^{\mu}\partial_{\mu} + \Delta$. In our formulation, these scaling weights arise naturally from the auxiliary spinors accompanying the component fields in the superfield expansion. 
We illustrate the agreement between both constructions in app.~\ref{app:dilatations}.  

By including dilatations we can consider a larger class of deformations. Among the unimodular Jordanian solutions $h\wedge e$ classified in \cite{Borsato:2022ubq}, this includes families $R_{1}$-$R_{4}$ of Table 1. All of these share the algebraic structure of our earlier Jordanian example, up to simple abelian extensions. The unimodular extensions of $R_{6}$ and higher-rank solutions require extended supersymmetry and therefore lie outside our setting. Moreover, while all unimodular twists for the super-Poincaré algebra are either of our Jordanian type, or purely bosonic, larger algebras could potentially admit new classes of twists. Cyclicity and unitary would also have to be checked for twists in the latter two cases.

A particularly relevant deformation arises by replacing $M$ with $-E$ in our Jordanian example \eqref{eq:simplejordanianrmatrix}:
\begin{equation}
    r_{E} = E\wedge P + i Q\wedge \Qb.
\end{equation}
Since the underlying algebra is unchanged, the twist quantization and associated cochains carry over by the same substitution. The bosonic piece of this $r$ matrix corresponds to a version of the light-cone $\kappa$-Minkowski deformation \cite{Borowiec:2008uj, Borowiec:2014aqa, Meljanac:2015qua}, with
\begin{equation}
    [x^{\mu}, x^{\nu}]_{\star} = i\kappa^{-1}(a^{\mu}x^{\nu} - a^{\nu}x^{\mu}),
\end{equation}
where $a$ is lightlike. Hence, we can construct noncommutative gauge theories on (a superspace extension of) light-cone $\kappa$-Minkowski spacetime.


\section{Conclusions}
\label{sec:conclusions}

We formulated twist-noncommutative gauge theories on $\mathcal{N}=1$ superspace for Drinfel'd twists of the super-Poincaré-Weyl algebra, extending the approach of \cite{Meier:2023kzt, Meier:2023lku} to twists involving supercharges. Central to our construction is a set of index-free superspace covariant derivatives whose Leibniz rules remain undeformed with respect to the star product, in terms of which the noncommutative deformation amounts to simply replacing products with star products, guaranteed to be compatible with  $\star$-gauge invariance. Our twists need to satisfy two minimal conditions, weak cyclicity and unitarity, which give a star product cyclic under an integral and compatible with conjugation, respectively. Each such twist in fact admits a strongly cyclic representative, allowing one star product to be removed under an integral, and the use of standard conjugation. We illustrated our results with a unimodular Jordanian twist, covering a class of models that includes a supersymmetric extension of light-cone $\kappa$-Minkowski spacetime.

In our approach, $\star$-gauge invariance and twisted supersymmetry can be treated directly in superspace, avoiding component fields. We also investigated the latter, analyzing Wess-Zumino gauge fixing in the deformed setting. For purely bosonic twists this gives the component-field formulation of \cite{Meier:2023kzt, Meier:2023lku}, including the induced $\star$-gauge and supersymmetry transformations. In turn, for twists involving supercharges, we showed that WZ gauge can still be reached perturbatively in the deformation parameter, leaving the independent field content unchanged. However, this gives rise to actions involving infinitely many interaction vertices and complicated transformation laws, suggesting superfields are more convenient here. Finally, we formulated a version of the planar equivalence theorem to supergraphs, whereby planar graphs only carry a deformation between external superfields. 

There are a number of follow-up questions to pursue. Fundamentally, we have constructed classical theories, whose quantization deserves careful investigation. Here, our results on planar supergraphs and twisted supersymmetry provide a starting point to investigate renormalization. For instance, while the Wess-Zumino model retains its usual nonrenormalization properties under constant spacetime noncommutativity \cite{Girotti:2000gc}, it is known that non-anticommutative deformations of Euclidean superspace can violate them \cite{Britto:2003aj,Grisaru:2003fd}, despite remaining renormalizable with additional interactions. It would be interesting to understand whether nonrenormalization theorems survive in our deformed Lorentzian setting. Beyond the planar sector, it would also be interesting to investigate UV/IR mixing and its implications. Next, at the algebraic level, it would be interesting to classify the twists compatible with our construction, by understanding whether any classical $r$ matrix satisfying the leading order version of the requirements on our twists, namely unimodularity and anti-Hermiticity, admits a matching all-order twist. In terms of models, we would like to extend our formulation beyond the super-Poincaré-Weyl algebra. A natural first step is to consider the full $\mathcal{N}=1$ superconformal algebra, where it is unclear whether index-free covariant derivatives with undeformed Leibniz rule can be constructed. Another direction is to work in $\mathcal{N}=2$ superspace, allowing twists built on extended supersymmetry. Given the absence of an off-shell $\mathcal{N}=4$ superspace formulation, twists involving $\mathcal{N}>2$ supersymmetry are inherently out of reach in our present framework. It would also be interesting to approach these questions from the active-symmetry-transformation framework of \cite{Borsato:2026ajy}, where our current discussion favors applying it directly to superfields as opposed to component fields. Moreover, it could be interesting to investigate these models in supertwistor space, where maximal supersymmetry can be linearly realized, building on \cite{Meier:2026msv} where this was done for bosonic Poincaré twists.

Our main motivation is the proposed duality between twist-noncommutative $\mathcal{N}=4$ SYM theory and homogeneous Yang-Baxter deformed strings on $\mathrm{AdS}_{5}\times \mathrm{S}^{5}$ \cite{vanTongeren:2015uha}. Here it would be wonderful to extend our understanding of spectral problems and their integrability on the gauge theory side, and match recent results from twisted spin chains and string theory \cite{Borsato:2025smn, Driezen:2025dww, Driezen:2025izd, Borsato:2026ypo}.  For non-abelian twists such as our Jordanian example, before asking about spectra, it is necessary to work out how to construct gauge-invariant operators. In abelian cases this is known, but even there we are currently limited to twists without full spacetime noncommutativity \cite{Meier:2025tjq}, and it is important to extend this to other twist deformations. To understand how spin chains arise for spacetime noncommutative deformations, perhaps the Groenewold-Moyal deformation, and the Lorentz deformation of  \cite{Meier:2023kzt}, are natural starting points.


\acknowledgments

We thank Riccardo Borsato and Tim Meier for discussions, and Tim Meier for comments on the draft. Generative AI (GPT-5 and 6) was used for literature review by both authors, and moreover by JCG to double check conventions, to find eqn. \eqref{eq:majidcocycleantipodeequation}, to shorten verified existing computations for the Jordanian example twist and recursive WZ gauge fixing, and to help identify the restriction-map formulation of the undeformed WZ gauge. JCG’s research is funded by the Deutsche Forschungsgemeinschaft (DFG, German Research Foundation) - Projektnummer 417533893/GRK2575 “Rethinking Quantum Field Theory”. The work of ST is supported by the German Research Foundation via the Heisenberg Programme “Integrable Deformations in Holography” with project number 551203197. ST is supported by LT.


\appendix

\section{Conventions}
\label{app:conventions}

We use the mostly-plus signature $\eta_{\mu\nu}=\operatorname{diag}(-1,+1,+1,+1)$ and antisymmetrization $a^{[\mu}b^{\nu]} = \frac{1}{2}(a^{\mu}b^{\nu} - a^{\nu}b^{\mu})$. Spinor indices are raised and lowered according to
\begin{equation}
    \epsilon_{12}=\epsilon^{21}
    =-\epsilon_{21}=-\epsilon^{12}=1, \quad \Tr(\epsilon^{2}) = 2,
\end{equation}
\begin{equation}
    \psi^\alpha=\epsilon^{\alpha\beta}\psi_\beta,
    \qquad
    \psi_\alpha=\epsilon_{\alpha\beta}\psi^\beta,
\end{equation}
and analogously for dotted indices. We abbreviate
\begin{equation}
    \psi\xi := \psi^{\alpha}\xi_{\alpha}, \qquad \bar{\psi}\bar{\xi} := \bar{\psi}_{\dot{\alpha}}\bar{\xi}^{\dot{\alpha}}, 
    \qquad
    \psi^2:=\psi^\alpha\psi_\alpha,
    \qquad
    \bar\psi^2:=\bar\psi_{\dot\alpha}\bar\psi^{\dot\alpha}.
\end{equation}
In particular, for Weyl spinors this implies,
\begin{equation}
    \psi^\alpha\psi^\beta
    =-\frac{1}{2}\epsilon^{\alpha\beta}\psi^2,
    \qquad
    \bar\psi^{\dot\alpha}\bar\psi^{\dot\beta}
    =+\frac{1}{2}\epsilon^{\dot\alpha\dot\beta}\bar\psi^2 .
\end{equation}
Our $\sigma$-matrix conventions read
\begin{equation}
    \sigma^\mu=-i(\mathbf{1},\sigma^i),
    \qquad
    \bar\sigma^\mu=-i(\mathbf{1},-\sigma^i),
\end{equation}
where $\sigma^i$ are the Pauli matrices, 
\begin{equation}
{
\setlength{\arraycolsep}{4pt}
\renewcommand{\arraystretch}{0.9}
\sigma^1=
\begin{pmatrix}
0 & 1\\
1 & 0
\end{pmatrix},
\qquad
\sigma^2=
\begin{pmatrix}
0 & -i\\
i & 0
\end{pmatrix},
\qquad
\sigma^3=
\begin{pmatrix}
1 & 0\\
0 & -1
\end{pmatrix},
}
\end{equation}
such that
\begin{equation}
    \sigma^\mu\bar\sigma^\nu+\sigma^\nu\bar\sigma^\mu
    =2\eta^{\mu\nu}\mathbf{1}.
\end{equation}
We further define
\begin{equation}
    (\sigma^{\mu\nu})_\alpha{}^\beta
    :=
    \frac{1}{4}
    \left(
        \sigma^\mu\bar\sigma^\nu-\sigma^\nu\bar\sigma^\mu
    \right)_\alpha{}^\beta ,
\end{equation}
\begin{equation}
    (\bar\sigma^{\mu\nu})^{\dot\alpha}{}_{\dot\beta}
    :=
    \frac{1}{4}
    \left(
        \bar\sigma^\mu\sigma^\nu-\bar\sigma^\nu\sigma^\mu
    \right)^{\dot\alpha}{}_{\dot\beta}.
\end{equation}

The $\mathcal{N}=1$ super-Poincaré algebra is defined by the non-vanishing Lie brackets
\begin{equation}\label{eq:n1superpoincarealgebra}
\begin{gathered}
    \{Q_\alpha,\bar Q_{\dot\alpha}\}
    =
    \sigma^\mu_{\alpha\dot\alpha}P_\mu,
    \\
    [M_{\mu\nu},P_\rho]
    =
    \eta_{\mu\rho}P_\nu-\eta_{\nu\rho}P_\mu,
    \\
    [M_{\mu\nu},Q_\alpha]
    =
    (\sigma_{\mu\nu})_\alpha{}^\beta Q_\beta,
    \quad
    [M_{\mu\nu},\bar Q_{\dot\alpha}]
    =
    (\bar\sigma_{\mu\nu})_{\dot\alpha}{}^{\dot\beta}
    \bar Q_{\dot\beta},
    \\
    [M_{\mu\nu},M_{\rho\sigma}]
    =
    \eta_{\mu\rho}M_{\nu\sigma}
    -\eta_{\nu\rho}M_{\mu\sigma}
    +\eta_{\nu\sigma}M_{\mu\rho}
    -\eta_{\mu\sigma}M_{\nu\rho},
\end{gathered}
\end{equation}
with super-vector-field representation
\begin{equation}\label{eq:diffops}
    \begin{gathered}
        P_{\mu} = i\partial_{\mu}
        \\
        M_{\mu \nu}=x_\nu \partial_\mu-x_\mu \partial_\nu-\theta^\alpha\left(\sigma_{\mu \nu}\right)_\alpha{}^\beta \frac{\partial}{\partial \theta^\beta}-\bar{\theta}^{\dot{\alpha}}\left(\bar{\sigma}_{\mu \nu}\right)_{\dot{\alpha}}{}^{\dot{\beta}} \frac{\partial}{\partial \bar{\theta}^{\dot{\beta}}} 
        \\
        \sqrt{2} Q_{\alpha} = \frac{\partial}{\partial \theta^{\alpha}} - i \sigma_{\alpha\dot{\alpha}}^{\mu}\bar{\theta}^{\dot{\alpha}}\partial_{\mu}, \quad 
        \sqrt{2} \Bar{Q}_{\dot{\alpha}} = -\frac{\partial}{\partial\bar{\theta}^{\dot{\alpha}}} + i \theta^{\alpha}\sigma_{\alpha\dot{\alpha}}^{\mu}\partial_{\mu}.
    \end{gathered}
\end{equation}
We adopt the standard Minkowski real structure 
\begin{equation}
    P_\mu^\dagger=P_\mu,
    \qquad
    M_{\mu\nu}^\dagger=-M_{\mu\nu},
    \qquad
    Q_\alpha^\dagger=\bar Q_{\dot\alpha},
    \qquad
    \bar Q_{\dot\alpha}^\dagger=Q_\alpha ,
\end{equation}
On homogeneous elements of the universal enveloping superalgebra, $\dagger$ extends as 
\begin{equation}
    (XY)^\dagger
    =
    (-1)^{|X||Y|}Y^\dagger X^\dagger ,
\end{equation}
whereas on tensor products
\begin{equation}
    (X\otimes Y)^\dagger
    =
    X^\dagger\otimes Y^\dagger .
\end{equation}
Consequently, for the graded wedge
\begin{equation}
    X\wedge Y
    :=
    X\otimes Y-(-1)^{|X||Y|}Y\otimes X ,
\end{equation}
we have
\begin{equation}
    (X\wedge Y)^\dagger
    =
    X^\dagger\wedge Y^\dagger .
\end{equation}

Finally, we use
\begin{equation}
    D^2:=D^\alpha D_\alpha,
    \qquad
    \bar D^2:=\bar D_{\dot\alpha}\bar D^{\dot\alpha},
\end{equation}
for the superspace covariant derivatives 
\begin{equation}
D_{\alpha} = \frac{\partial}{\partial\theta^{\alpha}} + i\sigma_{\alpha\dot{\alpha}}^{\mu}\bar{\theta}^{\dot{\alpha}}\partial_{\mu}, \quad
 \bar{D}_{\dot{\alpha}} = -\frac{\partial}{\partial\bar{\theta}^{\dot{\alpha}}} - i \theta^{\alpha}\sigma_{\alpha\dot{\alpha}}^{\mu}\partial_{\mu},
\end{equation}
such that 
\begin{equation}\label{eq:superspacederivativealgebra}
    \{D_{\alpha}, D_{\beta}\} = \{\bar{D}_{\dot{\alpha}}, \bar{D}_{\dot{\beta}}\} = 0, \quad \{D_{\alpha}, \bar{D}_{\dot{\beta}}\} = -2\sigma^{\mu}_{\alpha\dot{\beta}}P_{\mu}. 
\end{equation}
and normalize the Berezin integral by
\begin{equation}
    \int \mathrm{d}^2\theta\,\theta^2
    =
    \int \mathrm{d}^2\bar\theta\,\bar\theta^2
    =1 .
\end{equation}

\section{Properties of the twisted differential calculus}
\label{app:rmatrix}

In this appendix, we establish several properties of the 
matrix representations of $\mathcal{R}$ introduced in section \ref{sec:hopf}. 
\begin{property}\label{property1}
    For a basis $D_{A} = (-iP_{\mu}, D_{\alpha}, \bar{D}_{\dot{\alpha}})$ of supersymmetry-covariant derivatives and its corresponding dual basis $\omega^{A}$, the matrix-valued element $X^{A}{}_{B}$ is block diagonal in its spacetime, spinor and dotted-spinor indices, that is, $X^{A}{}_{B} = \operatorname{diag}(X^{\mu}{}_{\nu}, X^{\alpha}{}_{\beta}, X^{\dot{\alpha}}{}_{\dot{\beta}} )$.
\end{property}
\begin{proof}
    Without loss of generality, we take $X$ to be a generator of the super-Poincaré algebra. Indeed, the representation of a product $X_{1}\dots X_{n}$ in the universal enveloping algebra is the corresponding product of the representation matrices, and products and linear combinations of block-diagonal matrices remain block diagonal. On the one hand, using the fact that $\omega^{A}$ is dual to $D_{A}$ we have 
    \begin{equation}
        \omega^{A}(D_{B}) = \delta^{A}_{B},
    \end{equation}
    and so $\mathcal{L}_{X}(\omega^{A}(D_{B})) = X(\omega^{A}(D_{B})) =  0$. Using \eqref{eq:defLieonforms} this implies 
    \begin{equation}
    \begin{aligned}
        (\mathcal{L}_{X}\omega^{A})(D_{B}) &= -(-1)^{p}\omega^{A}([X,D_{B}\}) \\
        &= -(-1)^{p}\omega^{A}(K_{B}{}^{C}D_{C}) \\ 
        &= -(-1)^{p}K_{B}{}^{C}\omega^{A}(D_{C}) \\ 
        &= -(-1)^{p} K_{B}{}^{A},
    \end{aligned}
    \end{equation}
where $p = |X|(|B|+1)$ and $K_{B}{}^{A}$ denote the coefficients of the adjoint action of $X$ on the derivative frame. On the other hand,
\begin{equation}
    (\mathcal{L}_{X}\omega^{A})(D_{B}) = (X^{A}{}_{C}\omega^{C})(D_{B}) = X^{A}{}_{B},
\end{equation}
such that we deduce 
\begin{equation}
    X^{A}{}_{B} = -(-1)^{p}K_{B}{}^{A}
\end{equation}
and the proof reduces to showing that the matrix $K_{B}{}^{A}$ is block-diagonal. This can be directly checked on the generators of the super-Poincaré algebra. Indeed, for translations and supercharges we have 
\begin{equation}\label{eq:commD1}
    [P_{\mu}, D_{A}\} = [Q_{\alpha}, D_{A}\} = [\bar{Q}_{\dot{\alpha}}, D_{A}\} = 0,
\end{equation}
for all possible pairs of indices, such that super-translations do not produce any mixing between the sectors. Similarly, Lorentz generators act in the corresponding irreducible Lorentz representations
\begin{equation}\label{eq:commD2}
    \begin{aligned}
& {\left[M_{\rho \sigma}, P_\mu\right]=(\Sigma_{\rho \sigma}^{(v)})_\mu{ }^\nu P_\nu,} \\
& {\left[M_{\rho \sigma}, D_\alpha\right]=(\Sigma^{(s)}_{\rho \sigma})_\alpha{ }^\beta D_\beta,} \\
& {\left[M_{\rho \sigma}, \bar{D}_{\dot{\alpha}}\right]=(\Sigma^{(\bar{s})}_{\rho \sigma})_{\dot{\alpha}}{}^{\dot{\beta}} \bar{D}_{\dot{\beta}} ,}
\end{aligned}
\end{equation}
and thus also preserve the index type.

\end{proof}

\begin{property}\label{property2}
    $\Xi \star \omega^{A} = (-1)^{|\Xi||\omega^{A}|}\omega^{B}\star \Rbr^{A}{}_{B}(\Xi)$ 
\end{property}
\begin{proof}
    Using \eqref{eq:Rmatrixpropertygen} and triangularity of the $R$ matrix $\bar{\Rmat} = \Rmat_{\mathrm{op}}$, we find 
    \begin{equation}
    \begin{aligned}
        \Xi\star \omega^{A} = \mu_{\F}(\Xi\otimes \omega^{A}) &=  \mu_{\F}\circ \tau\circ \mathcal{R}(\Xi\otimes \omega^{A}) \\ 
        &= (-1)^{|\Xi||\omega^{A}|}\mu_{\F}\circ \mathcal{R}_{\mathrm{op}}(\omega^{A}\otimes \Xi) \\ 
        &= (-1)^{|\Xi||\omega^{A}|} \mu_{\F}\circ \bar{\mathcal{R}}(\omega^{A}\otimes \Xi) \\ 
        &= (-1)^{|\Xi||\omega^{A}|}\omega^{B}\star \Rbr^{A}{}_{B}(\Xi).
    \end{aligned}
    \end{equation}
\end{proof}

\begin{property}\label{property3}
    $\Rr^{A}{}_{C}(\Rbr^{B}{}_{A}(\Xi)) = \delta^{B}_{C} ~\Xi$ and $\Rbr^A{ }_C(\Rr^B{ }_A(\Xi))=\delta^{B}_{C} ~\Xi .$
\end{property}
\begin{proof}
    By means of Property \ref{property2} and \eqref{eq:exchangerule}, we have 
    \begin{equation}
        \Xi\star \omega^{B} = (-1)^{|\Xi||\omega^{B}|}\omega^{A}\star \Rbr^{B}{}_{A}(\Xi) =  \Rr^{A}{}_{C}(\Rbr^{B}{}_{A}(\Xi))\star \omega^{C}.
    \end{equation}
    On the other hand, 
    \begin{equation}
        \Xi\star \omega^{B} = ~\delta^{B}_{C}\Xi\star \omega^{C},
    \end{equation}
    and comparing both identities the first property follows. Analogously, the second identity can be derived by starting from $\omega^{B}\star \Xi$. 
    \end{proof}

\begin{property}\label{property4}
    Let $D_{A}^{\star}$ denote the star components of the exterior derivative, defined by 
   \begin{equation}\label{eq:stardecomposition}
       \dd \Xi = \omega^{A}\star D_{A}^{\star}(\Xi).
   \end{equation}
    Then, their deformed coproduct reads 
    \begin{equation}
        \Delta_{\F}(D_{A}^{\star}) = D_{A}^{\star}\otimes 1 + \Rbr^{B}{}_{A}\otimes D_{B}^{\star}
    \end{equation}
\end{property}

\begin{proof}
    Since the exterior derivative remains undeformed under the twist, \eqref{undeformednessd} gives 
    \begin{equation}
        \dd(\Xi_{1}\star \Xi_{2}) = \dd \Xi_{1}\star \Xi_{2} + (-1)^{|\Xi_{1}|}\Xi_{1}\star \dd \Xi_{2}.
    \end{equation}
    Using the star component decomposition \eqref{eq:stardecomposition} and Property \ref{property2}
    \begin{equation}
    \begin{aligned}
    \dd\left(\Xi_1 \star \Xi_2\right) & =\omega^A \star D_A^{\star}\left(\Xi_1\right) \star \Xi_2+ (-1)^{|\Xi_1|}\Xi_1 \star \omega^A \star D_A^{\star}\left(\Xi_2\right) \\
    & =\omega^A \star D_A^{\star}\left(\Xi_1\right) \star \Xi_2+(-1)^{|\Xi_1|(1+|\omega^{A}|)}\omega^B \star \Rbr^{A}{}_{B}\left(\Xi_1\right) \star D_A^{\star}\left(\Xi_2\right) \\
    & =\omega^A \star\left[D_A^{\star}\left(\Xi_1\right) \star \Xi_2+(-1)^{|\Xi_{1}||B|}\Rbr^{B}{}_{A} \left(\Xi_1\right) \star D_B^{\star}\left(\Xi_2\right)\right] 
    \end{aligned}
    \end{equation}
    where we used $|\omega^{A}| = |A|+1 = |B|+1$. Comparing with 
    \begin{equation}
        \dd(\Xi_{1}\star\Xi_{2}) = \omega^{A}\star D_{A}^{\star}(\Xi_{1}\star\Xi_{2}) 
    \end{equation}
    gives the desired deformed coproduct. 
\end{proof}

\section{Explicit checks for the Jordanian twist}\label{app:jordanian}

Here we collect some explicit computations for section \ref{subsec:4.2}. It will be convenient to define 
\begin{equation}\label{eq:relations}
    a:=\bar{Q} Q, \quad b:=Q \bar{Q}, \quad a+b=-i P .
\end{equation}

\subsection{Sweedler expansion and weak cyclicity}

Using the generalized binomial series, the inverse bosonic factor of the twist \eqref{eq:originalrep} may be expanded as  
\begin{equation}\label{eq:bosonictwist}
    \Fbarb = \ee^{-M\otimes \ln(1+\xi P)} = \sum_{n=0}^{\infty}\binom{-M}{n} \otimes(\xi P)^n=\sum_{n=0}^{\infty} \frac{(-M)_n}{n!} \otimes(\xi P)^n,
\end{equation}
where $(a)_n=(a)(a-1) \cdots(a-n+1)$ denotes the falling factorial. For the fermionic factor, nilpotency of the supercharges gives 
\begin{equation}\label{eq:fermionictwist}
     \Fbarf = 1\otimes 1 + i\xi Q\otimes \Qb (1+\xi P)^{-1/2} = 1 \otimes 1 + i\xi\sum_{k=0}^{\infty}c_{k}Q\otimes \Qb (\xi P)^{k}, 
\end{equation}
with the Taylor coefficients $c_{k} = \frac{1}{k!}(-\frac{1}{2})_{k}$. 

In order to find the Sweedler components of the inverse twist $\Fbar$, we multiply the above expressions \eqref{eq:bosonictwist} and \eqref{eq:fermionictwist}, to obtain  
\begin{equation}
    \Fbar = \sum_{r\geq 0} \frac{\xi^{r}}{r!}(-M)_{r}\otimes P^{r} + i \sum_{r,k\geq 0}\frac{c_{k}}{r!}\xi^{r+k+1}(-M)_{r}Q\otimes \Qb P^{r+k}.
\end{equation}
The first sum is already in a convenient form. Focusing on the second, we relabel $n = r+k+1$ to obtain 
\begin{equation}
    i\sum_{n\geq 1}\xi^{n}\sum_{r=0}^{n-1}\frac{c_{n-r-1}}{r!}(-M)_{r}Q\otimes \Qb P^{n-1}.
\end{equation}
Using Vandermonde's identity for falling factorials 
\begin{equation}
    \sum_{r=0}^N\binom{N}{r}(A)_r(B)_{N-r}=(A+B)_N,
\end{equation}
and $c_{k} = \frac{1}{k!}(-\frac{1}{2})_{k}$, we find 
\begin{equation}
\begin{aligned}
    \sum_{r=0}^{n-1}\frac{c_{n-r-1}}{r!}(-M)_{r} &= \sum_{r=0}^{n-1}\frac{1}{r!(n-r-1)!}\left(-\frac{1}{2}\right)_{n-r-1}(-M)_{r} \\ 
    &= \frac{1}{(n-1)!}\sum_{r=0}^{n-1}\binom{n-1}{r}\left(-\frac{1}{2}\right)_{n-r-1}(-M)_{r} \\ 
    &= \frac{1}{(n-1)!}\left(-M-\frac{1}{2}\right)_{n-1},
\end{aligned}
\end{equation}
and the full second sum reads 
\begin{equation}
    i\sum_{n\geq 1}\frac{\xi^{n}}{(n-1)!}\left(-M-\frac{1}{2} \right)_{n-1}Q\otimes \Qb P^{n-1}.
\end{equation}
Adding the two sums together, we find the Sweedler expansion 
\begin{equation}\label{eq:sweedler}
\begin{gathered}
    \Fbar =\sum_{n=0}^{\infty} \xi^n \sum_{\varepsilon=0}^{\min (1, n)} \bar{f}^{n, \varepsilon} \otimes \bar{f}_{n, \varepsilon}, \\ 
    \bar{f}^{n, \varepsilon}=\frac{i^{\varepsilon}}{(n-\varepsilon)!}\left(-M-\tfrac{\varepsilon}{2}\right)_{n-\varepsilon} Q^{\varepsilon}, \quad \bar{f}_{n, \varepsilon}=\bar{Q}^{\varepsilon} P^{n-\varepsilon},
\end{gathered}
\end{equation}
for $\varepsilon = 0,1$ and $\varepsilon \leq n$, where the first and second sum correspond to the $\epsilon = 0$ and $1$ terms, respectively.

Next, we compute $\mathcal{C}(\Fbar) = m(S\otimes \idd)\Fbar$. For the $\epsilon=0$ components we may notice that $PM = (M-1)P$ implies $(MP)^{n} = (M)_{n}P^{n}$, such that 
\begin{equation}
    \sum_{n\geq 0}\xi^{n} S(\bar{f}^{n,0})\bar{f}_{n,0} = \sum_{n\geq 0}\frac{\xi^{n}}{n!}(M)_{n}P^{n} = \ee^{\xi M P}.
\end{equation}
For the fermionic part, we have $Qf(M) = f\left(M-\frac{1}{2} \right)Q$ and thus 
\begin{equation}
    S\left[\left(-M-\frac{1}{2} \right)_{n-1}Q \right] = -Q\left(M-\frac{1}{2} \right)_{n-1} = -(M-1)_{n-1}Q,
\end{equation}
such that bringing everything together 
\begin{equation}\label{eq:explcycfunct}
    \mathcal{C}(\Fbar) = \ee^{\xi M P} - i \sum_{n\geq 1}\frac{\xi^{n}}{(n-1)!}(M-1)_{n-1}Q\Qb P^{n-1} = (1-i\xi b)\ee^{\xi M P},
\end{equation}
where in the last step we used $f(M)b = bf(M+1)$. 

It remains to check weak cyclicity. Since $S(b) = -\Qb Q = -a$ and $S(MP) = PM = (M-1)P$, we find 
\begin{equation}\label{eq:explicitweakcyclicitycheck}
\begin{aligned}
    S(\mathcal{C}(\Fbar)) &= \ee^{\xi (M-1)P}(1+i\xi a ) \\ 
    &= \ee^{\xi (M-1)P}(1+ \xi P -i\xi b ) \\ 
    &= \ee^{\xi (M-1)P}(1+\xi P) - i\xi \ee^{\xi (M-1)P}b \\ 
    &= (1-i\xi b)\ee^{\xi M P} \\ 
    &= \mathcal{C}(\Fbar),
\end{aligned}
\end{equation}
where in the fourth equality we used the identity $\ee^{\xi (M-1)P}(1+\xi P) = \ee^{\xi MP}$, that directly follows from the falling factorial identity $(M)_n=(M-1)_n+n(M-1)_{n-1} .$

\subsection{Exact unitarizing cochain}

We now verify that $v = 1 + i\xi a$ is an all-orders solution to \eqref{interm4}. For that, we introduce the shorthand $\sigma := \ln(1+\xi P)$, such that 
\begin{equation}
    \F_{\mathrm{F}} = 1\otimes 1 - i\xi Q\otimes \Qb \ee^{-\sigma/2}, \qquad \F_{\mathrm{B}} = \ee^{M\otimes \sigma}. 
\end{equation}
From \eqref{eq:relations} and $Q^{2} = \Qb^{2} = 0$, we deduce the relations 
\begin{equation}
    \bar{Q} v=\bar{Q}, \quad Q v=\ee^\sigma Q, \quad v Q=Q, \quad v \bar{Q}=\ee^\sigma \bar{Q}.
\end{equation}
Therefore, 
\begin{equation}
\begin{aligned}
    \F_{\mathrm{F}}^{\dagger}(v\otimes v)\F_{\mathrm{F}} &= v\otimes v - i\xi Q\otimes \Qb \ee^{\sigma}\ee^{-\sigma/2} + i\xi \Qb\otimes Q \ee^{\sigma}\ee^{-\sigma/2} - \xi^{2}\Qb Q\otimes Q\Qb \ee^{-\sigma}e^{\sigma} \\ 
    &= v\otimes v -i\xi Q\otimes \Qb \ee^{\sigma/2} + i\xi \Qb\otimes Q \ee^{\sigma/2} - \xi^{2}a\otimes b.
\end{aligned}
\end{equation}
Next, we have 
\begin{equation}
    \F_{\mathrm{B}}^{\dagger}(X\otimes Y)\F_{\mathrm{B}} = \F_{\mathrm{B}}^{-1}(X\otimes Y)\F_{\mathrm{B}} = \ee^{-\operatorname{ad}_{M\otimes \sigma}}(X\otimes Y) =  X\otimes \ee^{-\lambda\sigma}Y,
\end{equation}
for $X$ satisfying $[M,X] = \lambda X$ and $Y$ such that $[P,Y] = 0$, where we made use of the unitarity of $\F_{\mathrm{B}}$. Applying this to the preceding equation, we find 
\begin{equation}
    \F^{\dagger}(v\otimes v)\F = 1\otimes v +i\xi a\otimes \ee^{-\sigma}v + i\xi (\Qb\otimes Q - Q\otimes \Qb) - \xi^{2}a\otimes \ee^{-\sigma}b.
\end{equation}
Notice that the two terms containing $a$ in the first tensor factor can be simplified, as 
\begin{equation}
    i\xi a\otimes \ee^{-\sigma}v - \xi^{2}a\otimes \ee^{-\sigma}b = i\xi a\otimes \ee^{-\sigma}(v+i\xi b) = i\xi a \otimes 1.
\end{equation}
Thus, 
\begin{equation}
\begin{aligned}
    \F^{\dagger}(v\otimes v)\F &= 1\otimes 1 + i\xi(1\otimes a + a\otimes 1 + \Qb\otimes Q - Q\otimes \Qb) \\ 
    &= 1\otimes 1 + i\xi \Delta(a) \\ 
    &= \Delta(v).
\end{aligned}
\end{equation}

\subsection{r-symmetrizing  cochain}

Finally, we explicitly compute the $r$-symmetrizing  cochain \eqref{eq:rsymmcochain} associated to $\F^{(\omegau)}$. By means of \eqref{eq:intermlemma2}, the computation reduces to  
\begin{equation}
    \mathcal{C}(\Fbar^{(\omegau)}) = S(\omegau)\mathcal{C}(\Fbar)\omegau.
\end{equation}
Using \eqref{eq:explunitarizingcoch} and \eqref{eq:explcycfunct}, 
\begin{equation}\label{eq:interm5}
\begin{aligned}
    \mathcal{C}(\Fbar^{(\omegau)}) &= (1-i\xi b)^{-1/2} (1-i\xi b)\ee^{\xi M P} (1+i\xi a)^{-1/2} \\ 
    &= (1-i\xi b)^{1/2}\ee^{\xi M P}(1+i\xi a)^{-1/2}. 
\end{aligned}
\end{equation}
In order to simplify the last factor, note that $[MP, a] = [M,a]P = aP$. Moreover, 
\begin{equation}
    [MP, P] = MP^{2} - PMP = P^{2}.
\end{equation}
Consequently, we have 
\begin{equation}
    \begin{aligned}
        \operatorname{ad}_{MP}(a) &= aP \\ 
        \operatorname{ad}_{MP}^{2}(a) &= [MP, aP] = [MP, a]P + a[MP, P] = 2aP^{2} \\ 
        \operatorname{ad}_{MP}^{3}(a) &= 2[MP, aP^{2}] = 2[MP, aP]P + 2aP[MP, P] = 6aP^{3},
    \end{aligned}
\end{equation}
and by induction 
\begin{equation}
    \operatorname{ad}^{n}_{MP}(a) = n!aP^{n}.
\end{equation}
Now, we may write 
\begin{equation}
    \ee^{\xi MP}a \ee^{-\xi MP} = \sum_{n\geq 0}\frac{\xi^{n}}{n!}\operatorname{ad}^{n}_{MP}(a) = \sum_{n\geq 0}a(\xi P)^{n} = \frac{a}{1-\xi P},
\end{equation}
which allows us to express 
\begin{equation}
\begin{aligned}
    \ee^{\xi M P}(1+i\xi a)^{-1/2} &= \left(1+i\xi \frac{a}{1-\xi P}\right)^{-1/2}\ee^{\xi M P} \\ 
    &= (1-\xi P)^{1/2}(1-i\xi b)^{-1/2}\ee^{\xi M P}.
\end{aligned}
\end{equation}
Plugging this result into \eqref{eq:interm5} 
\begin{equation}
    \mathcal{C}(\Fbar^{\omegau}) = (1-\xi P)^{1/2}\ee^{\xi M P} = \ee^{\xi (M-\frac{1}{2})P},
\end{equation}
where the simplification of the last step follows by expanding the exponential in terms of falling factorials and using Vandermonde's identity. Finally, equation \eqref{eq:rsymmcochain} gives 
\begin{equation}\label{eq:explicitrsymmcochain}
    \omega_{r} = \ee^{-\frac{\xi}{2}(M-\frac{1}{2})P}.
\end{equation}

\section{Bosonic twists with dilatations}\label{app:dilatations}

To illustrate the connection between twists involving dilatations in our construction, and the bosonic construction of \cite{Borsato:2025jre}, we consider the scalar kinetic term in \eqref{eq:fundmattdilatations}. Restricting to the scalar component of the dressed chiral superfield, we have 
\begin{equation}\label{eq:chiralsuprestricted}
    \Phi_{s}|_{\phi} = s^{2}(\phi + i\Theta^{\mu}_{\theta\bar{\theta}}\partial_{\mu}\phi -\frac{1}{4}\theta^{2}\bar{\theta}^{2}\square \phi).
\end{equation}
From \eqref{eq:extendede}, the Grassmann prefactors of the three terms in \eqref{eq:chiralsuprestricted} carry scaling weights 1, 2 and 3, respectively, such that 
\begin{equation}
    E \triangleright \Phi_{s}|_{\phi} = s^{2}\left( (x^{\mu}\partial_{\mu} + 1)\phi + i\Theta^{\nu}_{\theta\bar{\theta}}(x^{\mu}\partial_{\mu} + 2)\partial_{\nu}\phi - \frac{1}{4}\theta^{2}\bar{\theta}^{2}(x^{\mu}\partial_{\mu} + 3)\square \phi \right). 
\end{equation}
By means of the relations $[x^{\mu}\partial_{\mu}, \partial_{\nu}] = -\partial_{\nu}$ and $[x^{\mu}\partial_{\mu}, \square] = -2\square$, we can then express 
\begin{equation}\label{eq:actiondilatPhi}
    E \triangleright \Phi_{s}|_{\phi} = s^{2}\left( E\triangleright_{1}\phi + i\Theta^{\mu}\partial_{\mu}(E\triangleright_{1}\phi) -\frac{1}{4}\theta^{2}\bar{\theta}^{2}\square(E\triangleright_{1}\phi) \right),
\end{equation}
where $E\triangleright_{\Delta}\phi := (x^{\mu}\partial_{\mu}+\Delta)\phi$ and $X\triangleright_{\Delta} \phi := X\triangleright \phi$ for a Poincaré generator $X$. This defines a new representation of the Poincaré-Weyl algebra, since shifting the dilatation operator by a constant leaves the commutation relations unchanged. Additionally, using that $s^{2}, \theta^{2}, \bar{\theta}^{2}$ and $\square$ are Poincaré invariant, as well as the equivalence between the $\Theta^{\mu}$ and $\dd x^{\mu}$ modules, we deduce that \eqref{eq:actiondilatPhi} extends to arbitrary elements of the universal enveloping algebra. Thus, 
\begin{equation}\label{eq:comp1dilat}
\begin{aligned}
     S_{\mathrm{kin}, \phi} &= \int \mathrm{d}^8 z \, \dd^{2}\bar{s}_{1} \, \dd^{2}s_{2} ~(\bar{f}^{\alpha}\triangleright\Phi_{s_{1}}^{\dagger}|_{\phi})(\bar{f}_{\alpha}\triangleright\Phi_{s_{2}}|_{\phi}) \\ 
    &= \int \dd^{4}x \left(-\frac{1}{4}\square(\bar{f}^{\alpha}\triangleright_{1}\phi^{\dagger})(\bar{f}_{\alpha}\triangleright_{1}\phi) -\frac{1}{4}(\bar{f}^{\alpha}\triangleright_{1}\phi^{\dagger})\square(\bar{f}_{\alpha}\triangleright_{1}\phi)  \right. \\ 
    & \hspace{2.5cm}+\left. \frac{1}{2} \partial_{\mu}(\bar{f}^{\alpha}\triangleright_{1}\phi^{\dagger})\partial^{\mu}(\bar{f}_{\alpha}\triangleright_{1}\phi)  \right) \\ 
    &= \int \dd^{4}x ~ \partial_{\mu}(\bar{f}^{\alpha}\triangleright_{1}\phi^{\dagger})\partial^{\mu}(\bar{f}_{\alpha}\triangleright_{1}\phi),
\end{aligned}
\end{equation}
where we integrated over the Grassmann variables and then integrated by parts. In turn, the scalar kinetic term of \cite{Borsato:2025jre} reads 
\begin{equation}\label{eq:scalarmattdilatbormei}
    S_{\mathrm{kin},\varphi} = \int \dd\varphi^{\dagger}\wedge_{\star}*\dd\varphi, \quad \varphi = \phi H^{-1},
\end{equation}
where $H$ is introduced as an auxiliary scale satisfying, in our conventions, $E\triangleright H = -H$ and $*$ is a generalized Hodge operator such that $*\omega = H^{4-2k}*_{0}\omega$ for a $k$ form $\omega$ and the ordinary (undeformed) Hodge dual $*_{0}$ (since we are working in unstarred components). In this case 
\begin{equation}
    E\triangleright \varphi = E\triangleright(\phi H^{-1}) = (E\triangleright\phi) H^{-1} + \phi H^{-1} = H^{-1} E\triangleright_{1} \phi. 
\end{equation}
Since both the exterior derivative and the generalized Hodge commute with the action of the twist, we may express \eqref{eq:scalarmattdilatbormei} as 
\begin{equation}
\begin{aligned}
    S_{\mathrm{kin},\varphi} &= \int \dd(\bar{f}^{\alpha}\triangleright\varphi^{\dagger})\wedge *\dd(\bar{f}_{\alpha}\triangleright\varphi) \\
    &= \int H^{-2}\partial_{\mu}(\bar{f}^{\alpha}\triangleright_{1} \phi^{\dagger})\partial_{\nu}(\bar{f}_{\alpha}\triangleright_{1}\phi)\dd x^{\mu}\wedge *\dd x^{\nu} \\ 
    &= \int d^{4}x ~ \partial_{\mu}(\bar{f}^{\alpha}\triangleright_{1} \phi^{\dagger})\partial^{\mu}(\bar{f}_{\alpha}\triangleright_{1}\phi),
\end{aligned}
\end{equation}
where we used $\dd x^{\mu}\wedge * \dd x^{\nu} = H^{2}\eta^{\mu\nu}\dd^{4} x$. This precisely reproduces \eqref{eq:comp1dilat}. 

Regarding the gauge-boson sector, we note that the same derivation of section \ref{sec:bosonic-limit} carries over to the case of the Poincaré-Weyl algebra. Indeed, also in this case $\Theta^{\mu}$ and $\dd x^{\mu}$ define equivalent modules, since both objects carry scaling weight 1. Assuming strong cyclicity, the star product in \eqref{eq:scaledeformedsym} may be removed, which again leads to \eqref{eq:scaledefsymfinalgaugeboson}. This agrees with the result of \cite{Borsato:2025jre}, where the generalized Hodge operator coincides with the ordinary one when acting on two forms.


\bibliographystyle{JHEP}
\bibliography{references}

\end{document}

%% file: macros.tex
\newcommand{\dd}{\mathrm{d}}

\newcommand{\ee}{\mathrm{e}}
\newcommand{\Der}{\mathscr{D}}
\newcommand{\Derb}{\bar{\mathscr{D}}}
\newcommand{\ww}{\mathscr{W}}
\newcommand{\omegau}{\omega_{\mathrm{u}}}

\newcommand{\id}{\mathbf{1}}
\newcommand{\idd}{\operatorname{id}}

\newcommand{\Tr}{\operatorname{Tr}}

\newtheorem{property}{Property}
\newtheorem{lemma}{Lemma}

\newcommand{\F}{\mathcal{F}}

\newcommand{\Fbar}{\bar{\mathcal{F}}}
\newcommand{\Fbarb}{\Fbar_{\mathrm{B}}}
\newcommand{\Fbarf}{\Fbar_{\mathrm{F}}}

\newcommand{\Rmat}{\mathcal{R}}
\newcommand{\Rr}{\mathrm{R}}
\newcommand{\Rbr}{\bar{\mathrm{R}}}

\newcommand{\Q}{Q}
\newcommand{\Qb}{\bar Q}



%% file: references.bib
@article{Meier:2023lku,
    author        = {Meier, Tim and van Tongeren, Stijn J.},
    title         = {Gauge theory on twist-noncommutative spaces},
    eprint        = {2305.15470},
    archivePrefix = {arXiv},
    primaryClass  = {hep-th},
    reportNumber  = {HU-EP-23/11-RTG},
    doi           = {10.1007/JHEP12(2023)045},
    journal       = {JHEP},
    volume        = {12},
    pages         = {045},
    year          = {2023}
}

@book{Wess:1992cp,
    author    = {Wess, Julius and Bagger, Jonathan},
    title     = {Supersymmetry and Supergravity},
    publisher = {Princeton University Press},
    address   = {Princeton, NJ},
    edition   = {2},
    year      = {1992}
}

@book{Gates:1983nr,
    author        = {Gates, S. J. and Grisaru, Marcus T. and Rocek, M. and Siegel, W.},
    title         = {Superspace, or One Thousand and One Lessons in Supersymmetry},
    series        = {Frontiers in Physics},
    volume        = {58},
    publisher     = {Benjamin/Cummings},
    year          = {1983},
    eprint        = {hep-th/0108200},
    archivePrefix = {arXiv}
}

@book{Carmeli:2011,
    author    = {Carmeli, Claudio and Caston, Lauren and Fioresi, Rita},
    title     = {Mathematical Foundations of Supersymmetry},
    series    = {EMS Series of Lectures in Mathematics},
    volume    = {15},
    publisher = {European Mathematical Society},
    year      = {2011},
    doi       = {10.4171/097}
}

@book{Majid:1995,
    author    = {Majid, Shahn},
    title     = {Foundations of Quantum Group Theory},
    publisher = {Cambridge University Press},
    year      = {1995},
    doi       = {10.1017/CBO9780511613104}
}

@article{Drinfeld:1983,
    author  = {Drinfel'd, V. G.},
    title   = {Constant quasiclassical solutions of the {Yang--Baxter} quantum equation},
    journal = {Sov. Math. Dokl.},
    volume  = {28},
    pages   = {667--671},
    year    = {1983}
}

@article{Geer:2006,
    author        = {Geer, Nathan},
    title         = {{Etingof--Kazhdan} quantization of {Lie superbialgebras}},
    journal       = {Adv. Math.},
    volume        = {207},
    number        = {1},
    pages         = {1--38},
    year          = {2006},
    doi           = {10.1016/j.aim.2005.11.005},
    eprint        = {math/0409563},
    archivePrefix = {arXiv}
}

@article{Meier:2023kzt,
    author        = {Meier, Tim and van Tongeren, Stijn J.},
    title         = {Quadratic twist-noncommutative gauge theory},
    journal       = {Phys. Rev. Lett.},
    volume        = {131},
    number        = {12},
    pages         = {121603},
    year          = {2023},
    doi           = {10.1103/PhysRevLett.131.121603},
    eprint        = {2301.08757},
    archivePrefix = {arXiv},
    primaryClass  = {hep-th}
}

@article{Witten:2012bg,
    author        = {Witten, Edward},
    title         = {Notes on supermanifolds and integration},
    eprint        = {1209.2199},
    archivePrefix = {arXiv},
    primaryClass  = {hep-th},
    year          = {2012}
}

@incollection{Deligne:1999,
    author    = {Deligne, Pierre and Morgan, John W.},
    title     = {Notes on supersymmetry (following {Joseph Bernstein})},
    booktitle = {Quantum Fields and Strings: A Course for Mathematicians},
    volume    = {1},
    pages     = {41--97},
    publisher = {American Mathematical Society},
    address   = {Providence, RI},
    year      = {1999}
}

@article{Movshev:1993,
    author  = {Movshev, M. V.},
    title   = {Twisting in Group Algebras of Finite Groups},
    journal = {Funct. Anal. Appl.},
    volume  = {27},
    number  = {4},
    pages   = {240--244},
    year    = {1993},
    doi     = {10.1007/BF01078840}
}

@article{Aschieri:2005yw,
    author = {Aschieri, Paolo and Dimitrijevic, Marija and Meyer, Frank and Wess, Julius},
    title = {Noncommutative geometry and gravity},
    eprint = {hep-th/0510059},
    archivePrefix = {arXiv},
    doi = {10.1088/0264-9381/23/6/005},
    journal = {Class. Quant. Grav.},
    volume = {23},
    pages = {1883--1912},
    year = {2006}
}

@article{Borsato:2026ajy,
    author        = {Borsato, Riccardo and Meier, Tim},
    title         = {A new perspective on non-commutative deformations of field and gauge theories},
    eprint        = {2608.04097},
    archivePrefix = {arXiv},
    primaryClass  = {hep-th},
    year          = {2026}
}

@article{Etingof:2000,
    author        = {Etingof, Pavel and Gelaki, Shlomo},
    title         = {Triangular {Hopf} algebras with the {Chevalley} property},
    eprint        = {math/0008232},
    archivePrefix = {arXiv},
    journal       = {Michigan Math. J.},
    volume        = {49},
    pages         = {277--298},
    year          = {2001}
}

@article{Fiore:2008sj,
    author        = {Fiore, Gaetano},
    title         = {On second quantization on noncommutative spaces with twisted symmetries},
    eprint        = {0811.0773},
    archivePrefix = {arXiv},
    primaryClass  = {hep-th},
    doi           = {10.1088/1751-8113/43/15/155401},
    journal       = {J. Phys. A},
    volume        = {43},
    pages         = {155401},
    year          = {2010}
}

@phdthesis{Weber:2019,
    author = {Weber, Thomas},
    title = {Braided Commutative Geometry and Drinfel'd Twist Deformations},
    school = {University of Naples Federico II},
    year = {2019},
    eprint = {2002.11478},
    archivePrefix = {arXiv},
    primaryClass = {math.QA}
}

@article{Borowiec:2003qa,
    author        = {Borowiec, A. and Lukierski, J. and Tolstoy, V. N.},
    title         = {Basic twist quantization of $osp(1|2)$ and $\kappa$-deformation of $D=1$ superconformal mechanics},
    eprint        = {hep-th/0301033},
    archivePrefix = {arXiv},
    doi           = {10.1142/S021773230301096X},
    journal       = {Mod. Phys. Lett. A},
    volume        = {18},
    pages         = {1157--1170},
    year          = {2003}
}

@article{Borowiec:2017apk,
    author        = {Borowiec, A. and Lukierski, J. and Tolstoy, V. N.},
    title         = {Basic quantizations of $D=4$ {Euclidean, Lorentz, Kleinian} and quaternionic $\mathfrak{o}^{\star}(4)$ symmetries},
    eprint        = {1708.09848},
    archivePrefix = {arXiv},
    primaryClass  = {hep-th},
    doi           = {10.1007/JHEP11(2017)187},
    journal       = {JHEP},
    volume        = {11},
    pages         = {187},
    year          = {2017}
}

@article{Borowiec:2018oam,
    author        = {Borowiec, Andrzej and Meljanac, Daniel and Meljanac, Stjepan and Pacho{\l}, Anna},
    title         = {Interpolations between {Jordanian} Twists Induced by Coboundary Twists},
    eprint        = {1812.05535},
    archivePrefix = {arXiv},
    primaryClass  = {math-ph},
    doi           = {10.3842/SIGMA.2019.054},
    journal       = {SIGMA},
    volume        = {15},
    pages         = {054},
    year          = {2019}
}

@article{Meljanac:2019qkg,
    author        = {Meljanac, Daniel and Meljanac, Stjepan and {\v S}koda, Zoran and {\v S}trajn, Rina},
    title         = {Interpolations between {Jordanian} twists, the {Poincar{\'e}--Weyl} algebra and dispersion relations},
    eprint        = {1911.03967},
    archivePrefix = {arXiv},
    primaryClass  = {hep-th},
    doi           = {10.1142/S0217751X20500347},
    journal       = {Int. J. Mod. Phys. A},
    volume        = {35},
    number        = {08},
    pages         = {2050034},
    year          = {2020}
}

@article{Borsato:2025jre,
    author = "Borsato, Riccardo and Meier, Tim",
    title = "{Non-commutative deformations of gauge theories via Drinfel{\textquoteright}d twists of the scale symmetry}",
    eprint = "2512.04162",
    archivePrefix = "arXiv",
    primaryClass = "hep-th",
    doi = "10.1007/JHEP05(2026)309",
    journal = "JHEP",
    volume = "05",
    pages = "309",
    year = "2026"
}

@article{Jurco:2001rq,
    author = "Jurco, Branislav and Moller, Lutz and Schraml, Stefan and Schupp, Peter and Wess, Julius",
    title = "{Construction of non-Abelian gauge theories on noncommutative spaces}",
    eprint = "hep-th/0104153",
    archivePrefix = "arXiv",
    reportNumber = "LMU-TPW-2001-03, MPI-PHT-2001-08, HU-EP-01-13",
    doi = "10.1007/s100520100731",
    journal = "Eur. Phys. J. C",
    volume = "21",
    pages = "383--388",
    year = "2001"
}

@article{Seiberg:1999vs,
    author = "Seiberg, Nathan and Witten, Edward",
    title = "{String theory and noncommutative geometry}",
    eprint = "hep-th/9908142",
    archivePrefix = "arXiv",
    reportNumber = "IASSNS-HEP-99-74",
    doi = "10.1088/1126-6708/1999/09/032",
    journal = "JHEP",
    volume = "09",
    pages = "032",
    year = "1999"
}

@article{Luty:1995sd,
    author = "Luty, Markus A. and Taylor, Washington",
    title = "{Varieties of vacua in classical supersymmetric gauge theories}",
    eprint = "hep-th/9506098",
    archivePrefix = "arXiv",
    reportNumber = "MIT-CTP-2454",
    doi = "10.1103/PhysRevD.53.3399",
    journal = "Phys. Rev. D",
    volume = "53",
    pages = "3399--3405",
    year = "1996"
}

@misc{Tong:SUSY,
    author       = "Tong, David",
    title        = "{Supersymmetric Field Theory}",
    howpublished = "\href{https://davidtong.org/teaching/supersymmetric-field-theory/}{Lecture notes, University of Cambridge}"
}

@inproceedings{Tolstoy:2007re,
    author = "Tolstoy, V. N.",
    title = "{Multiparameter quantum deformations of Jordanian type for Lie superalgebras}",
    booktitle = "{23rd International Conference of Differential Geometric Methods in Theoretical Physics}",
    eprint = "math/0701079",
    archivePrefix = "arXiv",
    pages = "443--452",
    month = "1",
    year = "2007"
}

@article{vanTongeren:2015uha,
    author = "van Tongeren, Stijn J.",
    title = "{Yang--Baxter deformations, AdS/CFT, and twist-noncommutative gauge theory}",
    eprint = "1506.01023",
    archivePrefix = "arXiv",
    primaryClass = "hep-th",
    reportNumber = "HU-EP-15-27, HU-MATH-15-08",
    doi = "10.1016/j.nuclphysb.2016.01.012",
    journal = "Nucl. Phys. B",
    volume = "904",
    pages = "148--175",
    year = "2016"
}

@article{vanTongeren:2015soa,
    author = "van Tongeren, Stijn J.",
    title = "{On classical Yang-Baxter based deformations of the AdS$_{5}$ {\texttimes} S$^{5}$ superstring}",
    eprint = "1504.05516",
    archivePrefix = "arXiv",
    primaryClass = "hep-th",
    reportNumber = "HU-EP-15-18, HU-MATH-15-05",
    doi = "10.1007/JHEP06(2015)048",
    journal = "JHEP",
    volume = "06",
    pages = "048",
    year = "2015"
}

@article{vanTongeren:2016eeb,
    author = "van Tongeren, Stijn J.",
    title = "{Almost abelian twists and AdS/CFT}",
    eprint = "1610.05677",
    archivePrefix = "arXiv",
    primaryClass = "hep-th",
    reportNumber = "HU-EP-16-35, HU-MATH-16-19",
    doi = "10.1016/j.physletb.2016.12.002",
    journal = "Phys. Lett. B",
    volume = "765",
    pages = "344--351",
    year = "2017"
}

@article{vanTongeren:2019dlq,
    author = "van Tongeren, Stijn J.",
    title = "{Unimodular jordanian deformations of integrable superstrings}",
    eprint = "1904.08892",
    archivePrefix = "arXiv",
    primaryClass = "hep-th",
    doi = "10.21468/SciPostPhys.7.1.011",
    journal = "SciPost Phys.",
    volume = "7",
    pages = "011",
    year = "2019"
}

@article{Borsato:2016ose,
    author = "Borsato, Riccardo and Wulff, Linus",
    title = "{Target space supergeometry of $\eta$ and $\lambda$-deformed strings}",
    eprint = "1608.03570",
    archivePrefix = "arXiv",
    primaryClass = "hep-th",
    doi = "10.1007/JHEP10(2016)045",
    journal = "JHEP",
    volume = "10",
    pages = "045",
    year = "2016"
}

@article{Grisaru:1979wc,
    author = "Grisaru, Marcus T. and Siegel, W. and Rocek, M.",
    title = "{Improved Methods for Supergraphs}",
    doi = "10.1016/0550-3213(79)90344-4",
    journal = "Nucl. Phys. B",
    volume = "159",
    pages = "429--450",
    year = "1979"
}

@article{Fayet:1978ig,
    author = "Fayet, Pierre",
    title = "{Spontaneous Generation of Massive Multiplets and Central Charges in Extended Supersymmetric Theories}",
    doi = "10.1016/0550-3213(79)90162-7",
    journal = "Nucl. Phys. B",
    volume = "149",
    pages = "137--169",
    year = "1979"
}

@article{Stelle:1982jq,
    author = "Stelle, K. S. and Townsend, P. K.",
    title = "{Vanishing Beta Functions in Extended Supergravities}",
    doi = "10.1016/0370-2693(82)90101-0",
    journal = "Phys. Lett. B",
    volume = "113",
    pages = "25--30",
    year = "1982"
}

@article{Chaichian:2004za,
    author = "Chaichian, M. and Kulish, P. P. and Nishijima, K. and Tureanu, A.",
    title = "{On a Lorentz-Invariant Interpretation of Noncommutative Space-Time and Its Implications on Noncommutative QFT}",
    eprint = "hep-th/0408069",
    archivePrefix = "arXiv",
    doi = "10.1016/j.physletb.2004.10.045",
    journal = "Phys. Lett. B",
    volume = "604",
    pages = "98--102",
    year = "2004"
}

@book{Reutenauer:1993,
    author    = {Christophe Reutenauer},
    title     = {Free Lie Algebras},
    publisher = {Clarendon Press},
    address   = {Oxford},
    year      = {1993}
}

@article{Cartier:2002zp,
    author = "Cartier, Pierre and DeWitt-Morette, Cecile and Ihl, Matthias and Saemann, Christian",
    title = "{Supermanifolds: Application to supersymmetry}",
    eprint = "math-ph/0202026",
    archivePrefix = "arXiv",
    doi = "10.1142/9789812777065_0029",
    month = "2",
    year = "2002"
}

@article{Armoni:2000xr,
    author        = "Armoni, Adi",
    title         = "{Comments on perturbative dynamics of noncommutative Yang-Mills theory}",
    eprint        = "hep-th/0005208",
    archivePrefix = "arXiv",
    doi           = "10.1016/S0550-3213(00)00557-5",
    journal       = "Nucl. Phys. B",
    volume        = "593",
    pages         = "229--242",
    year          = "2001"
}

@article{Meljanac:2015qua,
    author = "Meljanac, Stjepan and Pacho{\l}, Anna and Pikuti{\'c}, Danijel",
    title = "{Twisted conformal algebra related to $\kappa$-Minkowski space}",
    eprint = "1509.02115",
    archivePrefix = "arXiv",
    primaryClass = "hep-th",
    doi = "10.1103/PhysRevD.92.105015",
    journal = "Phys. Rev. D",
    volume = "92",
    pages = "105015",
    year = "2015"
}

@article{Borowiec:2014aqa,
    author = "Borowiec, Andrzej and Pachol, Anna",
    title = "{$\kappa$-Deformations and Extended $\kappa$-Minkowski Spacetimes}",
    eprint = "1404.2916",
    archivePrefix = "arXiv",
    primaryClass = "math-ph",
    doi = "10.3842/SIGMA.2014.107",
    journal = "SIGMA",
    volume = "10",
    pages = "107",
    year = "2014"
}

@article{Minwalla:1999px,
    author        = "Minwalla, Shiraz and van Raamsdonk, Mark and Seiberg, Nathan",
    title         = "{Noncommutative Perturbative Dynamics}",
    eprint        = "hep-th/9912072",
    archivePrefix = "arXiv",
    doi           = "10.1088/1126-6708/2000/02/020",
    journal       = "JHEP",
    volume        = "02",
    pages         = "020",
    year          = "2000"
}

@article{Filk:1996dm,
    author  = "Filk, Thomas",
    title   = "{Divergencies in a field theory on quantum space}",
    doi     = "10.1016/0370-2693(96)00024-X",
    journal = "Phys. Lett. B",
    volume  = "376",
    pages   = "53--58",
    year    = "1996"
}

@article{Snyder:1946qz,
    author = "Snyder, Hartland S.",
    title = "{Quantized Space-Time}",
    journal = "Phys. Rev.",
    volume = "71",
    pages = "38--41",
    year = "1947",
    doi = "10.1103/PhysRev.71.38"
}

@article{Doplicher:1994tu,
    author = "Doplicher, Sergio and Fredenhagen, Klaus and Roberts, John E.",
    title = "{The Quantum Structure of Space-Time at the Planck Scale and Quantum Fields}",
    journal = "Commun. Math. Phys.",
    volume = "172",
    pages = "187--220",
    year = "1995",
    doi = "10.1007/BF02104515",
    eprint = "hep-th/0303037",
    archivePrefix = "arXiv"
}

@article{Douglas:2001ba,
    author = "Douglas, Michael R. and Nekrasov, Nikita A.",
    title = "{Noncommutative Field Theory}",
    journal = "Rev. Mod. Phys.",
    volume = "73",
    pages = "977--1029",
    year = "2001",
    doi = "10.1103/RevModPhys.73.977",
    eprint = "hep-th/0106048",
    archivePrefix = "arXiv"
}

@article{Szabo:2001kg,
    author = "Szabo, Richard J.",
    title = "{Quantum Field Theory on Noncommutative Spaces}",
    journal = "Phys. Rept.",
    volume = "378",
    pages = "207--299",
    year = "2003",
    doi = "10.1016/S0370-1573(03)00059-0",
    eprint = "hep-th/0109162",
    archivePrefix = "arXiv"
}

@article{Hashimoto:1999ut,
    author = "Hashimoto, Akikazu and Itzhaki, N.",
    title = "{Non-Commutative Yang-Mills and the AdS/CFT Correspondence}",
    journal = "Phys. Lett. B",
    volume = "465",
    pages = "142--147",
    year = "1999",
    doi = "10.1016/S0370-2693(99)01037-0",
    eprint = "hep-th/9907166",
    archivePrefix = "arXiv"
}

@article{Maldacena:1997re,
    author = "Maldacena, Juan Martin",
    title = "{The Large $N$ limit of superconformal field theories and supergravity}",
    eprint = "hep-th/9711200",
    archivePrefix = "arXiv",
    reportNumber = "HUTP-97-A097, HUTP-98-A097",
    doi = "10.4310/ATMP.1998.v2.n2.a1",
    journal = "Adv. Theor. Math. Phys.",
    volume = "2",
    pages = "231--252",
    year = "1998"
}

@article{Maldacena:1999mh,
    author = "Maldacena, Juan M. and Russo, Jorge G.",
    title = "{Large N Limit of Non-Commutative Gauge Theories}",
    journal = "JHEP",
    volume = "09",
    pages = "025",
    year = "1999",
    doi = "10.1088/1126-6708/1999/09/025",
    eprint = "hep-th/9908134",
    archivePrefix = "arXiv"
}

@article{Delduc:2013qra,
    author = "Delduc, Francois and Magro, Marc and Vicedo, Benoit",
    title = "{An integrable deformation of the $AdS_5 \times S^5$ superstring action}",
    eprint = "1309.5850",
    archivePrefix = "arXiv",
    primaryClass = "hep-th",
    doi = "10.1103/PhysRevLett.112.051601",
    journal = "Phys. Rev. Lett.",
    volume = "112",
    number = "5",
    pages = "051601",
    year = "2014"
}

@article{Kawaguchi:2014qwa,
    author = "Kawaguchi, Io and Matsumoto, Takuya and Yoshida, Kentaroh",
    title = "{Jordanian deformations of the $AdS_5 x S^5$ superstring}",
    eprint = "1401.4855",
    archivePrefix = "arXiv",
    primaryClass = "hep-th",
    reportNumber = "KUNS-2477, ITP-UU-14-05, SPIN-14-05",
    doi = "10.1007/JHEP04(2014)153",
    journal = "JHEP",
    volume = "04",
    pages = "153",
    year = "2014"
}

@article{Kontsevich:1997vb,
    author = "Kontsevich, Maxim",
    title = "{Deformation quantization of Poisson manifolds. 1.}",
    eprint = "q-alg/9709040",
    archivePrefix = "arXiv",
    doi = "10.1023/B:MATH.0000027508.00421.bf",
    journal = "Lett. Math. Phys.",
    volume = "66",
    pages = "157--216",
    year = "2003"
}

@article{Borowiec:2008uj,
    author = "Borowiec, Andrzej and Pachol, A.",
    title = "{kappa-Minkowski spacetime as the result of Jordanian twist deformation}",
    eprint = "0812.0576",
    archivePrefix = "arXiv",
    primaryClass = "math-ph",
    doi = "10.1103/PhysRevD.79.045012",
    journal = "Phys. Rev. D",
    volume = "79",
    pages = "045012",
    year = "2009"
}

@article{drinfeld_YBESolutions_1983,
    author  = "Drinfeld, V. G.",
    title   = "{Constant quasiclassical solutions of the Yang--Baxter quantum equation}",
    journal = "Dokl. Akad. Nauk SSSR",
    volume  = "273",
    number  = "3",
    pages   = "531--535",
    year    = "1983"
}

@book{Aschieri:2009zz,
    author    = "Aschieri, Paolo and Dimitrijevic, Marija and Kulish, Petr and Lizzi, Fedele and Wess, Julius",
    title     = "{Noncommutative Spacetimes: Symmetries in Noncommutative Geometry and Field Theory}",
    series    = "Lecture Notes in Physics",
    volume    = "774",
    publisher = "Springer",
    address   = "Berlin, Heidelberg",
    year      = "2009",
    doi       = "10.1007/978-3-540-89793-4"
}

@inproceedings{Wess:2003da,
    author = "Wess, Julius",
    title = "{Deformed coordinate spaces: Derivatives}",
    booktitle = "{1st Balkan Workshop on Mathematical, Theoretical and Phenomenological Challenges Beyond the Standard Model}: {Perspectives of Balkans Collaboration}",
    eprint = "hep-th/0408080",
    archivePrefix = "arXiv",
    reportNumber = "LMU-TPW-2004-06",
    doi = "10.1142/9789812702166_0010",
    pages = "122--128",
    year = "2003"
}

@article{Chaichian:2004yh,
    author = "Chaichian, M. and Presnajder, P. and Tureanu, A.",
    title = "{New concept of relativistic invariance in NC space-time: Twisted Poincare symmetry and its implications}",
    eprint = "hep-th/0409096",
    archivePrefix = "arXiv",
    doi = "10.1103/PhysRevLett.94.151602",
    journal = "Phys. Rev. Lett.",
    volume = "94",
    pages = "151602",
    year = "2005"
}

@article{Borsato:2022ubq,
    author = "Borsato, Riccardo and Driezen, Sibylle",
    title = "{All Jordanian deformations of the $AdS_5 \times S^5$ superstring}",
    eprint = "2212.11269",
    archivePrefix = "arXiv",
    primaryClass = "hep-th",
    doi = "10.21468/SciPostPhys.14.6.160",
    journal = "SciPost Phys.",
    volume = "14",
    number = "6",
    pages = "160",
    year = "2023"
}

@article{Girotti:2000gc,
    author = "Girotti, H. O. and Gomes, M. and Rivelles, Victor O. and da Silva, A. J.",
    title = "{A Consistent noncommutative field theory: The Wess-Zumino model}",
    eprint = "hep-th/0005272",
    archivePrefix = "arXiv",
    doi = "10.1016/S0550-3213(00)00483-1",
    journal = "Nucl. Phys. B",
    volume = "587",
    pages = "299--310",
    year = "2000"
}

@article{Grisaru:2003fd,
    author = "Grisaru, Marcus T. and Penati, Silvia and Romagnoni, Alberto",
    title = "{Two loop renormalization for nonanticommutative N = 1/2 supersymmetric WZ model}",
    eprint = "hep-th/0307099",
    archivePrefix = "arXiv",
    reportNumber = "BICOCCA-FT-03-20",
    doi = "10.1088/1126-6708/2003/08/003",
    journal = "JHEP",
    volume = "08",
    pages = "003",
    year = "2003"
}

@article{Britto:2003aj,
    author = "Britto, Ruth and Feng, Bo and Rey, Soo-Jong",
    title = "{Deformed superspace, N = 1/2 supersymmetry and nonrenormalization theorems}",
    eprint = "hep-th/0306215",
    archivePrefix = "arXiv",
    reportNumber = "SNUST-0306002",
    doi = "10.1088/1126-6708/2003/07/067",
    journal = "JHEP",
    volume = "07",
    pages = "067",
    year = "2003"
}

@article{Driezen:2025dww,
    author = "Driezen, Sibylle and Molines, Adrien",
    title = "{Jordanian spin chains for twisted strings in AdS5{\texttimes}S5}",
    eprint = "2507.13911",
    archivePrefix = "arXiv",
    primaryClass = "hep-th",
    doi = "10.1103/b1cg-6s5n",
    journal = "Phys. Rev. D",
    volume = "112",
    number = "10",
    pages = "106001",
    year = "2025"
}

@article{Driezen:2025izd,
    author = "Driezen, Sibylle and Levkovich-Maslyuk, Fedor and Molines, Adrien",
    title = "{Integrability for the spectrum of Jordanian AdS/CFT}",
    eprint = "2511.11521",
    archivePrefix = "arXiv",
    primaryClass = "hep-th",
    doi = "10.1007/JHEP04(2026)052",
    journal = "JHEP",
    volume = "04",
    pages = "052",
    year = "2026"
}

@article{Borsato:2025smn,
    author = "Borsato, Riccardo and Fern{\'a}ndez, Miguel Garc{\'\i}a",
    title = "{Jordanian deformation of the non-compact and $\mathfrak{sl}_2$-invariant XXX$_{-1/2}$ spin-chain}",
    eprint = "2503.24223",
    archivePrefix = "arXiv",
    primaryClass = "hep-th",
    doi = "10.1007/JHEP08(2025)074",
    journal = "JHEP",
    volume = "08",
    pages = "074",
    year = "2025"
}

@article{Borsato:2026ypo,
    author = "Borsato, Riccardo and Garc{\'\i}a Fern{\'a}ndez, Miguel",
    title = "{Groenewold-Moyal twists, integrable spin-chains and AdS/CFT}",
    eprint = "2604.07291",
    archivePrefix = "arXiv",
    primaryClass = "hep-th",
    doi = "10.21468/SciPostPhys.21.5.131",
    journal = "SciPost Phys.",
    volume = "21",
    pages = "131",
    year = "2026"
}

@article{Meier:2025tjq,
    author = "Meier, Tim and van Tongeren, Stijn J.",
    title = "{Integrable Spin Chains in Twisted Maximally Supersymmetric Yang-Mills Theory}",
    eprint = "2507.18626",
    archivePrefix = "arXiv",
    primaryClass = "hep-th",
    reportNumber = "HU-EP-25/27",
    doi = "10.1103/lhfj-cw9d",
    journal = "Phys. Rev. Lett.",
    volume = "136",
    number = "5",
    pages = "051601",
    year = "2026"
}

@article{Seiberg:2003yz,
    author = "Seiberg, Nathan",
    title = "{Noncommutative superspace, N = 1/2 supersymmetry, field theory and string theory}",
    eprint = "hep-th/0305248",
    archivePrefix = "arXiv",
    doi = "10.1088/1126-6708/2003/06/010",
    journal = "JHEP",
    volume = "06",
    pages = "010",
    year = "2003"
}

@article{Tolstoy:2008zz,
    author = "Tolstoy, V. N.",
    editor = "Doebner, H. D. and Dobrev, V. K.",
    title = "{Twisted quantum deformations of Lorentz and Poincare algebras}",
    journal = "Bulg. J. Phys.",
    volume = "35",
    pages = "441--459",
    year = "2008"
}

@article{Hersent:2022gry,
    author = "Hersent, Kilian and Mathieu, Philippe and Wallet, Jean-Christophe",
    title = "{Gauge theories on quantum spaces}",
    eprint = "2210.11890",
    archivePrefix = "arXiv",
    primaryClass = "hep-th",
    doi = "10.1016/j.physrep.2023.03.002",
    journal = "Phys. Rept.",
    volume = "1014",
    pages = "1--83",
    year = "2023"
}

@article{Szabo:2025mxr,
    author = "Szabo, Richard J.",
    title = "{Noncommutative Geometry of Gravity, Strings and Fields: A Panoramic Overview}",
    eprint = "2511.22672",
    archivePrefix = "arXiv",
    primaryClass = "hep-th",
    month = "11",
    year = "2025"
}

@article{Dimitrijevic:2007cu,
    author = "Dimitrijevic, Marija and Radovanovic, Voja and Wess, Julius",
    title = "{Field Theory on Nonanticommutative Superspace}",
    eprint = "0710.1746",
    archivePrefix = "arXiv",
    primaryClass = "hep-th",
    doi = "10.1088/1126-6708/2007/12/059",
    journal = "JHEP",
    volume = "12",
    pages = "059",
    year = "2007"
}

@article{Nazaryan:2004xw,
    author = "Nazaryan, Vahagn and Carlson, Carl E.",
    title = "{Field theory in noncommutative Minkowski superspace}",
    eprint = "hep-th/0410056",
    archivePrefix = "arXiv",
    reportNumber = "WM-04-117",
    doi = "10.1103/PhysRevD.71.025019",
    journal = "Phys. Rev. D",
    volume = "71",
    pages = "025019",
    year = "2005"
}

@article{Ihl:2005zd,
    author = "Ihl, Matthias and Saemann, Christian",
    title = "{Drinfeld-twisted supersymmetry and non-anticommutative superspace}",
    eprint = "hep-th/0506057",
    archivePrefix = "arXiv",
    reportNumber = "UTTG-04-05, ITP-UH-09-05",
    doi = "10.1088/1126-6708/2006/01/065",
    journal = "JHEP",
    volume = "01",
    pages = "065",
    year = "2006"
}

@article{Meier:2026msv,
    author = "Meier, Tim and Viana, Eggon",
    title = "{Twisting twistor space}",
    eprint = "2601.19983",
    archivePrefix = "arXiv",
    primaryClass = "hep-th",
    doi = "10.1007/JHEP10(2026)130",
    journal = "JHEP",
    volume = "10",
    pages = "130",
    year = "2026"
}

@book{Buchbinder:1998twe,
    author = "Buchbinder, I. L. and Kuzenko, S. M.",
    title = "{Ideas and Methods of Supersymmetry and Supergravity or A Walk Through Superspace: A Walk Through Superspace}",
    doi = "10.1201/9780367802530",
    isbn = "978-1-4200-5051-6, 978-0-7503-0506-8, 978-0-367-80253-0",
    publisher = "Taylor {\&} Francis",
    year = "1998"
}

@article{Ivanov:1982yd,
    author = "Ivanov, E. A.",
    title = "{Intrinsic Geometry of the $N=1$ Supersymmetric {Yang-Mills} Theory}",
    reportNumber = "JINR-E2-82-858",
    doi = "10.1088/0305-4470/16/11/024",
    journal = "J. Phys. A",
    volume = "16",
    pages = "2571",
    year = "1983"
}
